\documentclass[aps,pra,reprint,amsmath,amssymb,groupedaddress,nofootinbib,floatfix]{revtex4-2}
\usepackage{graphicx,booktabs}
\usepackage[colorlinks=true,linkcolor=black,citecolor=red,urlcolor=blue]{hyperref}
\newcommand{\ii}{\mathrm{i}}
\newcommand{\dd}{\mathrm{d}}
\newcommand{\eps}{\epsilon}
\newcommand{\ct}{\mathcal C}
\newcommand{\EL}{E_L}
\newcommand{\lawtitle}{Logarithmic structure of the Efimov function and universal relations at the three-atom threshold}
\DeclareRobustCommand{\eqnumref}[1]{(\hyperref[#1]{\textcolor{blue}{\ref*{#1}}})}
\DeclareRobustCommand{\externaleq}[1]{(\textcolor{blue}{#1})}
\NewDocumentCommand{\floatlink}{m m O{}}{%
  \hyperlink{float.#2}{\mbox{#1\textcolor{blue}{\ref*{#2}#3}}}}

\begin{document}
\title{\lawtitle}
\author{Zipeng Wang}
\email{zipengwang@pku.edu.cn}
\affiliation{Independent Researcher, Shanghai 200023, China}
\begin{abstract}
We show how to infer the intrinsic breakup width of an Efimov resonance from the contact response of the bound trimer. For three identical bosons with zero-range interactions, the two-body contact remains finite at the three-atom threshold $a=a_-<0$, but its derivative with respect to the detuning $\epsilon=\ln(|a|/|a_-|)$ diverges logarithmically. The $\epsilon^2\ln\epsilon$ term in the trimer energy produces this divergence and, upon analytic continuation, a width quadratic in detuning. Both effects originate in a fourth-order logarithm in the universal Efimov function. Under regular matching at large momenta, its angular expansion contains only even powers, with up to $n-1$ powers of the logarithm at order $2n$. We obtain the threshold expansion through twelfth order. Independent calculations at fixed three-body parameter and with no loss to deep dimers verify the relations between contact response and width, including their first logarithmic corrections.
\end{abstract}
\maketitle

\section{Introduction}
Three identical bosons can form a trimer even when none of the pairs is bound. In three dimensions, Efimov predicted an infinite sequence of bound trimers at unitarity, where the \(s\)-wave scattering length \(a\) diverges \cite{ef,ef73}. Their energies approach the three-atom threshold from below as the excitation number increases. Each successive trimer is larger by a factor of about 22.7, and its binding energy is smaller by the square of this factor \cite{bh,ne}. Kraemer \emph{et al.} reported the first evidence for an Efimov trimer in three-body recombination measurements on ultracold \(^{133}\)Cs \cite{kraemer}.

At a negative scattering length \(a_-\), the trimer energy reaches the three-atom threshold. For \(|a|<|a_-|\), the trimer becomes a resonance in the three-atom continuum, with a finite lifetime against breakup. We investigate how this lifetime can be inferred from the behavior of the bound state near dissociation.

Efimov's radial law separates the short-distance three-body phase, which sets the energy scale, from the phase acquired upon reflection at large separations \cite{ef73,bh}. The latter, measured relative to unitarity, defines the universal function $\Delta(\xi)$ of the angle in \floatlink{Fig.~}{map}[(b)]. Given one trimer binding energy, $\Delta$ determines the shallow spectrum and both dissociation thresholds \cite{bh,bhk}.

\begin{figure*}[t]
\hypertarget{float.map}{}
\includegraphics[width=\textwidth]{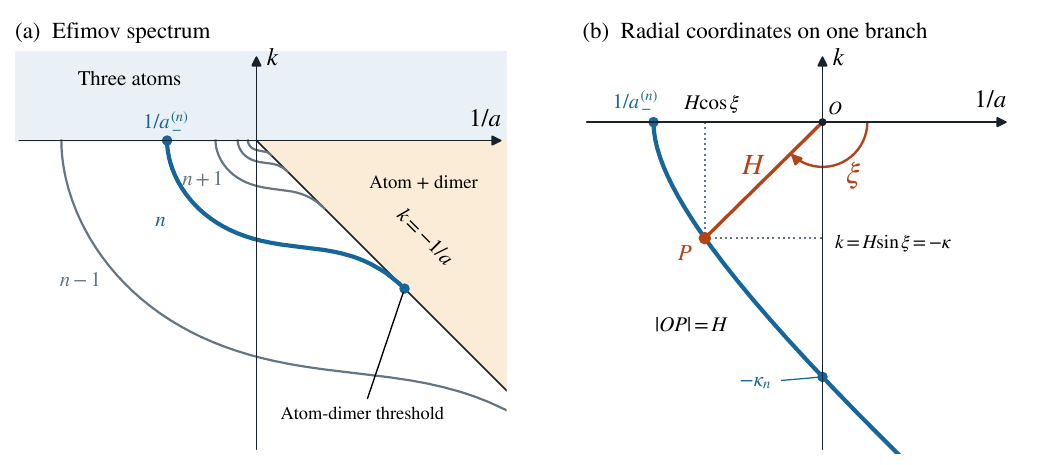}
\caption{Efimov spectrum from the Skorniakov--Ter-Martirosian (STM) equation. (a) Each trimer branch connects the three-atom and atom-dimer thresholds. Blue and orange shading denote the respective continua. The radial coordinate $(HL)^{1/4}$ brings several branches into view. All curves use $L=|a_-^{(n)}|$ of the highlighted branch. (b) The same branch on linear axes in units of $1/L$. The vector $OP$ has length $H$ ($HL$ in units of $1/L$) and angle $\xi$ (negative clockwise) from the positive $1/a$ axis [Eq.~\eqnumref{polar}].}
\label{map}
\end{figure*}

Braaten, Hammer, and Kusunoki extracted $\Delta$ from trimer energies in effective field theory and fitted the resulting phase in three angular intervals \cite{bhk}. Subsequent work provided high-precision spectra \cite{mohr}, a quartic fit near the three-atom threshold \cite{ne}, and a global fit incorporating the square-root cusp at the atom-dimer threshold \cite{gg}.

At $\xi=-\pi$, the universal product $\kappa_n|a_-|\simeq1.50763$ \cite{gogolin} fixes $\Delta(-\pi)\simeq-0.82619948$ \cite{gg}. Here $\kappa_n$ is the binding wave number at unitarity. Although the zero-energy problem has been solved for either sign of $a$ \cite{mora}, the fits differ qualitatively near $-\pi$. The original fit is flat to all orders \cite{bh,bhk}, whereas the later fits contain a term linear in $\xi+\pi$ \cite{ne,gg}.

These differences affect energy derivatives. At unitarity, Castin and Werner extracted the slope of $\Delta$ from the high-momentum tail of the single-atom momentum distribution \cite{cw}, a connection later used to study finite-range effects \cite{kg}. The coefficient of the $k^{-4}$ tail is Tan's two-body contact $\ct_2$, proportional to the energy derivative with respect to $-1/a$ at fixed three-body parameter \cite{tanad,bkp,wc}. At dissociation a linear term in $\Delta$ would make the binding energy vanish quadratically with detuning, implying zero contact. Driscoll, however, found $|a_-|\ct_2\simeq24.72$ \cite{driscoll}.

Previous work followed the trimer pole across threshold \cite{bring,yft,del,ev} and calculated resonance lifetimes by complex rotation \cite{jonsell}. Extracting the intrinsic breakup width $\Gamma$ from a recombination peak is complicated by thermal broadening and losses to deep dimers \cite{wacker,rem}.

At finite negative $a$, $\Gamma$ vanishes quadratically with the resonance energy \cite{my,son,price}. This law originates in a logarithm in the pole equation that acquires an imaginary part above threshold \cite{ko}. Below threshold the same term makes the energy curvature singular, suggesting a way to infer the lifetime $\hbar/\Gamma$ from the contact response.

We derive the threshold expansion of $\Delta$ from the Skorniakov--Ter-Martirosian (STM) equation~\cite{stm}. Its first nonanalytic term is proportional to $\theta^4\ln\theta$, where $\theta=\xi+\pi$. Under the matching assumptions described below \cite{sm}, a recursion for the leading logarithms and high-precision trimer spectra give the expansion through twelfth order.

Two universal relations follow. In the dimensionless variables of Secs.~\ref{widthsec} and \ref{contacts}, the coefficient of the logarithmic divergence of the contact response is eight times the quadratic width coefficient. The corresponding ratio for the first logarithmic corrections is twelve [Eq.~\eqnumref{two}]. The common energy coefficient cancels in each ratio. Independent pole calculations also resolve the contribution of the sixth-order double logarithm to the width.

\section{The universal Efimov function}
\label{setup}
\begin{figure}[t]
\hypertarget{float.phase}{}
\includegraphics[width=\columnwidth]{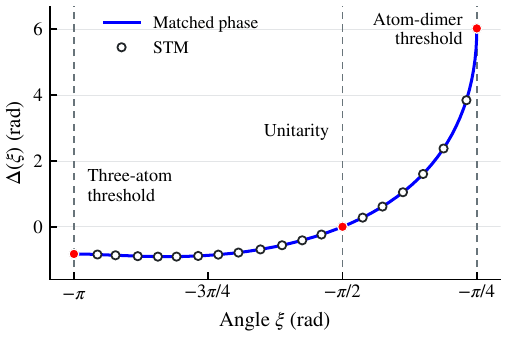}
\caption{Universal Efimov function on the bound branch. The curve shows the matched approximation of the Supplemental Material \cite{sm}. Open circles denote independent STM solutions. The three filled circles mark the dissociation thresholds and unitarity [Eqs.~\eqnumref{atomvalue}--\eqnumref{landmarks}].}
\label{phase}
\end{figure}
For three identical bosons of mass $m$ in the $0^+$ channel, the zero-range radial law reads \cite{ef73,bhk,bh,gg}
\begin{equation}
 B_3^{(n)}+\frac{\hbar^2}{ma^2}
 =\frac{\hbar^2\kappa_*^2}{m}\,
 e^{-2n\pi/s_0}\,e^{\Delta(\xi)/s_0}.
 \label{radial}
\end{equation}
Here $B_3^{(n)}=-E_3^{(n)}>0$ is measured from the three-atom threshold and $s_0\simeq1.0062378251$ is the Efimov exponent. We choose the three-body parameter $\kappa_*$ to be the binding wave number of a reference trimer ($n=0$) at unitarity. With the convention $\Delta(-\pi/2)=0$, the unitary binding wave number on branch $n$ is $\kappa_n=\kappa_*e^{-n\pi/s_0}$.

The vertical axis of \floatlink{Fig.~}{map} represents the signed wave number $k=\operatorname{sgn}(E)\sqrt{m|E|}/\hbar$. For a bound trimer $k=-\kappa$, where $\kappa=\sqrt{mB_3^{(n)}}/\hbar$. In polar coordinates,
\begin{equation}
 1/a=H\cos\xi,\quad k=H\sin\xi,\quad
 H=\sqrt{a^{-2}+\kappa^2}.\label{polar}
\end{equation}
The bound branch runs from $\xi=-\pi$ through unitarity at $-\pi/2$ to the atom-dimer threshold at $-\pi/4$. Away from unitarity, $\tan\xi=-\kappa a$. For $a>0$ the trimer and dimer binding energies coincide at $k=-1/a$, where $B_3^{(n)}=\hbar^2/(ma^2)$.

Let $H_n(\xi)$ be the radius of branch $n$. The left side of Eq.~\eqnumref{radial} is $\hbar^2H_n^2/m$ for either sign of $a$. Dividing by its value at unitarity gives
\begin{equation}
 \Delta(\xi)=2s_0\ln\frac{H_n(\xi)}{H_n(-\pi/2)}.
 \label{extract}
\end{equation}
Changing $\kappa_*$ rescales both radii equally, as does shifting the branch index by one, $H_{n+1}=H_n/\lambda_0$ with $\lambda_0=\exp(\pi/s_0)$. All branches thus yield the same $\Delta$ \cite{ef73,bh,gg}. Finite-range effects can shift the dissociation lengths \cite{kg,jirange}.

The three marked points in \floatlink{Fig.~}{phase} give
\begin{subequations}
\begin{align}
 &\Delta(-\pi)\simeq-0.82619948,\label{atomvalue}\\
 &\Delta(-\pi/2)=0,\label{unitaryvalue}\\
 &\Delta(-\pi/4)\simeq6.02730678 .
 \label{landmarks}
\end{align}
\end{subequations}
Conversely, the entire branch follows from Eq.~\eqnumref{polar} with $H_n=\kappa_n\exp[\Delta(\xi)/(2s_0)]$.

To interpret $\Delta$ as a reflection phase, define the hyperradius by $\rho^2=\tfrac12\sum_{i<j}r_{ij}^2$ for pair separations $r_{ij}$. At $\rho\ll\min(|a|,\kappa^{-1})$, the outgoing and incoming waves are proportional to $\sqrt{\rho}(H\rho)^{\pm\ii s_0}$ \cite{bh,gg}. Complete reflection in a bound state gives $A_{\rm in}/A_{\rm out}=e^{\ii\phi(\xi)}$. Matching at fixed short-distance phase yields $\Delta(\xi)=\phi(\xi)-\phi(-\pi/2)$ on a continuous branch \cite{sm}.

To calculate the radii in Eq.~\eqnumref{extract}, we solve the homogeneous STM equation \cite{bh,ne,stm,bhv}. In the center-of-mass frame, let $\mathbf r$ be the separation of a pair and $\mathbf p$ the spectator wave vector. The Bethe--Peierls boundary condition reads
\begin{equation}
 \Psi(\mathbf r,\mathbf p)=F(p)(1/r-1/a)+O(r),\quad (r\to0).
\end{equation}
Bose symmetry makes the spectator amplitude $F(p)$ the same for all three pairs. In terms of $f(p)=pF(p)$, the $s$-wave STM equation takes the form
\begin{align}
 D(p) f(p)&=\frac{4}{\pi}\int_0^\Lambda\!\dd p'\,
 K(p,p';\kappa)f(p'),\label{physicalstm}\\
 D(p)&=\sqrt{3p^2/4+\kappa^2}-1/a,\\
 K(p,p';\kappa)&=\operatorname{arctanh}
 \frac{pp'}{p^2+p'^2+\kappa^2}.
\end{align}
The kernel $K$ describes the exchange of the spectator with either atom of the pair. The pair boundary condition leaves the three-body phase undetermined \cite{danilov}. We fix it by imposing a sharp momentum cutoff $\Lambda$ \cite{bhv,mohr}. Chen and Zhang \cite{chenzhang} derived the exact running of the three-body coupling for this regulator and related it to the Efimov spectrum at unitarity.

Substituting Eq.~\eqnumref{polar} into Eq.~\eqnumref{physicalstm} at fixed $\xi$ gives the radii that admit a nonzero solution. With the same cutoff at unitarity, the ratio in Eq.~\eqnumref{extract} approaches the universal limit for successively shallower trimers \cite{gg}.

At fixed cutoff, we number the STM branches from zero in order of decreasing eigenvalue. The phases on branches 8 and 9 agree within $4\times10^{-11}$ rad at all 191 sampled angles (Supplemental Material, Sec.~S4.A \cite{sm}).

\section{Logarithms in the Efimov radial function}
\label{structure}
\subsection{Threshold expansion through twelfth order}\label{thresholdcoeffs}
Let $\theta=\xi+\pi>0$ denote the angular distance from the three-atom threshold in radians and $\Delta_0=\Delta(-\pi)$. At each order we assume a regular exterior phase response and a controlled limit of the coefficients and remainders as the mode cutoff is removed (Sec.~\ref{matching}). The formal expansion reads
\begin{equation}
 \Delta(-\pi+\theta)=\Delta_0+
 \sum_{n=1}^{\infty}\theta^{2n}
 \sum_{k=0}^{n-1}c_{2n,k}\ln^k\theta .
 \label{local}
\end{equation}
Here $n$ labels angular orders independently of the trimer index. Row $2n$ of \floatlink{Table~}{coeff} gives $P_{n-1}(\ell)=\sum_{k=0}^{n-1}c_{2n,k}\ell^k$ with $\ell=\ln\theta$. The first $N$ rows yield
\begin{equation}
 \Delta_{2N}(\theta)=\Delta_0+
 \sum_{n=1}^{N}\theta^{2n}P_{n-1}(\ell).
 \label{partial}
\end{equation}

\begin{table*}[t]
\hypertarget{float.coeff}{}
\caption{Threshold coefficients in ascending powers of $\ell=\ln\theta$ [Eq.~\eqnumref{partial}]. Bold entries are analytic. The other 15 are rounded according to their sensitivity to the grid, fit window, and basis (Sec.~\ref{spectralcoeffs}). Dashes denote absent powers.}
\label{coeff}
\begin{ruledtabular}
\footnotesize
\setlength{\tabcolsep}{1.5pt}
\renewcommand{\arraystretch}{1.15}
\begin{tabular}{crrrrrr}
$2n$ & $1$ & $\ell$ & $\ell^2$ & $\ell^3$ & $\ell^4$ & $\ell^5$\\
\hline
2 & $\boldsymbol{-1.040026854}$ & --- & --- & --- & --- & ---\\
4 & $-5.425781021$ & $\boldsymbol{-7.249837483}$ & --- & --- & --- & ---\\
6 & $-0.961388495$ & $-19.58206380$ & $\boldsymbol{-2.664696594}$ & --- & --- & ---\\
8 & $46.93567879$ & $15.30744598$ & $-13.97397271$ & $\boldsymbol{-3.431350185}$ & --- & ---\\
10 & $124.0727228$ & $239.0240283$ & $6.12958673$ & $-20.09374522$ & $\boldsymbol{-2.162416393}$ & ---\\
12 & $-170.50$ & $478.435$ & $313.181$ & $15.0752$ & $-17.46692$ & $\boldsymbol{-2.121154306}$
\end{tabular}
\end{ruledtabular}
\end{table*}

Only the first three rows enter the width through cubic order. With $c_{2n}=c_{2n,0}$ and one subscript $L$ per logarithm, we have
\begin{equation}
 \begin{split}
  \Delta_6-\Delta_0={}&c_2\theta^2+\theta^4(c_4+c_{4L}\ell)\\
  &+\theta^6(c_6+c_{6L}\ell+c_{6LL}\ell^2).
 \end{split}
\end{equation}
The coefficient $c_2$ fixes the threshold slope of the binding energy and, together with $c_{4L}$, the leading breakup width. The sixth-order double logarithm contributes to the first correction (Sec.~\ref{widthsec}).

The six analytic entries are $c_2$ and the five leading logarithms $c_{2n,n-1}$ for $2\le n\le6$. Defining
\begin{equation}
 u=\frac{2}{\pi\sqrt3},\qquad v=\frac{4\pi}{3\sqrt3}-1,
\end{equation}
we obtain
\begin{subequations}
\begin{align}
 c_{4,1}&=c_{4L}=-\frac{16v}{\pi}\coth(\pi s_0),\label{firstclosed}\\
 c_{6,2}&=u c_{4L},\label{sixthclosed}\\
 c_{8,3}&=\frac{2u^2}{3}(1+3v)c_{4L},\label{eighthclosed}\\
 c_{10,4}&=\frac{u^3}{3}(1+12v)c_{4L},\label{tenthclosed}\\
 c_{12,5}&=\frac{2u^4}{15}(1+33v+36v^2)c_{4L}.\label{twelfthclosed}
\end{align}
\end{subequations}
Section~\ref{matching} derives these results and tests them against the spectrum.

\subsection{Deriving the coefficients from the STM equation}\label{matching}

\subsubsection{The first logarithm in the spectrum}\label{residualplot}

For $a<0$ the trimer spectrum gives $\theta=\arctan(\kappa|a|)$ and $H_n$ via Eq.~\eqnumref{polar}. At dissociation $H_n=1/L$ with $L=|a_-|$, so Eq.~\eqnumref{extract} yields
\begin{equation}
 d(\theta)\equiv\Delta(-\pi+\theta)-\Delta_0=2s_0\ln(H_n L).
 \label{phaseshift}
\end{equation}
Subtracting the quadratic term and dividing by $\theta^4$ gives the scaled residual
\begin{equation}
 R_4(\theta)\equiv\frac{d(\theta)-c_2\theta^2}{\theta^4}
 =c_4+c_{4L}\ell+O(\theta^2\ell^2).
 \label{scaledresidual}
\end{equation}
A regular fourth-order term would give a constant limit. Instead, $R_4$ approaches a straight line in $\ell$. The slope of the secant through A and B in \floatlink{Fig.~}{firstlog} is about $-7.25$, consistent with Eq.~\eqnumref{firstclosed}.

This behavior agrees with three-body threshold theory. From unitarity and analyticity, Konishi, Morimatsu, and Yasui obtained an $E^2\ln(-E/E_0)$ term in the pole equation when no pair has a zero-energy pole \cite{ko}. This condition holds at finite $a_-<0$. Choosing $E_0=\hbar^2/(ma^2)$ gives $z=E/E_0=-\tan^2\theta$ below threshold, so
\begin{equation*}
 z^2\ln(-z)=2\theta^4\ln\theta+O(\theta^6\ln\theta).
\end{equation*}
At fixed $a$ the kinematic factor $H_n^2L^2=(L/|a|)^2(1-z)$ is analytic and nonzero at $z=0$. The logarithm therefore enters through $\Delta$. The STM calculation below fixes its coefficient and predicts a double logarithm at sixth order.

\begin{figure}[t]
\hypertarget{float.firstlog}{}
\includegraphics[width=\columnwidth]{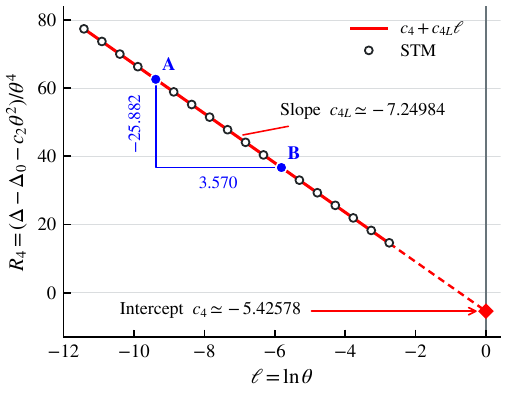}
\caption{Scaled residual $R_4$ on STM branch 9. Points A and B define the secant. The line uses $c_{4L}$ and $c_4$ from Table~\ref{coeff}, with a dashed extension to the intercept at $\ell=0$ (diamond). Threshold lies at $\ell\to-\infty$.}
\label{firstlog}
\end{figure}

\subsubsection{Why the logarithms start at fourth order}

As $\kappa\to0$ at finite $a_-$, the interval $\kappa\ll p\ll1/|a|$ grows in logarithmic width as $-\ln\lambda$, where $\lambda=\kappa|a|=\tan\theta$. To study this interval we introduce the rapidity $x$ by $sp=\kappa\sinh x$, with $s=\sqrt3/2$ \cite{gogolin,chenzhang}.

We replace the cutoff in Eq.~\eqnumref{physicalstm} by a fixed large-momentum phase. With $q=s|a|p$, the odd extension of $g(x)=q(1+\lambda\cosh x)F(p)$ satisfies (Supplemental Material, Sec.~S2 \cite{sm})
\begin{align}
 g(x)&=\int_{-\infty}^{\infty}\mathcal K(x-y)\,w_\lambda(y)\,g(y)\,\dd y,\label{convphase}\\
 \mathcal K(x)&=\frac4{\pi s}\operatorname{arctanh}\frac1{2\cosh x}.
 \label{convkernel}
\end{align}

The expansion of $w_\lambda(x)=\lambda\cosh x/(1+\lambda\cosh x)$ in $\lambda\cosh x$ fails at large $x$. For fixed $\eta$ with $\lambda\ll\eta\ll1$, we match the expansion at $T=\ln(2\eta/\lambda)$ to the solution with the exact weight for $x>T$.

Two effects determine the order of the first logarithm. First, the kernel expands in $e^{-m|x|}$ for positive odd $m$, beginning with $4u e^{-|x|}$. Splitting each convolution at $x$ gives modes $e^{\pm mx}$ with opposite initial amplitudes by oddness. For $m=1$ the uncoupled ratio of decaying to growing amplitudes at $T$ is
\begin{equation}
 -e^{-2T}=-\lambda^2/(4\eta^2).
\end{equation}
More generally, reflection from mode $j$ into $-m$ carries a factor $e^{-(j+m)T}$ and hence at least two powers of $\lambda$.

Second, a source with the same exponent as the mode it drives contributes equally at every rapidity,
\begin{equation}
 \int_0^T e^{j(T-y)}e^{jy}\,\dd y=T e^{jT}.
\end{equation}
Each such resonance supplies one power of $T$. A factor $\lambda\cosh x$ shifts the exponent by $\pm1$. One shift takes mode $1$ to exponent $0$ or $2$, whereas two can reach $-1$, $1$, or $3$. Since all modes have odd indices, resonance requires an even number of shifts, at least two. One factor of $\lambda^2T$ acting on the initial reflection gives $\lambda^4T$, and two give $\lambda^6T^2$.

Thus only even powers of $\lambda$ occur, with degree at most $n-1$ in $T$ at order $\lambda^{2n}$. The substitution $\lambda=\tan\theta$ preserves this counting because $\ln(\tan\theta)-\ln\theta$ is analytic in $\theta^2$. Under the matching assumptions through order fourteen, the remainder after $\Delta_{12}$ with exact coefficients is $O(\theta^{14}|\ell|^6)$. Uniform control of the full kernel remains open (Supplemental Material, Secs.~S2.D and S2.E \cite{sm}).

\subsubsection{Normalization and leading logarithms}

To convert reflection into a phase shift, write $g\propto\sin(s_0X+\varphi)$ at large $X=x+\ln(\lambda/2)$. At fixed large $p$, $X\simeq\ln(s|a|p)$ shifts by $\eps=\ln(|a|/L)$ from its threshold value. Fixing the short-distance phase thus requires $\varphi-\varphi_0=-s_0\eps$, where $\varphi_0$ is the threshold phase. Using $H_nL=e^{-\eps}\sqrt{1+\lambda^2}$ in Eq.~\eqnumref{phaseshift} gives
\begin{equation}
 d(\theta)=s_0\ln(1+\lambda^2)+2(\varphi-\varphi_0).
 \label{rapidphase}
\end{equation}
Only the standing-wave phase $\varphi$ can generate a logarithm.

Let $Y_{11}$ map mode $1$ to $-1$ at $T$ in a basis that absorbs nonresonant terms. Each extra reflection introduces at least two powers of $\lambda$ without adding a logarithm. Only repeated two-shift couplings in $Y_{11}$ can therefore give the highest power of $T$ at each order. The two-shift couplings between $\pm3$ and $\pm5$ vanish, leaving just four modes, $\pm1,\pm3$. Their leading contribution is (Supplemental Material, Sec.~S3.A \cite{sm})
\begin{equation}
 \frac{4\eta^2}{\lambda^2}Y_{11}^{\rm lead}
 =-1+6u\lambda^2 T-6u^2\lambda^4T^2+\cdots .
 \label{leadingreflection}
\end{equation}

The zero-energy STM solution fixes the linear response of $\varphi$ to $Y_{11}$. Denote the threshold spectator amplitude in the variable $q=sLp$ by $F_{\rm th}(q)$ and define
\begin{equation}
 F_0=F_{\rm th}(0),\quad
 I=\int_0^\infty q^2F_{\rm th}^2\,\dd q,\quad
 J=\int_0^\infty F_{\rm th}^2\,\dd q .
\end{equation}
A translation of the zero-energy solution shifts its phase at rate $s_0$. This fixes the normalization of the response to reflection (Supplemental Material, Sec.~S3.E \cite{sm}). The incident amplitude $F_0\eta$ and its reflection together shift $\varphi$ by $s_0 F_0^2\eta^2Y_{11}^{\rm lead}/(4uI)$. The factor $\eta^2$ cancels the $\eta^{-2}$ in Eq.~\eqnumref{leadingreflection}. We take $\eta\to0$ after extracting each coefficient.

At fixed $X$ the weight is analytic in $\lambda^2$. It contributes $s_0J/(4I)$ to the quadratic phase coefficient and nothing to the first logarithm. Using Eq.~\eqnumref{rapidphase} and $T=\ln(2\eta)-\ln\lambda$ gives
\begin{align}
 c_2&=s_0+\frac{s_0}{2I}\left(J-\frac{F_0^2}{4u}\right),\label{quadraticphase}\\
 c_{4L}&=-\frac{3s_0 F_0^2}{4I}.\label{first}
\end{align}
Both coefficients are independent of the normalization of $F_{\rm th}$. A Mellin transform of the zero-energy equation \cite{mora,sm} gives $F_0^2/I=64v\coth(\pi s_0)/(3\pi s_0)$ and $J/I\simeq2.46695750$. Substitution yields $c_2\simeq-1.0400268540$ and the closed form \eqnumref{firstclosed} for $c_{4L}$.

The same phase response multiplies the terms linear and quadratic in $T$ in Eq.~\eqnumref{leadingreflection}. Since $T=\ln(2\eta)-\ell+O(\theta^2)$, their leading logarithms have ratio $(-6u^2)/(-6u)=u$, giving
\begin{equation}
 c_{6LL}=u c_{4L}\simeq-2.6646965943 .
 \label{doublelog}
\end{equation}
To extend this argument to higher orders, write the right side of Eq.~\eqnumref{leadingreflection} as $-1-6G(-u\lambda^2T)$ with $G(z)=\sum_{j\ge1}g_j z^j$. The four coupled modes give \cite{sm}
\begin{align}
 &G'=1+2G+6vG^2,\qquad G(0)=0,\\
 &c_{2n,n-1}=c_{4L}u^{n-2}g_{n-1},\qquad n\ge2 .
 \label{rec}
\end{align}
For example, $g_1=g_2=1$ and $g_3=2/3+2v$ reproduce the results through eighth order (Supplemental Material, Sec.~S3.C \cite{sm}). Thus four rapidity modes and the zero-energy normalization suffice for the leading logarithms.

\subsubsection{Extracting coefficients from the spectrum}\label{spectralcoeffs}

Lower powers of $\ell$ require additional matching data. We extract their coefficients from STM spectra using Eq.~\eqnumref{phaseshift} with $(H_nL)^2=(L/|a|)^2+b$, where $b=(\kappa L)^2$ is the scaled binding energy. Successive subtraction amplifies uncertainties in lower orders. For example, an error in $c_2$ is amplified by $\theta^{-2}$ in $R_4$.

We therefore fit all coefficients simultaneously through order 18, leaving the six analytic coefficients free. In four windows on branches 8 and 9, all six agree with their predictions within $5.1\times10^{-12}$ in absolute value.

The other 15 entries vary in their sensitivity to the basis. Adding $\theta^{11}$ times a cubic in $\ell$ shifts $c_{12,0}$ by $1.6\times10^{-3}$ in one window, compared with a spread below $7\times10^{-8}$ across the original fits (Supplemental Material, Sec.~S4.D \cite{sm}). We therefore quote $c_{12,0}\simeq-170.50$.

\begin{table}[t]
\hypertarget{float.tolerance}{}
\caption{Maximum sampled absolute error in the phase change $d(\theta)$, in radians. Independent STM solutions are spaced by $0.002$ rad, giving 51 and 101 points in the two intervals.}
\label{tolerance}
\begin{tabular*}{\columnwidth}{@{\extracolsep{\fill}}lcc@{}}
\hline\hline
Expression & $0.10$--$0.20$ rad & $0.10$--$0.30$ rad\\
\hline
Braaten and Hammer \cite{bh} & $3.01\times10^{-2}$ & $5.31\times10^{-2}$\\
Naidon and Endo \cite{ne} & $2.23\times10^{-3}$ & $2.23\times10^{-3}$\\
Gattobigio \emph{et al.} \cite{gg} & $4.99\times10^{-3}$ & $4.99\times10^{-3}$\\
This work, $\Delta_{12}$ & $\boldsymbol{1.90\times10^{-7}}$ & $\boldsymbol{4.18\times10^{-5}}$\\
\hline\hline
\end{tabular*}
\end{table}

\begin{figure*}[t]
\hypertarget{float.angular}{}
\includegraphics[width=\textwidth]{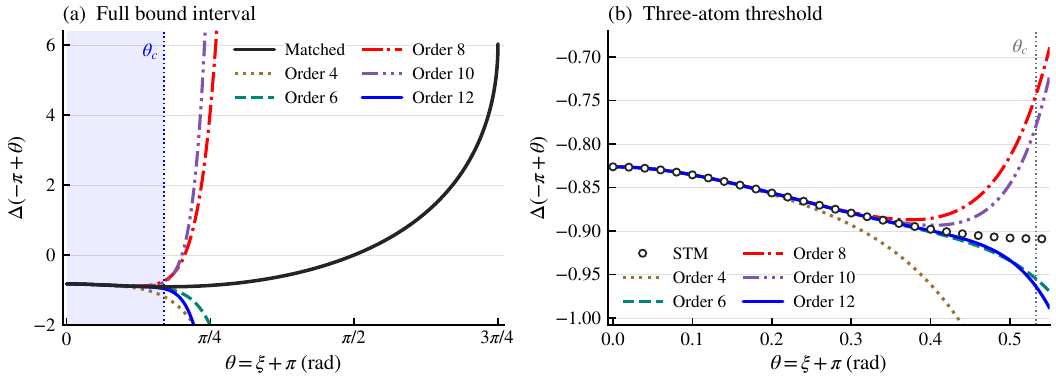}
\caption{Threshold expansion of the Efimov function at orders 4, 6, 8, 10, and~12. (a)~Each truncation is shown until it first leaves the frame. The black curve is the matched phase. Shading extends to the estimated convergence boundary $\theta_c$ of the grouped series. (b)~The STM phase (circles) varies smoothly across $\theta_c$ (dotted line).}
\label{angular}
\end{figure*}

\subsection{Comparison with earlier results}\label{comparison}

\subsubsection{Accuracy of the radial function near threshold}

To compare $\Delta_{12}$ [\floatlink{Fig.~}{angular}] with earlier fits \cite{bh,bhk,ne,gg}, we subtract each fit's own threshold value. Relative to the best earlier fit, $\Delta_{12}$ reduces the maximum sampled error by over four orders of magnitude on $0.10$--$0.20$ rad and by a factor of about 53 on $0.10$--$0.30$ rad [\floatlink{Table~}{tolerance}].

At twelfth order the phase error first reaches $10^{-4}$ rad at $\theta\simeq0.321$ rad. The relative binding-energy error at fixed $a$ first reaches $1\%$ at $\theta\simeq0.405$ rad (Supplemental Material, Sec.~S4.F \cite{sm}).

The fits also predict different binding slopes. Expanding Eq.~\eqnumref{rapidphase} with $\varphi-\varphi_0=-s_0\eps$ gives
\begin{equation}
 \eps=\frac{\theta^2}{2}-\frac{d(\theta)}{2s_0}+O(\theta^4),
 \qquad b\sim\theta^2 .
\end{equation}
The fit that is flat at threshold \cite{bh,bhk} gives $b/\eps\to2$, whereas the linear terms in the later fits \cite{ne,gg} give $b/\eps\to0$. Our expansion yields a finite slope $S=2s_0/(s_0-c_2)=0.983487459\ldots$. All three earlier fits miss the logarithm in $R_4$.

\subsubsection{Independent checks from contact and scattering}\label{indirect}

The threshold contact $\ct_2(0^+)$ provides an independent check on $c_2$. The adiabatic relation [Eq.~\eqnumref{contactsExact}] and Driscoll's result [Eqs.~\externaleq{4.42} and \externaleq{4.43} of Ref.~\cite{driscoll}] give
\begin{equation}
 S=\frac{L\ct_2(0^+)}{8\pi},\qquad
 c_2=s_0\left(1-\frac{16\pi}{L\ct_2(0^+)}\right).
\end{equation}
The value $L\ct_2(0^+)\simeq24.71773582$ gives the same $c_2$ as Eq.~\eqnumref{quadraticphase}. Section~S4.E of the Supplemental Material \cite{sm} gives the equivalent digamma expression.

A second check comes from the pole of the three-body scattering hypervolume $D$ at $a_-$. For $a<0$ and zero inelasticity, define $b_-$ in Tan's convention \cite{tan,bhm,mest} by
\begin{equation}
 \frac{D}{a^4}=64\pi(4\pi-3\sqrt3)
 \big[b_-\cot(s_0\eps)+O(1)\big].
\end{equation}
Matching this residue to the reflection phase gives \cite{sm}
\begin{equation}
 c_{4L}=-\frac{16(4\pi-3\sqrt3)}{3\sqrt3\pi^2}\,b_- .
\end{equation}
The three-body coupling of Ref.~\cite{bhm} contains $b_2$ times a tangent. Measuring the phase from the pole converts the tangent to $-\cot(s_0\eps)$, so $b_-=-b_2=3.16$. This value and the estimate $b_-=3.153(5)$ of Mestrom \emph{et al.} \cite{mest} yield $c_{4L}\simeq-7.27$ and $-7.2501\pm0.0115$, respectively. The analytic value $b_-=\pi\coth(\pi s_0)$ \cite{mestrom21,thesis} reproduces Eq.~\eqnumref{firstclosed} exactly.

The same $c_{4L}$ controls transmission into the three-atom continuum. Let $s_{11}$ be the reflection amplitude in the Efimov channel, with $s_{11}=e^{\ii\Delta}$ below threshold relative to unitarity. For $a<0$ and $E=\hbar^2 k^2/m>0$, continuation to the outgoing edge gives the transmitted flux fraction $1-|s_{11}|^2\sim\mathcal T(k|a|)^4$ as $k\to0$, where $\mathcal T=-\pi c_{4L}=22.7760\ldots$ (Supplemental Material, Sec.~S4.E \cite{sm}).

In the recombination event-rate convention of Ref.~\cite{bhdeep}, this implies $C_-=12\sqrt3\pi^2\mathcal T\simeq4672.18$, in agreement with the resonant terms of $D$ \cite{mest,mestrom21,sm}. This prefactor exceeds the earlier value $4590$ by $1.79\%$. Converting the event rate to an atom-loss rate introduces a factor of three.

The pair contact and the scattering hypervolume thus test $c_2$ and $c_{4L}$ independently. The breakup width provides a test at the next order, through $c_{6LL}$ (Sec.~\ref{poletest}).

\emph{Convergence.} The logarithm at fourth order rules out an ordinary Taylor expansion at threshold. When Eq.~\eqnumref{local} is grouped by powers of $\theta$, finite-mode calculations suggest a boundary of absolute convergence near $\theta_c\simeq0.5331$ rad [\floatlink{Fig.~}{angular}]. This test holds $\ln\theta$ fixed in the coefficients. On the physical continuation the logarithm varies with $\theta$, so the branch points at $|\theta_p|\simeq0.4458$ rad need not determine this boundary (Supplemental Material, Secs.~S6 and S7 \cite{sm}, and Refs.~\cite{iiks,tw,bornemann} therein). The width and contact relations below require only a finite-order expansion.

\section{Breakup width beyond the quadratic law}
\label{widthsec}
We now follow the trimer pole through dissociation [\floatlink{Fig.~}{crossfig}]. The logarithms in $\Delta$ determine how the binding energy vanishes and how the breakup channel opens.

\begin{figure}[t]
\hypertarget{float.crossfig}{}
\includegraphics[width=\columnwidth]{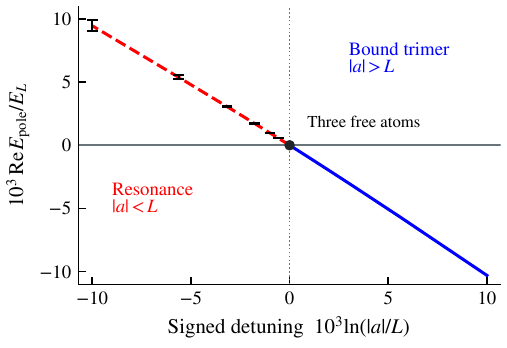}
\caption{Trimer pole as $|a|$ decreases from right to left. The bound-state energy (solid line) vanishes at $|a|=L$. Beyond the crossing, the dashed line follows the real part of the pole and each vertical bar spans the full width $\Gamma$. Lines connect STM solutions.}
\label{crossfig}
\end{figure}

\subsection{Binding energy near the crossing}\label{detunings}
For a given trimer branch we measure lengths and energies in units of
\begin{equation}
 L=|a_-|,\qquad \EL=\frac{\hbar^2}{mL^2}.
\end{equation}
At $a=a_-$, Eq.~\eqnumref{radial} gives $\kappa_n L=\exp[-\Delta_0/(2s_0)]\simeq1.508$ \cite{gg,gogolin,mora}.

On the bound side ($|a|>L$), the detuning and scaled binding energy are
\begin{equation}
 \eps=\ln(|a|/L)>0,\qquad b=-E_3/\EL>0.
\end{equation}
On the resonance side ($|a|<L$), we use the positive detuning $\delta$ and write the outgoing pole as
\begin{equation}
 \delta=-\eps>0,\quad
 E_{\rm pole}/\EL=e_r-\ii\gamma/2,\quad \gamma=\Gamma/\EL.
 \label{poledef}
\end{equation}
For an isolated narrow resonance, the full width $\Gamma=-2\,\mathrm{Im}\,E_{\rm pole}$ determines the lifetime $\tau=\hbar/\Gamma$ in the regime of exponential decay.

Dividing Eq.~\eqnumref{radial} by its value at dissociation eliminates $\kappa_n$. For $a<0$ the polar coordinates in Eq.~\eqnumref{polar} then give
\begin{align}
 \eps&=-\ln\cos\theta-
 \frac{\Delta(-\pi+\theta)-\Delta_0}{2s_0},\label{convert}\\
 b&=e^{-2\eps}\tan^2\theta.\label{bindangle}
\end{align}
Near threshold, $b\sim\theta^2\sim S\eps$ with $S=2s_0/(s_0-c_2)$. Thus the binding energy vanishes linearly with detuning, as required by the finite, nonzero contact in Sec.~\ref{indirect}.

Since $\ln\theta=\tfrac12\ln(S\eps)+O(\eps\ln\eps)$, the $\theta^4\ln\theta$ term in $\Delta$ generates an $\eps^2\ln\eps$ contribution to $b$. This contribution leaves the threshold slope unchanged but makes the curvature diverge logarithmically.

Inverting Eq.~\eqnumref{convert} and substituting into Eq.~\eqnumref{bindangle}, we find
\begin{equation}
 \begin{split}
  b={}&S\eps-\eps^2(A\ln\eps+B)\\
  &+\eps^3(P\ln^2\eps+Q\ln\eps+T_3)+O(\eps^4\ln^3\eps).
 \end{split}
 \label{energy}
\end{equation}
The slope and the two leading logarithms have coefficients
\begin{subequations}
\begin{align}
 S&=\frac{2s_0}{s_0-c_2}\simeq 0.98348745925,\label{slope}\\
 A&=-\frac{S^3c_{4L}}{4s_0}\simeq 1.71346059248,\label{energylog}\\
 P&=\frac{2A^2}{S}-\frac{AS}{\pi\sqrt3}\simeq 5.660788481.\label{P}
\end{align}
\end{subequations}
The two terms in $P$ have different origins. Iterating the fourth-order logarithm in the inversion gives $2A^2/S$, while the sixth-order double logarithm contributes $-AS/(\pi\sqrt3)$. We will distinguish these contributions in the width.

The remaining logarithmic coefficient $Q$ depends on $c_4$ and $c_{6L}$. At this order $c_6$ enters only the real constant $T_3$. Section~S5.A of the Supplemental Material \cite{sm} gives $B\simeq3.93760$ and $Q\simeq17.85076$.

\begin{figure*}[t]
\hypertarget{float.widthfig}{}
\includegraphics[width=\textwidth]{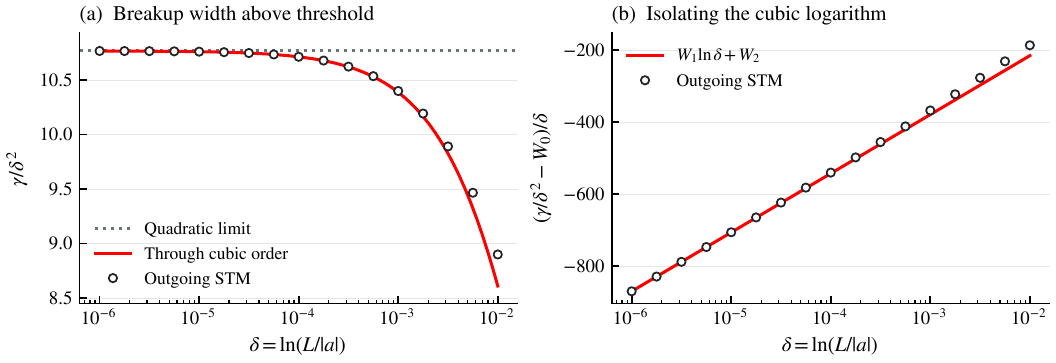}
\caption{Breakup width from STM poles (circles) and the threshold expansion (lines). (a) The reduced width approaches $W_0$ (dotted line) from below. The cubic approximation captures its initial decrease. (b) The slope of $(\gamma/\delta^2-W_0)/\delta$ versus $\ln\delta$ tends to $W_1$. The solid line includes the contribution of the sixth-order double logarithm to $W_1$.}
\label{widthfig}
\end{figure*}
\subsection{Continuation to the outgoing pole}
To estimate the first omitted terms, we assume that the energy expansion through fourth order in $\eps$ holds in a sector reaching the adjacent outgoing sheet. With time dependence $\exp(-\ii E t_{\rm lab}/\hbar)$ we approach the negative $\eps$ axis from below,
\begin{equation}
 \eps=-\delta,\qquad \ln\eps=\ln\delta-\ii\pi .\label{outgoing}
\end{equation}
In $E_{\rm pole}/\EL=-b(-\delta)$ the first logarithm contributes $-\pi A\delta^2$ to the imaginary part. The double logarithm contributes to both parts of the pole through $(\ln\delta-\ii\pi)^2=\ln^2\delta-\pi^2-2\ii\pi\ln\delta$. The imaginary part at fourth order contains at most two powers of $\ln\delta$. Hence
\begin{equation}
 \begin{split}
 e_r={}&S\delta+(A\ln\delta+B)\delta^2\\
 &+\delta^3\big[P(\ln^2\delta-\pi^2)+Q\ln\delta+T_3\big]\\
 &+O(\delta^4\ln^3\delta),
 \end{split}
 \label{realpole}
\end{equation}
\begin{equation}
\frac{\gamma}{\delta^2}
 =W_0+W_1\delta\ln\delta+W_2\delta+O(\delta^2\ln^2\delta).
 \label{width}
\end{equation}
The three width coefficients are
\begin{subequations}
\begin{align}
 W_0&=2\pi A\simeq 10.76599042,\label{widthzero}\\
 W_1&=4\pi P\simeq 71.13556602,\label{widthlog}\\
 W_2&=2\pi Q\simeq112.15964.\label{widthcoeff}
\end{align}
\end{subequations}
Since $P>0$, $\gamma/\delta^2$ approaches $W_0$ from below. A smooth redefinition of detuning with unit linear coefficient preserves $W_1$ but can shift $W_2$. We include only breakup into three atoms. Loss to deep dimers depends on the three-body contact and a separate short-distance parameter \cite{wc,bhloss}.

\subsection{Width as a function of resonance energy}
The nonlinear relation between $e_r=E_{\rm res}/\EL$ and $\delta$ affects both cubic terms in the width. By Eq.~\eqnumref{realpole},
\begin{equation}
 \frac{e_r^2}{S^2\delta^2}
 =1+\frac{2A}{S}\delta\ln\delta+\frac{2B}{S}\delta
 +O(\delta^2\ln^2\delta).
\end{equation}
With $\delta=e_r/S+O(e_r^2|\ln e_r|)$, Eq.~\eqnumref{width} then gives
\begin{equation}
 \frac{\gamma}{e_r^2}=\frac{2\pi A}{S^2}
 \big[1+C_E e_r\ln e_r+D_E e_r+O(e_r^2\ln^2 e_r)\big],
 \label{energywidth}
\end{equation}
where
\begin{subequations}
\begin{align}
 C_E&=\frac{W_1}{S W_0}-\frac{2A}{S^2}
 =\frac{2A}{S^2}-\frac{2}{\pi\sqrt3},\label{energywidthlog}\\
 D_E&=\frac{W_2}{S W_0}-\frac{2B}{S^2}-C_E\ln S.\label{energywidthregular}
\end{align}
\end{subequations}
The term $-C_E\ln S$ comes from the change of scale in the logarithm. We find $C_E=3.17540915\ldots$ and $D_E\simeq2.50388875$, in agreement with independent pole fits (Supplemental Material, Secs.~S5.A and S5.D \cite{sm}).

The quadratic law agrees with threshold theory \cite{my,son,price}. Its coefficient is proportional to the squared amplitude of the trimer's long-distance tail at threshold. In Jacobi coordinates $\mathbf x=(\sqrt3/2)(\mathbf r_2-\mathbf r_1)$ and $\mathbf y=\mathbf r_3-(\mathbf r_1+\mathbf r_2)/2$, we use
\begin{equation}
 \rho^2=x^2+y^2=\tfrac12\sum_{i<j}r_{ij}^2,\qquad
 \int |\Psi|^2\,\frac{\dd^3x\,\dd^3y}{\pi^3}=1.
\end{equation}
At fixed hyperangles away from pair coincidences, the threshold wave function behaves as $\Psi\sim R_{\rm eff}/\rho^4$ \cite{halo}. For this normalization we derive $(R_{\rm eff}/L)^2=6A/S^2$ in Sec.~S5.E of the Supplemental Material \cite{sm}. Restoring physical units, we obtain
\begin{equation}
 \lim_{E_{\rm res}\to0}\frac{\Gamma}{E_{\rm res}^2}
 =\frac{\pi m R_{\rm eff}^2}{3\hbar^2}.
\end{equation}
Equation~\eqnumref{energywidth} gives both the logarithmic and the regular corrections to this limit.

\subsection{Independent tests with complex poles}\label{poletest}
Earlier fits illustrate the sensitivity to the detuning interval. Yamashita \emph{et al.} \cite{yft} fitted the imaginary part of the scaled energy by $-3.58(1-|a|/L)^2$. In our full-width convention this gives $\gamma=7.16(1-e^{-\delta})^2\simeq 7.16\delta^2$, with a coefficient $33.5\%$ below $W_0$.

Deltuva \cite{del} used $x_a=L/|a|-1=e^\delta-1$ and wrote $e_r-\ii\gamma/2=(p_r-\ii p_i)^2$. For the third excited trimer, $p_r^2$ and $p_i$ were nearly linear in $x_a$ over $0<x_a<0.67$, motivating the fit $\gamma\simeq1.9532\,x_a^{3/2}$.

Both detunings equal $\delta+O(\delta^2)$, preserving the leading power and coefficient. Near threshold, Eqs.~\eqnumref{realpole} and \eqnumref{width} give $p_r\sim\sqrt{S\delta}$ and $p_i\sim W_0\delta^{3/2}/(4\sqrt S)$, hence $\gamma=4p_r p_i\sim W_0\delta^2$. The $\delta\ln\delta$ correction to $\gamma/\delta^2$ makes the fitted power sensitive to the window \cite{sm}.

We calculate the poles independently by rotating the momentum contour below the cut \cite{bring,dietz} and solving Eq.~\eqnumref{physicalstm} at fixed real $a$ (Supplemental Material, Secs.~S5.B and S5.C \cite{sm}).

On all three grids, the two-point slope of $\ln\gamma$ against $\ln x_a$ rises from $1.92868$ over $\delta=10^{-3}$--$10^{-2}$ to $1.99975$ over $10^{-6}$--$10^{-5}$ \cite{sm}, approaching two without a fit.

The pole trajectories also resolve the first correction [\floatlink{Fig.~}{widthfig}[(a)]]. At $\delta=10^{-5}$ the direct calculation gives $\gamma/\delta^2=10.7589265$. Including the cubic terms shifts the prediction from $10.7659904$ to $10.7589222$, reducing the discrepancy by more than three orders of magnitude.

The slope in \floatlink{Fig.~}{widthfig}[(b)] provides a more discriminating test. Iterating the fourth-order logarithm alone gives $W_1\simeq75.03$. Including the sixth-order double logarithm lowers the prediction to $71.14$.

Fitting the poles with slope and intercept free gives $W_1\simeq71.12$--$71.14$ across grids and windows [\floatlink{Table~}{fits}]. Even with a free $\sqrt\delta$ term in $\gamma/\delta^2$ the range is $71.10$--$71.17$. The contribution of $c_{6LL}$ is therefore well resolved.

\section{Contact response on the bound side}
\label{contacts}
On the bound side the same energy expansion determines short-distance correlations. The two-body contact $\ct_2$ is the coefficient of the $k^{-4}$ tail of the single-atom momentum distribution normalized to three atoms with measure $\dd^3k/(2\pi)^3$ \cite{bkp,cw,wc}. For finite-range forces this regime lies below the inverse range. The three-body contact $\ct_3$ measures sensitivity to the three-body phase.

\subsection{The adiabatic relations}
For a single normalized trimer we use the adiabatic relations for identical bosons in the convention of Braaten, Kang, and Platter \cite{bkp},
\begin{align}
 \left.\frac{\partial E_3}{\partial(-1/a)}\right|_{\kappa_*}
 &=\frac{\hbar^2}{8\pi m}\ct_2,\label{adiabatic}\\
 \left.\frac{\partial E_3}{\partial\ln\kappa_*}\right|_a
 &=-\frac{2\hbar^2}{m}\ct_3.\label{adiabaticthree}
\end{align}
The integrated contacts $\ct_2$ and $\ct_3$ have dimensions of inverse length and inverse length squared, respectively.

For $a<0$, $-1/a=e^{-\eps}/L$. At fixed $\kappa_*$ the length $L$ is constant, so varying $a$ changes only $\eps$. At fixed $a$, varying $\kappa_*$ changes both $\eps$ and $\EL$ because $\kappa_*L$ is constant. With primes denoting derivatives with respect to $\eps$, we obtain
\begin{equation}
 L\ct_2=8\pi e^\eps b',\qquad
 L^2\ct_3=b+\tfrac12 b'.\label{contactsExact}
\end{equation}
The contacts are related by scale invariance. With $x=-1/a$, homogeneity gives $(x\partial_x+\partial_{\ln\kappa_*})E_3=2E_3$. Using Eqs.~\eqnumref{adiabatic} and \eqnumref{adiabaticthree} then yields
\begin{equation}
 \ct_3+\frac{\ct_2}{16\pi a}=-\frac{mE_3}{\hbar^2}.
\end{equation}
At threshold this reduces to $\ct_3=-\ct_2/(16\pi a_-)$ (see Supplemental Material, Sec.~S5.D \cite{sm}, for a comparison with Ref.~\cite{driscoll}).

\subsection{Finite contacts at dissociation}
Only the linear term in $b$ contributes to the contacts at dissociation. With the derivative bounds specified in Sec.~\ref{bridge}, Eq.~\eqnumref{contactsExact} gives
\begin{align}
 L\ct_2(0^+)&=8\pi S\simeq 24.71773582,\label{pairlimit}\\
 L^2\ct_3(0^+)&=S/2\simeq 0.4917437296.\label{limits}
\end{align}
The limiting pair contact agrees with Driscoll's result \cite{driscoll} and provides the independent check on $c_2$ discussed in Sec.~\ref{indirect}.

Both contacts remain finite even as the mean-square radius diverges. The contacts probe short distances, whereas the radius is sensitive to the $\rho^{-4}$ tail \cite{halo,sm}. In six relative dimensions this tail contributes $\int\dd\rho/\rho^3$ to the norm but $\int\dd\rho/\rho$ to the second moment, up to constant factors.

\begin{figure*}[t]
\hypertarget{float.contactfig}{}
\includegraphics[width=\textwidth]{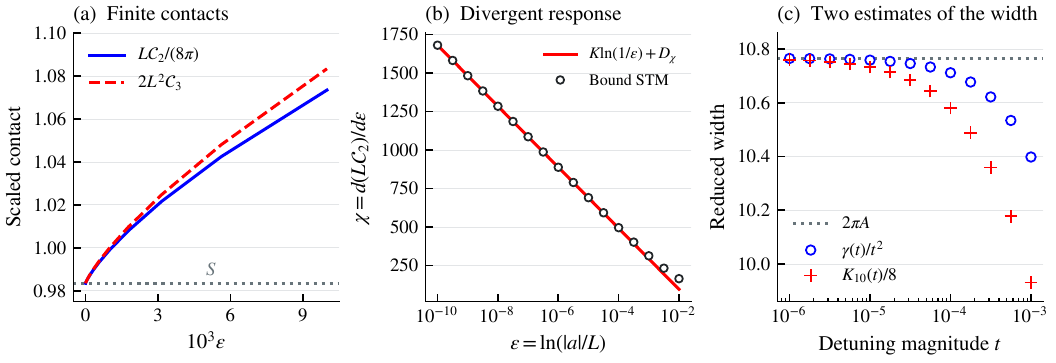}
\caption{Bound-state contacts and breakup width. (a) $L\ct_2/(8\pi)$ and $2L^2\ct_3$ tend to the same limit $S$ (dotted line). (b) The pair-contact response $\chi$ diverges logarithmically. The line includes the offset $D_\chi$. (c) The difference $K_{10}(t)=[\chi(t/10)-\chi(t)]/\ln 10$ removes this offset. Independent STM calculations of $K_{10}(t)/8$ below threshold and $\gamma(t)/t^2$ above threshold approach the same limit $W_0$ (dotted line).}
\label{contactfig}
\end{figure*}

\subsection{Logarithmic divergence of the contact response}
Write $h=\ln\eps$. For the error estimates in this subsection we assume that the remainder $R_3$ in Eq.~\eqnumref{energy} satisfies $R_3^{(j)}=O(\eps^{4-j}h^3)$ for $j=1,2$. Using the normalization of \floatlink{Fig.~}{contactfig}[(a)], Eq.~\eqnumref{contactsExact} gives
\begin{align}
 \frac{L\ct_2}{8\pi}
 &=S+\eps(S-A-2B-2Ah)\notag\\
 &\quad+\eps^2\big[F_2(h)+S/2-A\big]+O(\eps^3 h^3),
 \label{pairseries}\\
 2L^2\ct_3
 &=S+\eps(2S-A-2B-2Ah)\notag\\
 &\quad+\eps^2 F_2(h)+O(\eps^3 h^3).
 \label{tripleseries}
\end{align}
Both expansions contain the quadratic polynomial
\begin{equation*}
 F_2(h)=3Ph^2+(2P+3Q-2A)h+Q+3T_3-2B .
\end{equation*}
Although the $\eps\ln\eps$ terms vanish at dissociation, their derivatives diverge. Since $\dd\eps=\dd\ln|a|$ at fixed $\kappa_*$, we characterize this singularity by the dimensionless pair-contact response
\begin{equation}
 \chi(\eps)=\frac{\dd(L\ct_2)}{\dd\eps}.
\end{equation}
By Eq.~\eqnumref{contactsExact}, $\chi=8\pi e^\eps(b'+b'')$. The divergence comes from the energy curvature $b''$. Through first order in $\eps$ we obtain
\begin{align}
 \chi={}&K\ln(1/\eps)+D_\chi\notag\\
 &+\eps(K_1 h^2+K_2 h+K_3)+O(\eps^2 h^3),\label{response}\\
 K={}&16\pi A\simeq 86.12792335,\label{responseK}\\
 D_\chi={}&8\pi(S-3A-2B)\simeq-302.39928,\\
 K_1={}&48\pi P\simeq 853.62679.\label{responseKone}
\end{align}
The remaining coefficients are
\begin{align*}
 K_2&=8\pi(10P+6Q-4A),\\
 K_3&=8\pi(S-4A-4B+2P+5Q+6T_3).
\end{align*}
The derivative of $L^2\ct_3$ likewise diverges as $A\ln(1/\eps)$. We obtain the STM results in \floatlink{Fig.~}{contactfig}[(a),(b)] by implicit differentiation of the STM equation (Supplemental Material, Secs.~S5.A and S5.D \cite{sm}). The offset $D_\chi$ cancels in the difference in panel (c).

\begin{table}[t]
\hypertarget{float.fits}{}
\caption{Independent STM fits using the 11 pole detunings and 25 bound-state detunings nearest threshold on each grid. All five coefficients vary freely. The quoted precision reflects the sensitivity to the fit window (Supplemental Material, Sec.~S5.D \cite{sm}). We form the ratios before rounding.}
\label{fits}
\begin{ruledtabular}
\begin{tabular}{lrrrrr}
 & $W_0$ & $W_1$ & $W_2$ & $K$ & $K_1$\\
\hline
Sharp, 6 &10.76599&71.13&112.1&86.12792&854\\
Smooth, 6&10.76599&71.14&112.2&86.12792&853\\
Sharp, 7 &10.76599&71.13&112.1&86.12792&854\\
Prediction&10.76599&71.14&112.2&86.12792&854\\
\end{tabular}
\end{ruledtabular}
\end{table}

\section{Inferring the lifetime from a bound trimer}
\label{bridge}
\subsection{One energy expansion on both sides}
The response and width probe the same singularity of the trimer energy. Differentiation exposes the logarithm below threshold, while continuation gives it an imaginary part above threshold. Through cubic order the leading logarithms contribute
\begin{equation}
 \begin{array}{ccc}
 b(\eps) & \chi(\eps) & \gamma(\delta)\\[2pt]
 -A\eps^2\ln\eps & 16\pi A\ln(1/\eps) & 2\pi A\delta^2\\
 P\eps^3\ln^2\eps & 48\pi P\eps\ln^2\eps & 4\pi P\delta^3\ln\delta .
 \end{array}
\end{equation}
The common factor in each row cancels from the ratio of the response and width coefficients. Predicting the coefficients and relating them require distinct assumptions.

\emph{Matching.} The predictions for $S,A,P$ in Eqs.~\eqnumref{slope}--\eqnumref{P} require regular exterior matching and control of the mode cutoff at the order used. The local bounds in Secs.~S2.E and S6.D of Ref.~\cite{sm} do not control the full exterior inverse.

\emph{Differentiation.} Let $R_n$ be the remainder in Eq.~\eqnumref{energy} after truncation at order $n=2$ or $3$. On the bound side we require $R_n^{(j)}=o(\eps^{n-j})$ for $j=1,2$ as $\eps\to0^+$.

\emph{Continuation.} On the resonance side we require $R_n=o(|\eps|^n)$ in a sector reaching Eq.~\eqnumref{outgoing} on the same branch. Accuracy on the real axis and tests of angular convergence alone cannot establish these derivative and continuation bounds.

Given the energy expansion, the leading relation requires only the derivative and continuation bounds at $n=2$. Eliminating $A$ and using $\tau=\hbar/\Gamma$ gives
\begin{equation}
\lim_{\delta\to0}\frac{\hbar}{\EL\,\tau(\delta)\,\delta^2}
 =\frac18\lim_{\eps\to0}\frac{\chi(\eps)}{\ln(1/\eps)}.
 \label{bridgeeq}
\end{equation}
The factor $1/8$ follows from the contact convention in Eq.~\eqnumref{adiabatic} and the full width $\Gamma=-2\,\mathrm{Im}\,E_{\rm pole}$. Thus $K$ fixes the leading lifetime on the same branch at fixed $\kappa_*$. Inverting Eq.~\eqnumref{width} gives the first corrections,
\begin{equation}
 \tau(\delta)=\frac{8\hbar}{\EL K\delta^2}
 \left[1-\delta\frac{W_1\ln\delta+W_2}{W_0}
 +O(\delta^2\ln^2\delta)\right].
 \label{lifetimeseries}
\end{equation}

\subsection{Tests of the two coefficient ratios}
Eliminating $A$ and $P$ from Eqs.~\eqnumref{widthzero}, \eqnumref{widthlog}, \eqnumref{responseK}, and \eqnumref{responseKone} gives
\begin{equation}
K=8W_0,\qquad K_1=12W_1.\label{two}
\end{equation}
The first relation is illustrated in \floatlink{Fig.~}{contactfig}[(c)]. The second connects the $\eps\ln^2\eps$ term in $\chi$ to the $\delta^3\ln\delta$ term in $\gamma$. The central fits in \floatlink{Table~}{fits} give $11.996<K_1/W_1<12.002$.

The ratio $K_1/W_1=12$ holds for any common nonzero $P$, including that obtained by iterating $c_{4L}$ alone. The value of $W_1$ tests $c_{6LL}$ separately (Sec.~\ref{poletest}).

The same argument extends to higher orders. For a term $b_n\eps^n\ln^{n-1}\eps$ in $b$ with $n\ge2$, assuming the derivative and continuation bounds at that order, we obtain
\begin{align}
 {}[\eps^{n-2}\ln^{n-1}\eps]\,\chi&=8\pi n(n-1)b_n,\\
 {}[\delta^n\ln^{n-2}\delta]\,\gamma&=2\pi(-1)^{n+1}(n-1)b_n.
\end{align}
Here brackets denote coefficient extraction. Lower logarithms cannot affect the ratio $4n(-1)^{n+1}$ when $b_n\ne0$. At $n=2$ the convention $\ln(1/\eps)$ in Eq.~\eqnumref{response} changes $-8$ to $8$. Under regular matching, Eq.~\eqnumref{rec} and series inversion determine $b_n$. The two relations in Eq.~\eqnumref{two} require the expansion only through cubic order.

\section{Conclusions}
The first nonanalytic term in the Efimov function, $\theta^4\ln\theta$, has the form expected from three-body threshold theory \cite{ko}. We have determined its coefficient from the zero-energy STM solution. Under regular matching, four coupled rapidity modes suffice to determine the leading logarithm at each higher order. Combining this recursion with high-precision trimer spectra, we obtain the threshold expansion through twelfth order. The same method can in principle be extended to higher orders.

Both contacts remain finite at dissociation even as the mean-square radius diverges. The logarithmic divergence of the pair-contact response determines the leading breakup width. At fixed three-body parameter and with negligible loss to deep dimers, the lifetime is $\tau\sim8\hbar/(\EL K\delta^2)$. Independent STM calculations support $K=8W_0$ and $K_1=12W_1$ and resolve the contribution of the sixth-order double logarithm to $W_1$.

Further work is needed to control the matching uniformly as the number of modes increases and to establish the convergence domain of the grouped expansion. A further question is whether finite-range corrections \cite{kg,jirange} cancel in either coefficient ratio. An experimental test requires measuring the trimer contact as a function of $a$, for example by spectroscopy \cite{wild} or interferometry \cite{fletcher}, and separating the intrinsic width from thermal broadening and loss to deep dimers \cite{bh,wacker,rem}.

\section*{Code availability}
The numerical code is available as ancillary material with the arXiv version of this article.

\section*{Acknowledgments}
We thank Shina Tan for helpful discussions.

The author used the large language model GPT-6.3 Astra to assist with analytical derivations, figure plotting, and optimization of numerical codes. Starting from the author's initial threshold calculation, the AI assisted in extending the expansion. The results were checked against independent numerical solutions of the STM equation. The author takes full responsibility for the content of this work.

\bibliography{references}
\end{document}


\renewcommand{\theequation}{S\arabic{equation}}
\renewcommand{\thefigure}{S\arabic{figure}}
\renewcommand{\thetable}{S\arabic{table}}
\renewcommand{\thesection}{S\arabic{section}}
\renewcommand{\thesubsection}{\thesection.\Alph{subsection}}
\renewcommand{\thesubsubsection}{\thesubsection.\arabic{subsubsection}}
\makeatletter
\renewcommand{\p@subsection}{}
\renewcommand{\p@subsubsection}{}
\makeatother

\title{Supplemental Material for\texorpdfstring{\\}{ }\emph{Logarithmic structure of the Efimov function and universal relations at the three-atom threshold}}
\author{Zipeng Wang}
\email{zipengwang@pku.edu.cn}
\affiliation{Independent Researcher, Shanghai 200023, China}
\maketitle

\newcommand{\articleRef}[2]{%
  \nocite{#2}%
  \expandafter\def\csname articleRef:#2\endcsname{\standardBibitem[#1]{#2}}}
\articleRef{1}{ef}
\articleRef{2}{ef73}
\articleRef{3}{bh}
\articleRef{4}{ne}
\articleRef{8}{gg}
\articleRef{9}{gogolin}
\articleRef{10}{mora}
\articleRef{11}{cw}
\articleRef{15}{wc}
\articleRef{16}{driscoll}
\articleRef{18}{yft}
\articleRef{19}{del}
\articleRef{22}{wacker}
\articleRef{23}{rem}
\articleRef{28}{stm}
\articleRef{31}{bhv}
\articleRef{32}{danilov}
\articleRef{34}{tan}
\articleRef{35}{bhm}
\articleRef{36}{mest}
\articleRef{37}{mestrom21}
\articleRef{38}{thesis}
\articleRef{39}{bhdeep}
\articleRef{40}{iiks}
\articleRef{41}{tw}
\articleRef{42}{bornemann}
\articleRef{43}{bhloss}
\articleRef{44}{halo}

\section{Radial law and threshold expansion}\label{conventions}
We consider three identical bosons of mass $m$ with zero-range interactions at fixed three-body parameter $\kappa_*$. We neglect loss to deep dimers except in the rate comparison of Sec.~\ref{earlier}. On a given branch, dissociation at $a_-<0$ sets the scales $L=|a_-|$ and $E_L=\hbar^2/(mL^2)$. We use radians and natural logarithms. The symbols $C_n$ denote leading logarithmic coefficients and $\mathcal C_2,\mathcal C_3$ denote integrated contacts. Reference numbers follow the article.

For a bound trimer of energy $E_3=-\hbar^2\kappa^2/m$ relative to three free atoms, put $1/a=H\cos\xi$ and $-\kappa=H\sin\xi$. The three-atom threshold, unitarity, and the atom-dimer threshold correspond to $\xi=-\pi,-\pi/2,-\pi/4$, respectively. The binding wave number at unitarity is $\kappa_n=\kappa_*e^{-n\pi/s_0}$, with $s_0=1.0062378251\ldots$ \cite{ef,ef73}.

To fix the phase convention, consider the reduced radial wave in the interval $\rho\ll\min(|a|,1/\kappa)$ \cite{bh,gg},
\begin{equation}
 f(\rho)\propto\sqrt{\rho}\big[A_{\rm out}(H\rho)^{\ii s_0}
 +A_{\rm in}(H\rho)^{-\ii s_0}\big].
\end{equation}
Complete reflection gives $A_{\rm in}/A_{\rm out}=e^{\ii\phi(\xi)}$. The pair conditions leave one short-distance phase free \cite{danilov,bhv}. Matching to $\sqrt{\rho}\sin[s_0\ln(\rho/\rho_0)]$ gives the same ratio as $-(H\rho_0)^{2\ii s_0}$. Dividing by its unitary value eliminates $\rho_0$. Following the phase continuously on branch $n$ yields
\begin{equation}
 \Delta(\xi)=\phi(\xi)-\phi(-\pi/2)=2s_0\ln[H_n(\xi)/\kappa_n],\qquad H_n^2=a^{-2}+\kappa^2 .
 \label{definition}
\end{equation}
Increasing $n$ by one divides $H_n$ and $\kappa_n$ by the same factor $e^{\pi/s_0}\simeq22.7$, leaving $\Delta$ unchanged. At $\xi=-\pi$ we have $H_n=1/L$, hence $\kappa_n L=e^{-\Delta(-\pi)/(2s_0)}$.

\emph{Threshold expansion.}
Let $\theta=\xi+\pi$ in radians, $\ell=\ln\theta$, and $\Delta_0=\Delta(-\pi)$. Using row $2n$ of Table~\externalfloatnum{I} of the article, form the phase change directly as
\begin{equation}
 \Delta_{2N}(\theta)-\Delta_0=\sum_{n=1}^N\theta^{2n}P_{n-1}(\ell),\qquad
 P_{n-1}(\ell)=\sum_{k=0}^{n-1}c_{2n,k}\ell^k .
 \label{trunc}
\end{equation}
Here $n$ counts angular orders. We write $c_{2n}=c_{2n,0}$, $c_{4L}=c_{4,1}$, $c_{6LL}=c_{6,2}$, and $C_n=c_{2n,n-1}$ for $n\ge2$. Section~\ref{leadingsection} determines $c_2$ and all $C_n$ under the assumptions of Sec.~\ref{scope}. The leading omitted term beyond twelfth order is $C_7\theta^{14}\ell^6$ if matching holds through order fourteen. Errors in fitted or rounded coefficients enter at their own angular orders (Sec.~\ref{deep}). A shift in phase origin changes only $\Delta_0$, whereas using $\ln(\theta/\theta_0)$ shifts the fourth-order constant to $c_4+c_{4L}\ln\theta_0$.

For $a<0$, put $\epsilon=\ln(|a|/L)$, $r=e^{-\epsilon}$, and $b=-E_3/E_L=(\kappa L)^2$. Subtracting Eq.~\eqnumref{definition} at dissociation gives
\begin{align}
 \tan\theta&=\sqrt b/r,\qquad \Delta-\Delta_0=s_0\ln(r^2+b),\label{exact}\\
 \epsilon&=-\ln\cos\theta-\frac{\Delta-\Delta_0}{2s_0},\qquad
 b=e^{-2\epsilon}\tan^2\theta .\label{rad}
\end{align}
Thus $b\sim\theta^2\sim S\epsilon$, with $S=2s_0/(s_0-c_2)$. The first logarithm $\theta^4\ell$ generates the $\epsilon^2\ln\epsilon$ term in the energy (Sec.~\ref{inversion}). \floatlink{Figure~}{comparison} compares finite truncations with the Skorniakov--Ter-Martirosian (STM) spectrum.

\begin{figure}[htbp]
\hypertarget{float.comparison}{}
 \centering
 \includegraphics[width=.94\linewidth]{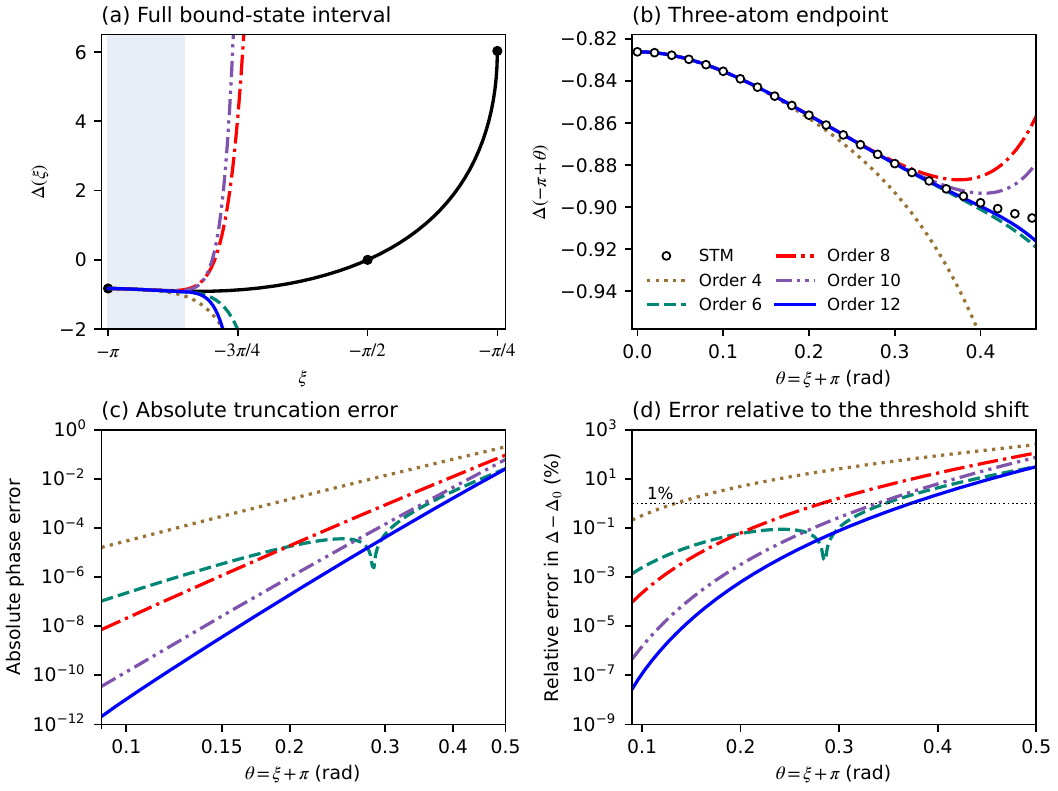}
 \caption{(a) STM phase and truncations of Eq.~\eqnumref{trunc} through order 12. (b) Shaded interval enlarged, with independent STM solutions (circles). (c) Absolute phase error. (d) Error relative to the phase change from threshold, with a dotted line at $1\%$. In (c) and (d), the sharp dip at $\theta\simeq0.2851$ rad marks a zero crossing of the signed sixth-order truncation error (Sec.~\ref{errorcancellation}). All curves use the same endpoint. The legend in (b) applies throughout.}
 \label{comparison}
\end{figure}

\section{Rapidity modes and logarithmic power counting}\label{rapidity}
\subsection{Pair boundary condition and spectator momentum}
In the center-of-mass frame the wave vectors are $\mathbf P$ and $-\mathbf P/2\pm\mathbf u$. Write $s=\sqrt3/2$ and $\alpha_P^2=\kappa^2+s^2P^2$. The component $F(P)e^{-\alpha_P r_{12}}/r_{12}$ contributes $-\alpha_P F(P)$ to the constant term of the Bethe--Peierls condition. The two exchanged components must therefore supply $(\alpha_P-1/a)F(P)$. Integrating their Fourier amplitudes $4\pi F(|-\mathbf P/2\pm\mathbf u|)/(u^2+\alpha_P^2)$ at $r_{12}=0$ gives
\begin{equation}
 (\alpha_P-1/a)F(P)=\frac1{\pi^2}\int
 \frac{F(P')\,\dd^3P'}{P^2+P'^2+\mathbf P\cdot\mathbf P'+\kappa^2} .
\end{equation}
The prefactor is $2(4\pi)/(2\pi)^3$. Angular integration yields $4\pi\operatorname{arctanh}[PP'/(P^2+P'^2+\kappa^2)]/(PP')$. In units of $\gamma_c=1/(sL)$, with $q=P/\gamma_c$, $p=P'/\gamma_c$, and $\mu=1-r$, the STM equation \cite{stm} becomes
\begin{equation}
 (1-\mu+\sqrt{q^2+b})F_b(q)=\frac4{\pi s q}\int_0^\infty pF_b(p)
 \operatorname{arctanh}\frac{pq}{p^2+q^2+s^2b}\,\dd p .
 \label{stm}
\end{equation}
We impose the three-body phase at large momentum. A sharp cutoff $\Lambda$ replaces the upper limit by $sL\Lambda$.

\subsection{Rapidity transformation and mode equations}
Rescale the momenta by $1/r$, so that $q=s|a|P$ and $\lambda=\sqrt b/r=\kappa|a|=\tan\theta$. Dividing Eq.~\eqnumref{stm} by $r$ and absorbing a constant into $F$ gives
\begin{equation}
 (1+\sqrt{q^2+\lambda^2})F(q)=\frac4{\pi s q}\int_0^\infty pF(p)
 \operatorname{arctanh}\frac{pq}{p^2+q^2+s^2\lambda^2}\,\dd p .
 \label{rapstm}
\end{equation}
Set $q=\lambda\sinh x$, $p=\lambda\sinh y$ \cite{gogolin}, and extend $g(x)=(1+\lambda\cosh x)qF(q)$ by odd reflection. With $A_\pm=1/[2\cosh(x\pm y)]$,
\begin{equation}
 pF(p)\,\dd p=w(y)g(y)\,\dd y,\qquad
 \frac{pq}{p^2+q^2+s^2\lambda^2}=\frac{A_- - A_+}{1-A_-A_+}.
\end{equation}
The difference formula for $\operatorname{arctanh}$ combines the two half-line contributions into
\begin{equation}
 g=K*(w g),\qquad w(x)=\frac{\lambda\cosh x}{1+\lambda\cosh x},\qquad
 K(x)=\frac4{\pi s}\operatorname{arctanh}\frac1{2\cosh x} .
 \label{conv}
\end{equation}
The multiplier on $e^{zx}$ is
\begin{equation}
 \widehat K(z)=\int_{\mathbb R}K(x)e^{-zx}\dd x
 =\frac{8\sin(\pi z/6)}{\sqrt3 z\cos(\pi z/2)},\qquad
 \mathcal L(z)=\widehat K(z)-1,\quad \mathcal L(\ii s_0)=0 .
\end{equation}
We use the integral for $|\operatorname{Re}z|<1$ and its meromorphic continuation elsewhere.

\emph{Local modes.}
Expanding the logarithms in $e^{-|x|}$ gives $K(x)=\sum_{m=1,3,\ldots}k_m e^{-m|x|}$ for $x\ne0$, with
\begin{equation}
 r_m=\mathop{\rm Res}_{z=m}\widehat K(z)=-\frac{16\sin(\pi m/6)}{\sqrt3\pi m\sin(\pi m/2)},\qquad
 k_m=-r_m,\qquad r_{-m}=-r_m .
\end{equation}
The series converges absolutely in $L^1$ since $k_m=O(m^{-1})$ and $\|e^{-m|x|}\|_1=2/m$. For $m>0$ set
\begin{equation}
 y_m=k_m\int_x^\infty e^{m(x-t)}w(t)g(t)\dd t,\qquad
 y_{-m}=k_m\int_{-\infty}^x e^{-m(x-t)}w(t)g(t)\dd t.
\end{equation}
Differentiation and odd reflection yield, for signed odd indices,
\begin{equation}
 y'_m=m y_m+r_m w(x)g(x),\qquad g=\sum_j y_j,\qquad y_{-m}(x)=-y_m(-x).
 \label{modes}
\end{equation}

\subsection{Resonances on the matching interval}

Fix $\lambda\ll\eta\ll1$. On $0\le x\le T=\ln(2\eta/\lambda)$ set $U=\lambda e^x/2$, $V=\lambda e^{-x}/2$. Then $q=U-V$, $UV=\lambda^2/4$, and $w=(U+V)/(1+U+V)$ has a convergent expansion in $U,V$. At $T$ we have $(U,V)=(\eta,\lambda^2/(4\eta))$. For fixed $x-T\ge0$ the exterior coefficients are regular in $t=\lambda^2$.

In Eq.~\eqnumref{modes}, a monomial $U^pV^q$ shifts the exponent of mode $j$ to $h=j+p-q$. Here $p,q$ count powers and $m,i,j$ denote signed odd mode indices. The response in mode $m$ is proportional to
\begin{equation}
 \int_0^x e^{m(x-y)}e^{hy}\dd y=
 \begin{cases}(e^{hx}-e^{mx})/(h-m),&h\ne m,\\
 x e^{mx},&h=m .
 \end{cases}
\end{equation}
Only the resonance $h=m$ accumulates a factor $x$, hence a logarithm at $x=T$. To absorb the nonresonant exponentials into a change of basis, put $D_{ij}=i\delta_{ij}$, $C_{ij}=r_i$ and $y=P(U,V)z$, where $P_{00}=\id$ and subscripts $pq$ extract coefficients of $U^pV^q$. We require
\begin{equation}
 z'=(D+N)z,\qquad N_{00}=0,\qquad
 (N_{pq})_{ij}=0\quad\text{unless }p-q=i-j .
 \label{selection}
\end{equation}
Substitution gives $(U\partial_U-V\partial_V)P=[D,P]+wCP-PN$. At positive total degree set $B_{pq}=[wCP-(P-\id)N]_{pq}$, which involves only lower degrees. For $\nu=p-q-i+j$ take
\begin{equation}
 \big((P_{pq})_{ij},(N_{pq})_{ij}\big)=
 \begin{cases}
 (0,(B_{pq})_{ij}),&\nu=0,\\
 ((B_{pq})_{ij}/\nu,0),&\nu\ne0 .
 \end{cases}
\end{equation}
Reversing all indices and interchanging $U,V$ preserves this recursion, so at $x=0$ the condition $z_-=-z_+$ follows from $U=V$. We order both blocks by increasing absolute index. The retained terms have even $p+q$, and $e^{(p-q)x}$ cancels $e^{(j-i)x}$ in the equation for $e^{-Dx}z$. Its constant generator is
\begin{equation}
 M(\lambda)=\sum_{d\ge1}\lambda^{2d}M_d,\qquad
 M_d=2^{-2d}\sum_{p+q=2d}N_{pq}.
 \label{M}
\end{equation}

\subsection{Even powers and logarithmic degree}\label{powercount}
Let $R$ map the positive components of $e^{-Dx}z$ to the negative ones. Propagation by $e^{xM}$ gives
\begin{equation}
 R'=M_{-+}+M_{--}R-RM_{++}-RM_{+-}R,\qquad R(0)=-\id .
 \label{ric}
\end{equation}
Each power of $T$ in $e^{TM}$ costs at least one power of $t$. Inverting the positive block preserves this count since the block is the identity at $t=0$. Restoring $e^{Dx}$ gives the map $z_+\mapsto z_-$ at matching,
\begin{equation}
 Y_{ij}=\left(\frac{\lambda}{2\eta}\right)^{i+j}R_{ij}(T),\qquad i,j=1,3,\ldots .
 \label{Y}
\end{equation}
The prefactor supplies at least one power of $t$ without a logarithm. Thus $[t^n]Y$ has degree at most $n-1$ in $T$. Only $Y_{11}$ can attain that degree. For example, $Y_{13}$ and $Y_{31}$ have a $t^2$ prefactor and zero initial off-diagonal entries, so they start at $t^3T$.

Treat $Y$ as independent boundary data at fixed $t$. Transforming back with $P(\eta,t/(4\eta))$ and solving the exterior problem defines $\varphi(t,Y)$ through the tail $F(q)\propto q^{-2}\sin(s_0\ln q+\varphi)$. Let $\varphi_0=\varphi(0,0)$. On the physical branch $Y=Y(T)$, the change of momentum unit to $1/(s|a|)$ at fixed short-distance phase requires $\varphi-\varphi_0=-s_0\epsilon$. By Eq.~\eqnumref{exact},
\begin{equation}
 \mathcal P_\eta(t,Y)=s_0\ln(1+t)+2[\varphi(t,Y)-\varphi_0],\qquad
 \Delta-\Delta_0=\mathcal P_\eta(t,Y(T)).
 \label{phaseX}
\end{equation}
Expand $\mathcal P_\eta$ in $(t,Y)$ before inserting $Y=\sum_{k\ge1}t^kY_k(T)$. Collecting powers of $t$ at fixed formal $T$ gives
\begin{equation}
 [t^n]\mathcal P_\eta=\sum_{p+k_1+\cdots+k_j=n}
 \frac{\partial_t^p\partial_Y^j\mathcal P_\eta(0,0)}{p!\,j!}
 [Y_{k_1},\ldots,Y_{k_j}] ,
 \label{match}
\end{equation}
where $p,j\ge0$ and $k_i\ge1$. A product of $j$ boundary factors has at most $\sum_i(k_i-1)=n-p-j$ logarithms. The pure exterior term ($j=0$) has none. Hence only the linear response to $Y_{11}$ contributes to the highest logarithm for $n\ge2$. The substitution $\lambda=\tan\theta$ preserves even powers and logarithmic degrees since $\ln(\tan\theta/\theta)$ is analytic in $\theta^2$.

\subsection{Assumptions and scope of the matching argument}\label{scope}
For a fixed truncation order we make three assumptions.
\begin{enumerate}
 \item At fixed small $\eta$, the expansions of the local basis and boundary transfer have remainders uniformly smaller than the last retained order as $T$ grows.
 \item On the chosen branch the exterior phase is regular in $(t,Y)$ at zero. Through twelfth order a Taylor expansion of degree six with a strictly higher-power remainder suffices.
 \item The coefficients and the corresponding remainder estimates have a controlled limit as the mode cutoff is removed.
\end{enumerate}

For finitely many modes, Sec.~\ref{continuation} gives a local majorant. A local estimate also survives the mode limit. In the maximum column-sum norm, division by the nonzero $\nu$ bounds the contribution of $CP$ by a constant times $\|P\|$, uniformly in $p-q$, by Cauchy--Schwarz and $\sum_i|r_i|^2<\infty$. There is at most one resonant row per column. The positive diagonal evolution is unbounded on the infinite sequence space, however, and this estimate leaves the exterior inverse uncontrolled. The coefficient formulas are conditional at each order. The two ratios in Sec.~\ref{crossingtests} require only finite-order bounds on the energy, its derivatives and its continuation.

\section{Normalization and recursion of the leading logarithms}\label{leadingsection}
To obtain $T^{n-1}$ at order $\lambda^{2n}$ in Eq.~\eqnumref{phaseX}, we must iterate $M_1$ exactly $n-1$ times in $Y_{11}$. Every leading logarithm therefore carries the same exterior derivative $\partial_{Y_{11}}\mathcal P_\eta(0,0)$.

\subsection{Why four modes suffice}\label{fourmodes}
At degree one $(P_{10})_{ij}=r_i/(1-i+j)$ and $(P_{01})_{ij}=r_i/(-1-i+j)$. Two steps change the exponent by $0$ or $\pm2$. Summing over the intermediate index gives $\sum_i r_i/(z-i)=\widehat K(z)$, from which the quadratic term of $w$ subtracts one. Equation~\eqnumref{selection} leaves only
\begin{equation}
 (M_1)_{jj}=\tfrac14 r_j[\mathcal L(j-1)+\mathcal L(j+1)],\qquad
 (M_1)_{j\pm2,j}=\tfrac14 r_{j\pm2}\mathcal L(j\pm1).
\end{equation}
Since $\mathcal L(2)=-3$ and $\mathcal L(4)=0$, modes 1 and 3 couple but modes 3 and 5 decouple. Reflection gives the same result for negative indices. This closure relies on the full intermediate sum. Truncating the kernel to two pairs at the outset would shift the zero at 4.

With $u=2/(\pi\sqrt3)$ and $v=\mathcal L(0)=4\pi/(3\sqrt3)-1$, the limiting block in the order $(1,3,-1,-3)$ is
\begin{equation}
 M_1=u\begin{pmatrix}A&B\\-B&-A\end{pmatrix},\qquad
 A=\begin{pmatrix}3-v&3\\-2&-2\end{pmatrix},\qquad
 B=\begin{pmatrix}-v&0\\0&0\end{pmatrix}.
\end{equation}
For $\tau=u\lambda^2 x$ the leading part of Eq.~\eqnumref{ric} is $\dd R/\dd\tau=-B-AR-RA-RBR$. With $D_*=A-B$, the identities $D_*^2=D_*$ and $D_*BD_*=-3vD_*$ make the line $R=-\id+fD_*$ invariant. Substitution yields
\begin{equation}
 f'=2-2f+3vf^2,\qquad f(0)=0 .
\end{equation}
Thus $f'(0)=2$, $f''(0)=-4$ and $R_{11}=-1+3f$. For $\tau_T=u\lambda^2T$ this gives
\begin{equation}
 \frac{4\eta^2}{\lambda^2}Y_{11}^{\rm lead}
 =-1+3f(\tau_T)=-1+6\tau_T-6\tau_T^2+O(\tau_T^3).
 \label{Ylead}
\end{equation}
The superscript retains only the highest power of $T$ at each order. With $T=\ln(2\eta)-\ln\lambda$, the ratio of the first two logarithmic coefficients gives $c_{6LL}/c_{4L}=u$.

\subsection{Normalization from the zero-energy phase}
\label{seed}
The scalar equation fixes the ratios of the leading logarithms. Their scale follows from the exterior phase response to $Y_{11}$. Take $\lambda\to0$ at fixed $X=x+\ln(\lambda/2)$. With $t=\lambda^2$ and $p=e^X$, we have $U=p$, $V=t/(4p)$, and $q=p-t/(4p)\to p$. The matching point stays at $p=\eta$ and the weight becomes
\begin{equation}
 w_t(X)=\frac{p+t/(4p)}{1+p+t/(4p)} .
 \label{transweight}
\end{equation}
As $t\to0$ the left endpoint $X=\ln(\lambda/2)$ tends to $-\infty$. Write the real solution on the limiting full line as $g_0(X)=p(1+p)F(p)$, and define
\begin{equation}
 F_0=F(0),\quad I=\int_0^\infty p^2F(p)^2\dd p,\quad
 J=\int_0^\infty F(p)^2\dd p .
 \label{norms}
\end{equation}
At the two ends, $g_0\sim F_0p$ as $X\to-\infty$ and $g_0\sim A\sin(s_0X+\varphi_0)$ as $X\to+\infty$.

Equation~\eqnumref{Ylead} fixes $[t]Y_{11}=-1/(4\eta^2)$ and $[t^2\ln\lambda]Y_{11}=-3u/(2\eta^2)$, where brackets extract coefficients. For either monomial $h=t$ or $t^2\ln\lambda$, the bilinear form in Sec.~\ref{phasecurrent} gives
\begin{equation}
 \frac{I}{s_0}[h]\varphi
 =\int_{\mathbb R}g_0^2([h]w_t)\,\dd X
 +\frac{F_0^2}{k_1}\lim_{\eta\to0}\eta^2[h]Y_{11}.
 \label{twosources}
\end{equation}
We expand $w_t$ at fixed $X$ and $Y_{11}$ at fixed $\eta$ before taking the limit. The boundary term pairs the incident amplitude $F_0\eta$ with the reflected amplitude $F_0\eta[h]Y_{11}$. Translation of $g_0$ fixes $I/s_0$. With $k_1=4u$ we find
\begin{align}
 {}[t]\varphi&=\frac{s_0}{4I}\left(J-\frac{F_0^2}{k_1}\right),\label{varphit}\\
 {}[t^2\ln\lambda]\varphi&=-\frac{3us_0 F_0^2}{2k_1 I}.
 \label{varphi}
\end{align}
Since $\lambda=\tan\theta$, Eq.~\eqnumref{phaseX} yields
\begin{align}
 c_2&=s_0+\frac{s_0}{2I}\left(J-\frac{F_0^2}{4u}\right),\label{rapidquad}\\
 C_2=c_{4L}&=-\frac{3s_0 F_0^2}{4I}.
 \label{rapidnorm}
\end{align}
The normalization of $F$ cancels. Section~\ref{mellin} evaluates the moments using the multiplier $\mathcal L$, the negative of $G$ in Eq.~\externaleq{9} of Ref.~\cite{mora}. With $\omega_0=2\pi s_0$ and the normalization in Eq.~\eqnumref{prod},
\begin{align}
 F_0^2&=\frac{64v}{3\pi^2(\cosh\omega_0-1)},\qquad
 I=\frac{s_0}{\pi\sinh\omega_0},\label{normFI}\\
 J&=\frac1\pi\int_0^\infty
 \frac{|\mathcal L(-1/2+\ii y)|^2}{\cosh\omega_0+\cosh(2\pi y)}\dd y .
 \label{int}
\end{align}
Thus $F_0^2/I=64v\coth(\pi s_0)/(3\pi s_0)$ and $J/I\simeq2.46695750$. In particular,
\begin{equation}
 c_2\simeq -1.040026854001315,\qquad
 C_2=-\frac{16v}{\pi}\coth(\pi s_0).
 \label{analytic}
\end{equation}

\subsection{Generating function}
Put $G(y)=-f(-y)/2$ to account for the sign of $-\ln\lambda$ and normalize the linear term. For $\beta=\sqrt{6v-1}$,
\begin{equation}
 G'=1+2G+6vG^2,\qquad G(0)=0,\qquad
 G(y)=\frac{\tan(\beta y)}{\beta-\tan(\beta y)} .
\end{equation}
Expanding $G=\sum_{j\ge1}g_j y^j$ gives
\begin{equation}
 g_1=1,\qquad
 g_{j+1}=\frac{2g_j+6v\sum_{k=1}^{j-1}g_k g_{j-k}}{j+1}\quad(j\ge1).
 \label{rec}
\end{equation}
To convert Eq.~\eqnumref{Ylead} to angular coefficients, use $-1+3f(\tau_T)=-1-6G(-\tau_T)$. The highest power of $\ln\lambda$ at order $t^n$ comes from replacing each $T$ in $\tau_T^{n-1}$ by $-\ln\lambda$. Hence
\begin{equation*}
 [t^n(\ln\lambda)^{n-1}]Y_{11}=-\frac{3}{2\eta^2}u^{n-1}g_{n-1},\qquad n\ge2 .
\end{equation*}
By Eq.~\eqnumref{match} the phase response is the same at each of these orders. Dividing by the result at $n=2$ cancels this factor. Since $\ln(\tan\theta/\theta)=O(\theta^2)$, we obtain
\begin{equation}
 \boxed{C_n=C_2 u^{n-2}g_{n-1}\quad(n\ge2)},\qquad
 \sum_{n\ge2}C_n\theta^{2n}\ell^{n-1}
 =\frac{C_2}{u}\theta^2G(u\theta^2\ell).
 \label{leading}
\end{equation}
All $g_j$ are positive, so all $C_n$ are negative. For example, $g_2=1$, $g_3=2/3+2v$, $g_4=1/3+4v$, and $g_5=2(1+33v+36v^2)/15$. The next prediction is $C_7=-1.57193576204\ldots$. The formal sum omits lower powers of $\ell$, so its poles alone cannot locate singularities of the full phase.

\subsection{Mellin evaluation of the threshold moments}\label{mellin}
To evaluate the moments $F_0^2$, $I$, and $J$ in Eqs.~\eqnumref{normFI} and \eqnumref{int}, we take the Mellin transform $M(z)=\int_0^\infty p^{z-1}f(p)\,\dd p$ of $f(p)=p^2F(p)$. Here $p=e^X$ and $t=0$, so Eq.~\eqnumref{transweight} gives $w_0g_0=f(p)$. The convolution becomes
\begin{equation}
 (1+p^{-1})f(p)=\frac4{\pi s}\int_0^\infty
 \frac{\dd v}{v}\operatorname{arctanh}\frac{v}{1+v^2}f(pv).
\end{equation}
We use the endpoint behavior of the real zero-energy solution, $f(p)=F(0)p^2+O(p^{2+\nu})$ at zero and $f(p)=a_0p^{\ii s_0}+a_0^*p^{-\ii s_0}+O(p^{-\nu})$ at infinity, for some $\nu>0$. These asymptotics give absolute convergence for $-2<\operatorname{Re}z<0$. Splitting the inverse hyperbolic tangent into the logarithms of $1\pm v+v^2$ and integrating their Mellin transforms by parts gives
\begin{equation}
 M(z-1)=\mathcal L(z)M(z),\quad -1<\operatorname{Re}z<0.
\end{equation}
We continue $M$ by subtracting the two oscillatory terms at large $p$ and the leading power at small $p$ on their respective half lines. This gives a meromorphic extension to a neighborhood of each edge of the strip. The evenness of $\mathcal L$ then implies
\begin{equation*}
 M(z-1)M(-z)=\mathcal L(z)M(z)M(-z)
 =M(z)M(-1-z)
\end{equation*}
near $\operatorname{Re}z=0$. Thus $H(z)=M(z)M(-1-z)$ extends periodically with period one. In $-1<\operatorname{Re}z<0$ both factors are holomorphic. The only possible poles on its edges are simple and equivalent to $\pm\ii s_0$. The endpoint subtractions leave integrable functions of $\ln p$ with uniform decay on compact substrips. Fourier decay of their transforms, together with decay of the explicit pole terms, gives $H(z)\to0$ uniformly as $|\operatorname{Im}z|\to\infty$ in one period.

In the variable $\exp(2\pi\ii z)$, $H$ is therefore meromorphic on the sphere, vanishes at zero and infinity, and has at most two simple poles. These properties determine $H$ up to a multiplicative constant. Evaluation on $\operatorname{Re}z=-1/2$ fixes its sign. Normalizing the constant to unity gives
\begin{equation}
 M(z)M(-1-z)=\frac1{\cosh(2\pi s_0)-\cos(2\pi z)} .
 \label{prod}
\end{equation}

At $z=-1$ the residue of $M(z-1)$ is $F_0$, and that of $\mathcal L(z)$ is $k_1$. Hence $F_0=k_1 M(-1)$. Combining $M(-1)=vM(0)$ with Eq.~\eqnumref{prod} gives $F_0^2=k_1^2v/(\cosh\omega_0-1)$. To evaluate the other moments, use Mellin Parseval in the form
\begin{equation*}
 \int_0^\infty p^{2c-1}|f(p)|^2\dd p
 =\frac1{2\pi}\int_{\mathbb R}|M(c+\ii y)|^2\dd y .
\end{equation*}
The choices $c=-1/2$ and $-3/2$ give $I$ and $J$, respectively. Equation~\eqnumref{prod} supplies $|M(-1/2+\ii y)|^2$ directly. For $J$ the recurrence adds $|\mathcal L(-1/2+\ii y)|^2$. The integral
\begin{equation}
 \int_0^\infty\frac{\dd y}{\cosh\omega_0+\cosh(2\pi y)}
 =\frac{s_0}{\sinh\omega_0}
\end{equation}
then gives the expression for $I$ in Eq.~\eqnumref{normFI}.

\subsection{Phase response in the rapidity modes}\label{phasecurrent}
We derive Eq.~\eqnumref{twosources} for a finite kernel using its oscillation frequency, then take the limit under the assumptions of Sec.~\ref{scope}.

\emph{Conserved bilinear form.} For positive odd $m$, denote the modes at $t=0$ by $a_{\pm m}$ and their variations by $d_{\pm m}$. With primes denoting $X$ derivatives and $g_0=\sum_j a_j$, Eq.~\eqnumref{modes} becomes
\begin{equation*}
 a_m'=ma_m-k_m w_0g_0,\qquad a_{-m}'=-ma_{-m}+k_m w_0g_0 .
\end{equation*}
Varying this pair and summing over positive $m$ gives
\begin{equation}
 \mathcal W(a,d)=\sum_{m>0}\frac{a_m d_{-m}-a_{-m}d_m}{k_m},\qquad
 \partial_X\mathcal W(a,d)=g_0^2\,\delta w .
 \label{Wmode}
\end{equation}
The diagonal terms cancel within each pair and those proportional to $w_0$ cancel in the sum. For a translation $d=a'$, $\delta w=w_0'=p/(1+p)^2$ and the left boundary term vanishes. Hence $\mathcal W(a,a')|_{+\infty}=\int g_0^2w_0'\dd X=I$. With one oscillatory pair, the nondecaying part of a general variation is $(\delta A/A)a+(\delta\varphi/s_0)a'$. Antisymmetry removes the amplitude variation, yielding
\begin{equation}
 \frac{I}{s_0}\,\delta\varphi=
 \mathcal W(a,d)\big|_{-\infty}
 +\int_{\mathbb R}g_0^2\,\delta w\,\dd X .
 \label{phaseresponse}
\end{equation}

\emph{Boundary contributions.} At fixed $p>0$ take $d^{(1)}=[t]a(t)$ and $d^{(L)}=[t^2\ln\lambda]a(t)$. Products of first-order variations contain no logarithm, so both satisfy the linearized equation. By Eq.~\eqnumref{transweight}, $\delta w^{(1)}=1/[4p(1+p)^2]$ and $\delta w^{(L)}=0$, giving integrals $J/4$ and zero in Eq.~\eqnumref{phaseresponse}.

At $p=\eta$, $w_0g_0=O(p^2)$, so only $a_1=F_0p+O(p^2)$ has a linear term. All other modes are $O(p^2)$. For $h=t$ or $t^2\ln\lambda$, the singular part is $[h]a_{-1}=F_0p[h]Y_{11}+O(1)$. The coefficients from Sec.~\ref{seed} therefore give
\begin{equation}
 d_{-1}^{(1)}=-\frac{F_0}{4p}+O(1),\qquad
 d_{-1}^{(L)}=-\frac{3uF_0}{2p}+O(1).
\end{equation}
The basis change at $t=0$ is $\id+O(p)$, and the factor $1/(4p)$ from differentiating $V=t/(4p)$ multiplies an $O(p)$ vector. Both effects change the reflected amplitude by at most $O(1)$ at the orders considered. In the regular positive subspace homogeneous terms decay at least as $p$, while $\delta w^{(1)}g_0$ and the reflected term multiplied by $w_0$ stay bounded. Equation~\eqnumref{Y} injects no other negative mode at either order.

Taking $p\to0$ after coefficient extraction leaves only $a_1d_{-1}/k_1$ in Eq.~\eqnumref{Wmode}, equal to $-F_0^2/(4k_1)$ and $-3uF_0^2/(2k_1)$, respectively. This proves Eqs.~\eqnumref{varphit} and \eqnumref{varphi} under the stated assumptions. The order of limits matters because the expansion of $w_t$ fails near $p=\lambda/2$.

\subsection{Numerical checks of the rapidity normalization}\label{checknormal}
At 40 and 65 decimal digits, Eqs.~\eqnumref{normFI} and \eqnumref{int} agree at the precision shown,
\begin{equation*}
 F_0^2\simeq 0.01105030693851685,\quad
 I\simeq 0.001150291663098353,\quad
 J\simeq 0.002837720646627211 .
\end{equation*}
To test the mode reduction independently, define
\begin{equation*}
 \mathcal L_N(z)=\sum_{j=0}^{N-1}
 \frac{2m_j k_{m_j}\omega_j}{m_j^2-z^2}-1,\qquad m_j=2j+1 .
\end{equation*}
Here $\omega_j=\Pr[X\le N-1-j]$ for $X\sim\mathrm{Binomial}(N-1,0.45)$. The residual at $z=4$ in \floatlink{Table~}{modecheck} measures the coupling between modes 3 and 5 up to the prefactor in Sec.~\ref{fourmodes}.

For the phase check, propagate the outgoing graph $B_+$ of Sec.~\ref{continuation} from $X=32$ to $\ln\eta$ with $w_0=e^X/(1+e^X)$. Here $B_+$ maps negative amplitudes to positive ones. For the reverse boundary map $B$ the phase factor is proportional to $\det(\id-\overline{B_+}B)/\det(\id-B_+B)$. Its phase derivative at $B=0$ with respect to $B_{11}$ is $2\operatorname{Im}(B_+)_{11}=O(\eta^2)$. At fixed mode count the threshold graph is $O(\eta)$ and the basis change is $\id+O(\eta)$, so returning to the original basis introduces only a relative $O(\eta)$ correction to the leading response. Multiplying this derivative by $[t^2\ln\lambda]Y_{11}=-3u/(2\eta^2)$ gives the estimate $c_{4L}\simeq-3u\operatorname{Im}(B_+)_{11}/\eta^2$. With 26 pairs, the absolute errors at $\eta=10^{-5},10^{-7},10^{-9}$ are $2.1\times10^{-4},2.1\times10^{-6},2.1\times10^{-8}$. These tests give no uniform bound on the exterior inverse.

\begin{table}[htbp]
\hypertarget{float.modecheck}{}
\caption{Convergence of the finite-mode multiplier at $z=2$ and $4$. The final column gives the signed deviation of the phase-response estimate from the analytic $c_{4L}$ at $\eta=10^{-9}$. The binomial weights use probability $0.45$.}
\label{modecheck}
\centering
\begin{ruledtabular}
\begin{tabular}{rccc}
$N$ & $|\mathcal L_N(2)+3|$ & $|\mathcal L_N(4)|$ & Estimate minus $c_{4L}$\\
\hline
9 & $5.41\times10^{-4}$ & $6.32\times10^{-3}$ & $-1.8\times10^{-4}$\\
14 & $8.13\times10^{-6}$ & $1.45\times10^{-4}$ & $-1.7\times10^{-6}$\\
20 & $5.38\times10^{-8}$ & $1.44\times10^{-6}$ & $\phantom{-}2.9\times10^{-8}$\\
26 & $3.97\times10^{-10}$ & $1.37\times10^{-8}$ & $\phantom{-}2.1\times10^{-8}$\\
\end{tabular}
\end{ruledtabular}
\end{table}

\section{Spectral fits and accuracy of the threshold expansion}\label{numerics}
We use fixed-angle STM solutions to test the phase and fixed-momentum spectra to extract its threshold coefficients.

\subsection{Fixed-angle solutions of the STM equation}\label{numangles}
In cutoff units put $u_H=H/(s\Lambda)$ and replace $1-\mu$ and $b$ in Eq.~\eqnumref{stm} by $-u_H\cos\xi$ and $u_H^2\sin^2\xi$. Divide the exchange matrix on both sides by the square root of the diagonal term. Label eigenvalues in decreasing order from zero, independently of the reference trimer in the radial law. We vary $\ln u_H$ until the chosen eigenvalue equals one, then use $\Delta=2s_0\ln[u_H(\xi)/u_H(-\pi/2)]$.

We use Gauss--Legendre quadrature on unit log-momentum panels from $-39$ to zero plus a linear panel at the origin. Branch 6 with ten nodes per panel gives the overview in \floatlink{Fig.~}{comparison}[(a)]. Branches 8 and 9 with 12 and 13 nodes per panel agree within $4\times10^{-11}$ rad on the 191 angles of \floatlink{Fig.~}{globalfig}. This grid combines 121 equally spaced points on $[0,3\pi/4]$, 53 on $[0.02,2.34]$, nine logarithmically spaced points from $10^{-5}$ to $0.03$, and eight angles $3\pi/4-10^{-j}$ with $j=2,\ldots,9$.

For \floatlink{Tables~}{range} and \floatlink{}{phaseerrors}, we use branch 7 with 12 nodes per panel and spacing $0.002$ rad from 0 to $0.55$ rad. We subtract a common endpoint and interpolate the first bracketed tolerance crossing from $0.01$ rad onward with piecewise cubic Hermite polynomials. Branch 6 gives the same rounded limits. At $0.10$ rad the twelfth-order error changes from $1.1\times10^{-11}$ rad on branch 7 to $4\times10^{-12}$ rad on branch 6. At $0.20$ rad both give $1.90\times10^{-7}$ rad.

\subsection{High-precision trimer spectra and fitting procedure}\label{fitmethod}
For $a<0$ take $q_i=P_i/\Lambda=e^{-id}$ with integer grid index $i$ and spacing $d$. At fixed $k_b=\kappa/(s\Lambda)$, multiplication by $q_i^{3/2}$ symmetrizes the log-grid equation. The vector $q_i^{3/2}F(q_i)$ has eigenvalue $\widehat\gamma_a=1/(s|a|\Lambda)$ for the matrix
\begin{equation}
 M_{ij}=\frac{4d\sqrt{q_iq_j}}{\pi s} \operatorname{arctanh}\frac{q_iq_j}{q_i^2+q_j^2+s^2 k_b^2} -\delta_{ij}\sqrt{q_i^2+k_b^2}.
\end{equation}
At zero binding the chosen eigenvalue is $\widehat\gamma_c=\gamma_c/\Lambda=1/(sL\Lambda)$, where $\gamma_c=1/(sL)$ as in Sec.~\ref{rapidity}. For $k_b=e^{-md}$ integer shifts in $m$ select blocks of one kernel. With $x=k_b/\widehat\gamma_c=\kappa L$ and $\mu=1-\widehat\gamma_a/\widehat\gamma_c$, Eq.~\eqnumref{exact} gives
\begin{equation}
 \theta=\arctan\frac{x}{1-\mu},\qquad
 \Delta-\Delta_0=s_0\ln[(1-\mu)^2+x^2] .
\end{equation}
We use double precision for the initial eigenvector and preconditioned corrections, scaled integers for residuals and high precision for the final Rayleigh quotient. The eighth- and twelfth-order calculations use 67 and 104 decimal digits for the kernel, scales $10^{92}$ and $10^{130}$, and lower momenta near $e^{-56}\widehat\gamma_c$ and $e^{-79}\widehat\gamma_c$, respectively.

For $d_i=\Delta(-\pi+\theta_i)-\Delta_0$ and $\ell_i=\ln\theta_i$, we minimize
\begin{equation}
 \sum_i\theta_i^{-2w}\left|
 d_i-\sum_{(p,k)\in\mathcal B} c_{p,k}\theta_i^p\ell_i^k
 \right|^2 .
 \label{weightedfit}
\end{equation}
The design matrix has entries $\theta_i^{p-w}\ell_i^k$ and right-hand side $d_i/\theta_i^w$. Conversion to angular data and QR fitting use 96 digits for the eighth-order tests and 150 for the twelfth-order fits. Indices start at zero in decreasing angle order. We refit every lower order in each window of Eq.~\eqnumref{weightedfit}.

\subsection{Spectral residuals and parity tests}\label{tests}

With $d(\theta)=\Delta-\Delta_0$, the scaled residual $R_4=(d-c_2\theta^2)/\theta^4$ of Fig.~\externalfloatnum{3} of the article satisfies
\begin{equation}
 R_4=c_4+c_{4L}\ell+\theta^2(c_6+c_{6L}\ell+c_{6LL}\ell^2)+O(\theta^4|\ell|^3).
\end{equation}
The intercept of the asymptotic line gives $c_4$. Subtracting the line and dividing by $\theta^2$ reveals a parabola of curvature $2c_{6LL}\simeq-5.32939$. Each subtraction amplifies lower-order errors, so we use the residuals in \floatlink{Fig.~}{plot} for diagnosis and fit all coefficients simultaneously.

\begin{figure}[htbp]
\hypertarget{float.plot}{}
 \centering
 \includegraphics[width=.94\linewidth]{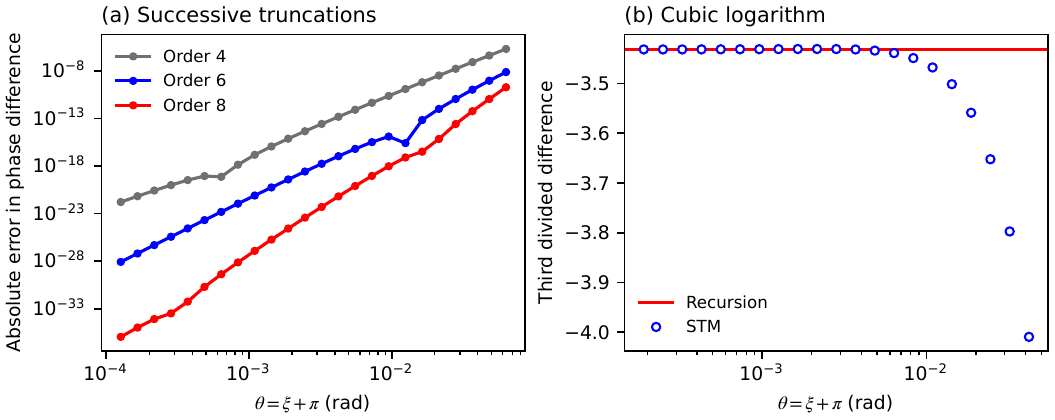}
 \caption{High-precision STM spectrum on regulated branch 8. (a) Residuals after subtracting successive truncations fitted to the same branch. They measure internal consistency. (b) To isolate $C_4$, we subtract terms through sixth order, divide by $\theta^8$, and take the third divided difference in $\ln\theta$ at four adjacent points. This operation returns the leading coefficient of a cubic. The horizontal line gives the prediction of Eq.~\eqnumref{leading}.}
 \label{plot}
\end{figure}

\emph{Parity tests.}
In \floatlink{Table~}{test} we fit the 28 even-power columns of Eq.~\eqnumref{trunc} through order 14 and one $\theta^7$ column. To test sensitivity to the basis we add $\theta^3$, $\theta^5(1,\ell)$, $\theta^7(\ell,\ell^2,\ell^3)$ and $\theta^9(1,\ell)$. On branch 9 with $w=8$, indices 5--41 give 37 points for 37 coefficients. The fitted $\theta^7$ and $\theta^7\ell^3$ coefficients are $-7.2\times10^{-13}$ and $-3.3\times10^{-16}$. Extending to indices 3--41 gives $-3.9\times10^{-11}$ and $-1.9\times10^{-14}$ while $C_4$ stays at $-3.43135019$. Section~\ref{powercount} gives the parity argument.

\begin{table}[htbp]
\hypertarget{float.test}{}
 \caption{Parity and leading logarithms. Fits use indices 0--37 for $w=7$ or 3--37 for $w=8$. The last three columns give the fitted $\theta^7$ coefficient and the deviations $\delta C_n=C_n^{\rm fit}-C_n$ from Eq.~\eqnumref{leading}.}
 \label{test}
 \centering
\begin{ruledtabular}
 \begin{tabular}{cccrrr}
 Branch & $d$ & $w$ & $[\theta^7]$ & $\delta C_4$ & $\delta C_5$\\\hline
 7&0.105&7&$-1.5\times10^{-13}$&$-1.4\times10^{-10}$&$2.2\times10^{-4}$\\
 8&0.090&7&$-1.2\times10^{-16}$&$-2.6\times10^{-12}$&$5.1\times10^{-6}$\\
 9&0.080&7&$-2.9\times10^{-15}$&$-3.9\times10^{-12}$&$3.1\times10^{-5}$\\
 9&0.080&8&$-4.7\times10^{-18}$&$-1.1\times10^{-13}$&$2.2\times10^{-7}$
 \end{tabular}
 \end{ruledtabular}
\end{table}

As a separate test we evaluate the even terms of the branch-8 fit ($w=7$, indices 0--37) at $\theta\simeq0.040085$ on branch 9. The absolute errors in the phase change at orders four, six and eight are $1.43\times10^{-7}$, $2.19\times10^{-10}$ and $1.54\times10^{-12}$, respectively. Closer to threshold the grid dependence of lower orders can dominate.

\subsection{Resolving the tenth and twelfth orders}\label{deep}
With $k_b=e^{-md}$ (Sec.~\ref{fitmethod}), we increase $m$ by two on branch 8 ($d=0.100$) and by three on branch 9 ($d=0.085$). At $w=11$ the fit includes 45 even-power columns through order 18 and six grid-dependent columns $\theta^5$, $\theta^7(1,\ell)$ and $\theta^9(1,\ell,\ell^2)$. The fitted $\theta^5$ coefficient decreases from $7.0\times10^{-25}$ to $8.1\times10^{-30}$ between grids, yet division by $\theta^{12}$ amplifies it by $\theta^{-7}$. We omit the odd terms when evaluating the continuum phase.

The windows in \floatlink{Table~}{deepfits} are (a) 5--64, (b) 8--67, (c) 2--56 and (d) 4--58, inclusive. All coefficients vary freely. Before rounding, the largest absolute deviations of $c_2,C_2,\ldots,C_6$ from Eqs.~\eqnumref{rapidquad}, \eqnumref{rapidnorm} and \eqnumref{leading} are $5.03\times10^{-12}$ on branch 8 (in $c_{4L}$) and $2.22\times10^{-13}$ on branch 9. Extending the branch-8 fit to order 20 on indices 4--68 changes $P_5(0)$ by less than $5\times10^{-8}$ relative to (a).

\begin{table}[htbp]
\hypertarget{float.deepfits}{}
 \caption{Dependence on branch and window at fixed basis. The $\delta C_n$ are defined as in \floatlink{Table~}{test}. The last column gives the shift in $P_5(0)$ relative to window (d). All differences are formed before rounding.}
 \label{deepfits}
 \centering
\begin{ruledtabular}
 \begin{tabular}{crrr}
 Branch and window & $\delta C_5$ & $\delta C_6$ & $P_5(0)-P_5^{\rm (d)}(0)$\\\hline
 $8$ (a)&$-1.5\times10^{-12}$&$-1.8\times10^{-12}$&$-6.8\times10^{-8}$\\
 $8$ (b)&$-1.5\times10^{-12}$&$-1.4\times10^{-12}$&$-6.2\times10^{-9}$\\
 $9$ (c)&$-6.6\times10^{-14}$&$-4.5\times10^{-14}$&$-1.2\times10^{-8}$\\
 $9$ (d)&$-6.6\times10^{-14}$&$\phantom{-}6.5\times10^{-15}$&$0$
 \end{tabular}
 \end{ruledtabular}
\end{table}

Adding $\theta^2\ell$, $\theta^4\ell^2$ and $\theta^6\ell^3$ together leaves $c_2=-1.0400268540$, $c_{4L}=-7.2498374829$ and $c_{6LL}=-2.6646965943$ unchanged to the digits shown. The 54 columns leave six residual degrees of freedom on branch 8 and only one on branch 9.

\begin{table}[htbp]
\hypertarget{float.basiscomparison}{}
\caption{Shifts on adding the four eleventh-order terms. We subtract the 51-column fit from the 55-column fit on the same data. Indices are inclusive. Residual degrees of freedom refer to the larger basis.}
\label{basiscomparison}
\centering
\begin{ruledtabular}
\begin{tabular}{cccrr}
Indices & Points & Residual degrees of freedom & Shift in $P_5(0)$ & Shift in $C_6$\\
\hline
2--59 & 58 & 3 & $-3.4\times10^{-5}$ & $-6.2\times10^{-10}$\\
4--60 & 57 & 2 & $\phantom{-}1.6\times10^{-3}$ & $\phantom{-}2.4\times10^{-8}$\\
\end{tabular}
\end{ruledtabular}
\end{table}

In \floatlink{Table~}{basiscomparison} we add $\theta^{11}\ell^j$ for $0\le j\le3$ on branch 9, holding the data, weight and even-power basis fixed within each window. Extrapolating from large negative $\ell$ to zero makes $P_5(0)$ especially sensitive. Its shift of $1.6\times10^{-3}$ in the second window exceeds the spread below $7\times10^{-8}$ in \floatlink{Table~}{deepfits}, while $C_6$ stays within $2.5\times10^{-8}$ of its prediction. These spreads guide the rounding of Table~\externalfloatnum{I} of the article but do not bound omitted terms.

\subsection{Comparison with earlier threshold results}\label{earlier}
\emph{Position and slope.} The product $\kappa_n L\simeq1.50763$ \cite{gogolin,mora} fixes $\Delta_0\simeq-0.82619948$ [Eq.~\externaleq{15} of Ref.~\cite{gg}]. Driscoll's threshold contact [Eqs.~\externaleq{4.42} and \externaleq{4.43} of Ref.~\cite{driscoll}] gives $L\mathcal C_2=24.717735815\ldots$ and $c_2=s_0[1-16\pi/(L\mathcal C_2)]$. With $x_0=\pi s_0$ and the digamma function $\psi=\Gamma'/\Gamma$, this independent expression for Eq.~\eqnumref{rapidquad} reads
\begin{equation}
 c_2=s_0-\frac{2}{3\sqrt3\sinh x_0} \left[\mathcal B+2\operatorname{Re}\sum_{j=0}^5 d_j\psi\!\left(\frac{j+\ii s_0}{6}\right)\right],
\end{equation}
where
\begin{align}
 \mathcal B&=6\big[\ln(256/27)-1\big]\cosh x_0+9\cosh(x_0/3)-3\cosh(2x_0/3),\\
 d_j&=4(-1)^{j+1}+3\cos\!\left(\frac{2\pi j-\ii x_0}{3}\right)+\cos\!\left(\frac{\pi j-2\ii x_0}{3}\right).
\end{align}

\emph{Pole fits.} Write $\delta=\ln(L/|a|)>0$ and $E_{\rm pole}/E_L=e_r-\ii\gamma/2$. In this convention Eqs.~\externaleq{6} and \externaleq{7} of Ref.~\cite{yft} give $e_r\simeq1.01y$ and $\gamma\simeq7.16y^2$ for $y=1-e^{-\delta}$. For the third excited state, Deltuva's lower-order fit gives $\gamma\simeq1.9532\,x_a^{3/2}$, $x_a=e^\delta-1$, over a finite window $0<x_a<0.67$. At $\delta=0.01$ the branch-7 pole gives $\gamma/\delta^2=8.9004$, compared with $7.0888$ from Ref.~\cite{yft} and $19.6792$ and $10.1737$ from the low- and higher-order fits of Ref.~\cite{del} [Eqs.~\externaleq{8}--\externaleq{11}, $n=3$]. We use the published parameters without refitting. To follow the limiting power in $x_a$, we evaluate
\begin{equation}
 p(t)=\frac{\ln[\gamma(10t)/\gamma(t)]}
 {\ln[(e^{10t}-1)/(e^t-1)]}.
\end{equation}
At $t=10^{-3},10^{-4},10^{-5},10^{-6}$ all three grids of Sec.~\ref{polegrids} give $1.92868,1.98670,1.99806,1.99975$, respectively. Both $x_a$ and $y$ approach $\delta$ with unit slope.

\emph{Transmission and recombination.} For $E=\hbar^2k^2/m>0$, let $z=k|a|$. Continuing $\kappa$ to $-\ii k$ gives $\theta=-\ii\operatorname{arctanh}z$ and $\ln\theta=\ln z-\ii\pi/2+O(z^2)$. With $s_{11}=e^{\ii\Delta}$ below threshold \cite{bh}, the change from $H$ to $k$ contributes only a phase for $0<z<1$. If the expansion continues to this edge, then
\begin{equation}
 \operatorname{Im}\Delta=-\tfrac{\pi}{2}c_{4L}z^4+o(z^4),\qquad
 1-|s_{11}|^2=\mathcal T z^4+o(z^4),\qquad \mathcal T=-\pi c_{4L}.
 \label{transmission}
\end{equation}
Only for the rate comparison do we allow short-range inelasticity $\eta_*>0$ \cite{bhdeep,bhloss}. In the thermal convention $\dot n=-L_3 n^3$ [Eq.~\externaleq{4} of Ref.~\cite{rem}], the threshold integral reduces to $\int_0^\infty u^5 e^{-u^2}\dd u=1$ for $u=\hbar k/\sqrt{mk_BT}$. At $X=s_0\ln(|a|/L)$ the reflection factor is
\begin{equation}
 \frac{1-e^{-4\eta_*}}{|1-e^{-2\eta_*+2\ii X}|^2}
 =\frac{\sinh(2\eta_*)}{2(\sin^2 X+\sinh^2\eta_*)}.
\end{equation}
The prefactor $72\sqrt3\pi^2$ of Ref.~\cite{rem} thus gives
\begin{equation}
 L_3(0)=3 C_-\,\frac{\hbar a^4}{m}
 \frac{\sinh(2\eta_*)}{\sin^2 X+\sinh^2\eta_*},\qquad C_-=12\sqrt3\pi^2\mathcal T .
\end{equation}
The factor of three in $L_3$ counts atoms lost per event. The value $4590$ in Eq.~\externaleq{13} of Ref.~\cite{bhdeep} and Eq.~\externaleq{11} of Ref.~\cite{wacker} gives $\mathcal T=22.3754\ldots$ (quoted as $22.37$ in Fig.~\externalfloatnum{2} of Ref.~\cite{wacker}). Equation~\eqnumref{transmission} gives $\mathcal T\simeq22.77604$.

\emph{Scattering hypervolume.} In Tan's convention \cite{tan}, set $C=64\pi(4\pi-3\sqrt3)$. At zero inelasticity Eq.~\externaleq{8} of Ref.~\cite{mest} gives the residue $P_D$. The rate comparison below gives the relation to the first angular logarithm,
\begin{equation}
 P_D=\lim_{\epsilon\to0}\epsilon D/L^4=C b_-/s_0,\qquad
 c_{4L}=-s_0P_D/(12\sqrt3\pi^3).
\end{equation}
In Ref.~\cite{bhm} the pole comes from $b_2\tan[s_0\ln(|a|\Lambda_*)+\beta]=-b_2\cot(s_0\epsilon)$. Equation~\externaleq{S16} of Ref.~\cite{mest} relates the coupling to $D/(Ca^4)$ up to an additive constant, so $b_-=-b_2=3.16$. The numerical value $3.153(5)$ \cite{mest} agrees with $b_-=\pi\coth(\pi s_0)$ from the $s$-wave formula in Supplemental Sec.~VI of Ref.~\cite{mestrom21} and Chap.~4 and Appendix~6.F of Ref.~\cite{thesis}.

For nonzero $\eta_*$, Eqs.~\externaleq{8} and \externaleq{10} of Ref.~\cite{mest} give
\begin{equation}
 \left.\frac{D}{a^4}\right|_{\rm res}
 =\frac{C b_-\sin(2X)-\ii C_-\sinh(2\eta_*)}
 {2[\sin^2 X+\sinh^2\eta_*]} .
\end{equation}
In Eq.~\externaleq{S42} of Ref.~\cite{mestrom21} the two numerator terms have equal prefactors. For identical bosons see note [67] there. Conversion from $U_0$ to $D$ [Eqs.~\externaleq{S1} and \externaleq{S2} there] preserves their relative weights. Equating the two expressions for the event-rate prefactor gives
\begin{equation*}
 s_0P_D=Cb_-=C_-=12\sqrt3\pi^2\mathcal T=-12\sqrt3\pi^3 c_{4L}.
\end{equation*}
This establishes the residue relation independently of the zero-energy calculation in Eq.~\eqnumref{analytic}. Using the analytic $b_-$ gives $C_-\simeq4672.18$. The $1.79\%$ discrepancy with $4590$ persists in the same rate convention and remains unexplained.

\subsection{Accuracy at finite angles}\label{errorcancellation}
With the common endpoint of Sec.~\ref{numangles} define the signed truncation error $\mathcal E_{2N}=\Delta_{2N}-\Delta$. The errors in \floatlink{Fig.~}{comparison}[(c),(d)] are $E_{\rm abs}=|\mathcal E_{2N}|$ and $E_{\rm shift}=|\mathcal E_{2N}/(\Delta-\Delta_0)|$. For the small residuals we retain the extra digits used in the numerical implementation.

\emph{Cancellation.}
The increment $T_{2N+2}=\theta^{2N+2}P_N(\ell)$ changes the squared error by
\begin{equation*}
 \mathcal E_{2N+2}^{\,2}-\mathcal E_{2N}^{\,2}
 =T_{2N+2}(2\mathcal E_{2N}+T_{2N+2}).
\end{equation*}
It improves the approximation precisely when it opposes $\mathcal E_{2N}$ and has less than twice its magnitude. Just above the zero of $P_3$ at $\theta\simeq0.19759$, both $\mathcal E_6$ and $T_8$ are positive [\floatlink{Fig.~}{cancellation}]. At $\theta=0.25$ the eighth- and tenth-order terms nearly cancel. In units of $10^{-5}$ the signed errors there evolve as
\begin{equation*}
 3.65\xrightarrow{+12.21}15.86
 \xrightarrow{-14.30}1.56\xrightarrow{-1.94}-0.38 .
\end{equation*}
Near the zero of $\mathcal E_6$ at $0.2851$ rad, sixth order gives the smallest absolute error over $0.2781\lesssim\theta\lesssim0.2952$ rad.

\begin{figure}[htbp]
\hypertarget{float.cancellation}{}
 \centering
 \includegraphics[width=.94\linewidth]{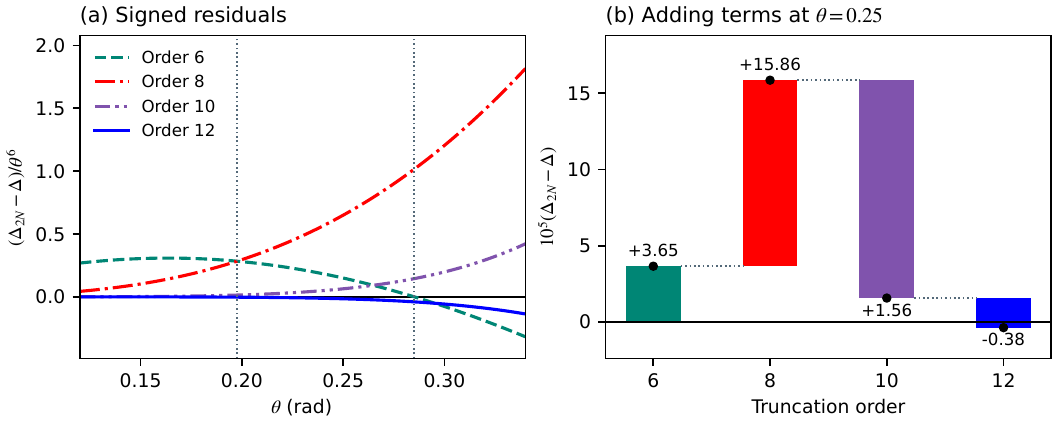}
 \caption{Cancellation in the angular series. (a) Signed errors divided by $\theta^6$. Dotted lines mark the zeros of $T_8$ and $\mathcal E_6$, respectively. (b) Successive increments at $\theta=0.25$, starting from $\mathcal E_6$. Dots show the accumulated error in units of $10^{-5}$.}
 \label{cancellation}
\end{figure}

\begin{table}[htbp]
\hypertarget{float.range}{}
 \caption{First tolerance crossings in radians as $\theta$ increases from threshold. The first two tolerances refer to absolute phase errors. The last three use relative errors in $\Delta$, $\Delta-\Delta_0$, and the binding energy at fixed $a$.}
 \label{range}
 \centering
\begin{ruledtabular}
 \begin{tabular}{cccccc}
 Order & \multicolumn{2}{c}{$E_{\rm abs}$ limit}&
 \multicolumn{3}{c}{One-percent limit}\\
 & $10^{-4}$ & $10^{-3}$ & Phase & Shift & Energy\\\hline
 4&0.1236&0.1860&0.2760&0.1334&0.1609\\
 6&0.3075&0.3602&0.4455&0.3465&0.3786\\
 8&0.2381&0.3042&0.3857&0.2819&0.3099\\
 10&0.2911&0.3523&0.4240&0.3381&0.3642\\
 12&0.3209&0.3843&0.4587&0.3724&0.4050
 \end{tabular}
 \end{ruledtabular}
\end{table}

\begin{table}[htbp]
\hypertarget{float.phaseerrors}{}
 \caption{STM phase and absolute errors of the truncated series, in radians. The reference is the branch-7 angular spectrum, with a common threshold value for all truncations. Bold entries mark the smallest error in each row. The smallest residuals are sensitive to the angular grid (Sec.~\ref{numangles}).}
 \label{phaseerrors}
 \centering
\begin{ruledtabular}
 \begin{tabular}{ccccccc}
 $\theta$ & $\Delta_{\rm STM}$ & Order 4 & Order 6 & Order 8 & Order 10 & Order 12\\\hline
 0.10&$-0.8354432$&$2.98\times10^{-5}$&$2.26\times10^{-7}$&$2.11\times10^{-8}$&$1.4\times10^{-10}$&$\boldsymbol{1.1\times10^{-11}}$\\
 0.15&$-0.8450845$&$3.0\times10^{-4}$&$3.47\times10^{-6}$&$1.17\times10^{-6}$&$2.60\times10^{-8}$&$\boldsymbol{3.6\times10^{-9}}$\\
 0.20&$-0.8563169$&$1.50\times10^{-3}$&$1.79\times10^{-5}$&$1.90\times10^{-5}$&$9.83\times10^{-7}$&$\boldsymbol{1.90\times10^{-7}}$\\
 0.25&$-0.8680301$&$5.11\times10^{-3}$&$3.65\times10^{-5}$&$1.59\times10^{-4}$&$1.56\times10^{-5}$&$\boldsymbol{3.80\times10^{-6}}$\\
 0.28&$-0.8749058$&$9.46\times10^{-3}$&$\boldsymbol{1.18\times10^{-5}}$&$4.61\times10^{-4}$&$6.24\times10^{-5}$&$1.70\times10^{-5}$\\
 0.30&$-0.8793227$&$1.37\times10^{-2}$&$5.59\times10^{-5}$&$8.78\times10^{-4}$&$1.44\times10^{-4}$&$\boldsymbol{4.18\times10^{-5}}$\\
 0.35&$-0.8894767$&$3.13\times10^{-2}$&$7.09\times10^{-4}$&$3.67\times10^{-3}$&$9.23\times10^{-4}$&$\boldsymbol{3.05\times10^{-4}}$\\
 0.40&$-0.8979240$&$6.35\times10^{-2}$&$3.13\times10^{-3}$&$1.25\times10^{-2}$&$4.53\times10^{-3}$&$\boldsymbol{1.66\times10^{-3}}$\\
 \end{tabular}
 \end{ruledtabular}
\end{table}

\emph{Choice of observable.}
At fixed angle the relative error in $H_n$ is $|\exp[\mathcal E_{2N}/(2s_0)]-1|$. At fixed $a$ we invert Eq.~\eqnumref{rad} with $\Delta_{2N}$ at the reference $\epsilon$, following the root $\theta_{2N}$ connected to threshold. The relative binding-energy error is $|\tan^2\theta_{2N}/\tan^2\theta-1|$. \floatlink{Table~}{range} gives the reference angle at the first tolerance crossing. At $0.10$ rad, twelfth order reduces the phase error by four orders of magnitude relative to sixth order [\floatlink{Table~}{phaseerrors}], yet the $1\%$ range for the phase change grows by only $7\%$. Neither measure determines convergence.

\newpage
\emph{Published fits.}
For Table~\externalfloatnum{II} of the article we subtract each fit's own endpoint and compare the phase changes at $\theta=0.10+0.002j$ rad for $j=0,\ldots,50$ or $0,\ldots,100$. The two intervals contain 51 and 101 points, respectively. We use Eq.~\externaleq{197c} of Ref.~\cite{bh}, Eq.~\externaleq{4.40} of Ref.~\cite{ne}, and Eq.~\externaleq{17} with Table~\externalfloatnum{II} of Ref.~\cite{gg}. For $\Delta_{12}$ the rounded values in Table~\externalfloatnum{I} reproduce the two maximum errors on both grids to the quoted precision. Equation~\eqnumref{rad} requires $\Delta'(-\pi)=0$ and $\Delta''(-\pi)=2s_0(1-2/S)$ for a finite, nonzero binding slope $S$. The three fits give limiting slopes $2,0,0$, respectively, compared with $S=0.983487459\ldots$.

\section{Binding energies, contact response, and resonance poles}\label{crossingtests}
Section~\ref{inversion} derives the predictions in Table~\externalfloatnum{III} of the article. Sections~\ref{polegrids}--\ref{polefits} test them directly on opposite sides of the threshold.

\subsection{Inverting the angular expansion}\label{inversion}
Set $z=\theta^2$ in Eq.~\eqnumref{rad}. Under the matching assumptions through eighth order, $\ln\theta=\tfrac12\ln z$ gives
\begin{align}
 \epsilon&=z/S+z^2(q_4\ln z+r_4)+z^3(d\ln^2 z+f\ln z+g)+O(z^4|\ln z|^3),\\
 q_4&=-c_{4L}/(4s_0),\quad r_4=1/12-c_4/(2s_0),\quad
 d=-c_{6LL}/(8s_0),\quad f=-c_{6L}/(4s_0),\quad g=1/45-c_6/(2s_0).
\end{align}
With $h=\ln\epsilon$, $r_s=r_4+q_4\ln S$, $U=q_4 h+r_s$ and $V=d(h+\ln S)^2+f(h+\ln S)+g$, reversion gives
\begin{equation}
 z=S\epsilon-S^3 U\epsilon^2 +\big[S^5U(2U+q_4)-S^4V\big]\epsilon^3 +O(\epsilon^4|\ln\epsilon|^3).
 \label{reverted}
\end{equation}
The $q_4$ in $2U+q_4$ comes from varying the argument of the logarithm. Substituting Eq.~\eqnumref{reverted} into $b=e^{-2\epsilon}(z+2z^2/3+17z^3/45+\cdots)$ yields
\begin{equation}
 b=S\epsilon-\epsilon^2(A\ln\epsilon+B) +\epsilon^3(P\ln^2\epsilon+Q\ln\epsilon+T_3)+O(\epsilon^4|\ln\epsilon|^3).
 \label{energy}
\end{equation}
The coefficients are
\begin{align}
 A&=q_4S^3,\qquad B=S^3r_s-2S^2/3+2S,\\
 P&=2q_4^2S^5-dS^4,\\
 Q&=S^5(4q_4r_s+q_4^2)-S^4(2d\ln S+f)-(4S/3-2)A,\\
 T_3&=S^5r_s(2r_s+q_4)-S^4(d\ln^2 S+f\ln S+g)-(4S/3-2)S^3r_s+17S^3/45-4S^2/3+2S .\label{cubicconstant}
\end{align}
Numerically, $B\simeq3.93759546$, $Q\simeq17.85076065$, and $T_3\simeq20.91348$.

\emph{Continuation.} Assume the expansion through the next term $\epsilon^4p_3(\ln\epsilon)$, with $p_3$ a real polynomial of degree at most three, holds on the same branch in a sector reaching the outgoing sheet. We use $\gamma=\Gamma/E_L$ for the scaled full width and $e_r=E_{\rm res}/E_L$ for the scaled resonance energy. Continuing through the lower half-plane gives
\begin{equation}
 \epsilon=-\delta,\quad \ln\epsilon=\ln\delta-\ii\pi,\quad
 E_{\rm pole}/E_L=-b(-\delta).\label{outgoing}
\end{equation}
The cubic term in $E_{\rm pole}/E_L=e_r-\ii\gamma/2$ is $\delta^3[P(\ln\delta-\ii\pi)^2+Q(\ln\delta-\ii\pi)+T_3]$. Its real constant coefficient is $T_3-\pi^2P\simeq-34.95626$ and its imaginary part is $-\pi\delta^3(2P\ln\delta+Q)$. Hence $(W_0,W_1,W_2)=(2\pi A,4\pi P,2\pi Q)$. Since $\operatorname{Im}p_3(\ln\delta-\ii\pi)=O(\ln^2\delta)$, the error in $\gamma/\delta^2$ is $O(\delta^2\ln^2\delta)$. For an isolated narrow pole this gives
\begin{equation*}
 \tau(\delta)=\frac{8\hbar}{E_L K\delta^2}
 \left[1-\frac{W_1}{W_0}\delta\ln\delta-\frac{W_2}{W_0}\delta+O(\delta^2\ln^2\delta)\right].
\end{equation*}
Here $W_1/W_0\simeq6.60743$ and $W_2/W_0\simeq10.41796$.

\emph{Energy dependence.} Using $e_r=S\delta+(A\ln\delta+B)\delta^2+O(\delta^3\ln^2\delta)$ in the denominator of $\gamma/e_r^2$, then substituting $\delta\ln\delta=(e_r/S)(\ln e_r-\ln S)+O(e_r^2\ln^2 e_r)$, gives
\begin{align*}
 C_E&=\frac{W_1}{S W_0}-\frac{2A}{S^2}=2Sq_4-\frac{2d}{q_4},\\
 D_E&=\frac{W_2}{S W_0}-\frac{2B}{S^2}-C_E\ln S
     =S(2r_4+q_4)-\frac{f}{q_4}-\frac{2}{S}.
\end{align*}
The $\ln S$ terms in $B$ and $Q$ cancel the change of scale in $\ln\delta$, giving $C_E=3.17540915\ldots$ and $D_E\simeq2.50388875$ when energies are scaled by $E_L$.

\emph{Contact response.} Let $R_n$ be the remainder after order $n$ in Eq.~\eqnumref{energy}. For $R_3^{(j)}=O(\epsilon^{4-j}|h|^3)$, $j=1,2$, differentiation at fixed $\kappa_*$ gives
\begin{align*}
 b'&=S-\epsilon(2Ah+A+2B)+\epsilon^2[3Ph^2+(2P+3Q)h+Q+3T_3]+O(\epsilon^3|h|^3),\\
 b''&=-2Ah-3A-2B+\epsilon[6Ph^2+(10P+6Q)h+2P+5Q+6T_3]+O(\epsilon^2|h|^3).
\end{align*}
Thus the singularity in $\chi=8\pi e^\epsilon(b'+b'')$ comes from $b''$. Collecting terms gives
\begin{align}
 \chi&=K\ln(1/\epsilon)+D_\chi+\epsilon(K_1h^2+K_2h+K_3)+O(\epsilon^2|h|^3),\notag\\
 D_\chi&=8\pi(S-3A-2B),\qquad K_2=8\pi(10P+6Q-4A)\simeq3942.29,\notag\\
 K_3&=8\pi(S-4A-4B+2P+5Q+6T_3)\simeq5138.03,\notag\\
 K&=16\pi A=8W_0,\qquad K_1=48\pi P=12W_1.
 \label{ratios}
\end{align}
For the ratios alone it suffices that $R_n^{(j)}=o(\epsilon^{n-j})$ for $j=1,2$ on the bound side and $R_n=o(|\epsilon|^n)$ on continuation, with $n=2$ for the first ratio and $n=3$ for the second. The common factors $A$ and $P$ cancel. The value of $W_1$ separately tests the sixth-order double logarithm. Setting $d=0$ gives $W_1\simeq75.03$, compared with $71.14$ for the full coefficient.

\subsection{Grids and the pole condition}\label{polegrids}
In Eq.~\eqnumref{stm} set $1-\mu=e^{-\epsilon}$ and $\Lambda_q=sL\Lambda$. We truncate at $\Lambda_q$ or multiply the kernel by $\exp[-(q^2+p^2)/\Lambda_q^2]$. We locate the crossing by the eigenvalue criterion of Sec.~\ref{numangles} on the real mesh. \floatlink{Table~}{gridlist} follows the grid order in Table~\externalfloatnum{III} of the article. Figures~\externalfloatnum{5--7} there use the sharp cutoff on branch 7.

\begin{table}[htbp]
\hypertarget{float.gridlist}{}
\caption{STM grids for the pole and contact calculations. The node count is per quadrature panel. The contour angle $\alpha$ applies only to outgoing poles.}
\label{gridlist}
\centering
\begin{ruledtabular}
\setlength{\tabcolsep}{5pt}
\begin{tabular}{lrrrr}
 Cutoff & $n$ & Nodes & $\alpha$ & $1/\Lambda_q$\\[2pt]
 \hline
 Sharp  & 6 & 12 & $32^\circ$ & $9.87232\times10^{-10}$\\
 Smooth & 6 & 14 & $36^\circ$ & $4.59320\times10^{-10}$\\
 Sharp  & 7 & 16 & $34^\circ$ & $4.35012\times10^{-11}$
\end{tabular}
\end{ruledtabular}
\end{table}

For Gauss--Legendre integration we use unit log-momentum panels and a linear panel at the origin. The log grid starts at $-41$ in cutoff units for the crossing and at $-24$ in units of Eq.~\eqnumref{stm} for derivatives and poles. The smooth grid extends to $e^2\Lambda_q$. Bound states use real nodes. For poles we deform $x$ to $q=x-\ii h(x)\tan\alpha$ with the corresponding Jacobian. We take $h=x$ up to unity, taper it linearly to zero at $x=e$, then keep it zero. Along this contour $\sqrt{q^2+b}=q\sqrt{1+b/q^2}$.

Let $M$ be the diagonal term minus the exchange matrix, symmetrized with the quadrature weights and divided on each side by $\sqrt{1+q}$. Complex symmetry requires a transpose without conjugation. For original nodes $x_i$ and contour weights $w_i$, choose $v_i\propto\sqrt{|w_i|}/(1+x_i)$ with $v^Tv=1$ and nonzero overlap with the state. We hold the contour, nodes and $v$ fixed when differentiating. Define
\begin{equation}
 Y=(M+vv^T)^{-1}v,\qquad \mathcal F=1-v^TY .\label{poleresid}
\end{equation}
Then $MY=v\mathcal F$ wherever the inverse exists. Since $|\mathcal F(0,0)|<10^{-14}$ on all grids, we anchor the crossing at the origin without changing derivatives by solving
\begin{equation}
 \mathcal F(b,\epsilon)-\mathcal F(0,0)
 =Y(0,0)^T[M(b,\epsilon)-M(0,0)]Y(b,\epsilon)=0 .
\end{equation}
To retain small changes we form the matrix difference before summation. With $a_0=q^2+p^2$, $a_b=a_0+s^2b$ and $h=qp$, continuation from $b=0$ gives
\begin{equation*}
 \sqrt{q^2+b}-q=\frac{b}{\sqrt{q^2+b}+q},\qquad
 \operatorname{arctanh}\frac{h}{a_0}-\operatorname{arctanh}\frac{h}{a_b}
 =\operatorname{arctanh}\frac{s^2bh}{a_0a_b-h^2}.
\end{equation*}

\subsection{Contour and cutoff tests}\label{polechecks}
To test the continuation in Eq.~\eqnumref{outgoing} on branch 7, we follow the bound-state root along $\epsilon_j=t e^{-\ii\phi_j}$, $\phi_j=j\pi/12$, $j=0,\ldots,12$. Rotating the preceding root by $e^{-\ii\pi/12}$ initializes Newton's method without angular coefficients. At $t=10^{-4}$ the root goes from $b=9.84675\times10^{-5}$ to $-9.82306\times10^{-5}+5.35597\times10^{-8}\ii$, giving $\operatorname{Im} E_{\rm pole}<0$. Switching between $30^\circ$ and $38^\circ$ contours changes $b/t$ by less than $1.3\times10^{-14}$ over all three arcs in \floatlink{Table~}{traj}. Endpoint widths agree with direct $34^\circ$ poles within $8\times10^{-11}$ in relative value. This tests the sheet choice at fixed cutoff.

\begin{table}[htbp]
\hypertarget{float.traj}{}
\caption{Residuals on the $30^\circ$ momentum contour for three branches with a sharp cutoff. We compare each computed root $b_\Lambda(\epsilon_j)$ with Eq.~\eqnumref{energy} truncated at order $n$, using $\ln\epsilon_j=\ln t-\ii\phi_j$. Entries use $M_n=\max_j|b_\Lambda(\epsilon_j)-b_{\le n}(\epsilon_j)|$ with no slope correction. The cubic approximation includes $T_3$ from Eq.~\eqnumref{cubicconstant}. The last three columns vary the cutoff separation at fixed quadrature order.}
\label{traj}
\centering
\begin{ruledtabular}
\setlength{\tabcolsep}{3pt}
\begin{tabular}{cccccc}
 & \multicolumn{2}{c}{Branch 7} & \multicolumn{3}{c}{$M_3/t^3$ by branch}\\
\cline{2-3}\cline{4-6}
$t$ & $M_2/t^2$ & $M_3/t^2$ & 7 & 8 & 9\\
\hline
$10^{-3}$ & $0.2151$ & $5.71\times10^{-3}$ & $5.71$ & $5.71$ & $5.71$\\
$10^{-4}$ & $0.03893$ & $1.37\times10^{-4}$ & $1.37$ & $1.37$ & $1.37$\\
$10^{-5}$ & $0.006200$ & $3.94\times10^{-6}$ & $0.394$ & $0.279$ & $0.275$\\
\end{tabular}
\end{ruledtabular}
\end{table}

With $\alpha=30^\circ$ and 16 nodes per panel, branches 8 and 9 have $1/\Lambda_q=1.917\times10^{-12}$ and $8.446\times10^{-14}$. Anchoring the intercept leaves a slope difference $\Delta S=S_\Lambda-S$, so the linear residual divided by $t^3$ has magnitude $|\Delta S|/t^2$. On branch 7, $S_\Lambda=-\mathcal F_\epsilon/\mathcal F_b$ at threshold gives $\Delta S\simeq-1.55\times10^{-11}$. At $t=10^{-5}$, subtracting $\Delta S\,\epsilon_j$ before taking the maximum reduces $M_3/t^3$ from $0.394$ to $0.274$, close to $0.275$ on branch 9. These checks give no uniform remainder bound in the complex sector.

\subsection{Energy derivatives and fits}\label{polefits}
On the bound side, primes denote derivatives along $b(\epsilon)$. Writing $A_v=M+vv^T$, we have $Y_i=-A_v^{-1}M_iY$ and $\mathcal F_i=Y^TM_iY$ for $i=b,\epsilon$. Since the subtraction of $\mathcal F(0,0)$ involves only a constant, implicit differentiation gives $b'=-\mathcal F_\epsilon/\mathcal F_b$. A second differentiation, with $Z=(M_\epsilon+b'M_b)Y$, gives
\begin{equation}
 b''=-\frac{1}{\mathcal F_b}\big[ Y^T(M_{\epsilon\epsilon}+b'^2 M_{bb})Y -2Z^T(M+vv^T)^{-1}Z\big].
\end{equation}
Here $M_{b\epsilon}=0$. From $b'$ and $b''$ we compute $L\mathcal C_2=8\pi e^\epsilon b'$, $L^2\mathcal C_3=b+b'/2$ and $\chi=8\pi e^\epsilon(b'+b'')$. This tests Eq.~\eqnumref{ratios} using the bound spectrum. A separate observable such as the momentum tail would be needed to test the contact normalization independently.

\emph{Contact normalization.} Driscoll \cite{driscoll} uses $\beta_0$ in place of $\kappa_*$. With $x=-1/a$, homogeneity of $E_3$ in $x$ and $\kappa_*$ gives $(a/2)\partial_{\ln\kappa_*}E_3-\tfrac12\partial_x E_3=aE_3$. The coefficient of $\partial_x E_3$ in Eq.~\externaleq{4.44} of Ref.~\cite{driscoll} is printed as $-2$, which leads to the term $\mathcal C_2/(4\pi a)$ in Eq.~\externaleq{4.45} there. With the adiabatic relations of the article we obtain $\mathcal C_2/(16\pi a)$ and hence $\mathcal C_3=-\mathcal C_2/(16\pi a_-)$ at threshold. This result scales as $\kappa_*^2$, whereas Eq.~\externaleq{4.46} of Ref.~\cite{driscoll} is linear in the unitary wave number.

\emph{Fit design.} Four intervals per decade give 17 pole points from $10^{-6}$ to $10^{-2}$ and 33 bound points from $10^{-10}$ to $10^{-2}$. We use equal weights and unit-norm columns, undoing the scaling after fitting. For $\gamma/\delta^2$ we use $1,\delta\ln\delta,\delta$ and $\delta^2$ times a quadratic in $\ln\delta$. For $\chi$ we multiply $1,\epsilon,\epsilon^2$ by log polynomials of degrees one, two and three, with $-\ln\epsilon$ as the first column. All coefficients vary freely. We form ratios before rounding [\floatlink{Table~}{windows}]. The article uses the central window of 11 pole and 25 bound points.

\begin{table}[htbp]
\hypertarget{float.windows}{}
\caption{Sensitivity of the coefficient ratios to the fit window. The counts start at the smallest detuning. The last two columns summarize deviations from 8 and 12 on the three grids of \floatlink{Table~}{gridlist}.}
\label{windows}
\centering
\begin{ruledtabular}
\begin{tabular}{ccrr}
Poles & Bound & $\max |K/W_0-8|$ & Range of $K_1/W_1-12$\\
\hline
9  &21& $1.2\times10^{-8}$ & $[-4.2,\,3.4]\times10^{-2}$\\
11 &25& $8.3\times10^{-9}$ & $[-3.2,\,1.4]\times10^{-3}$\\
13 &27& $3.2\times10^{-8}$ & $[0.65,\,1.7]\times10^{-3}$\\
\end{tabular}
\end{ruledtabular}
\end{table}

The shortest smooth-cutoff fit gives the largest deviation from 12. Across all nine fits the ranges are approximately $71.12$--$71.14$ for $W_1$, $112.0$--$112.2$ for $W_2$, and $851$--$856$ for $K_1$. They measure sensitivity to the grid and window without a statistical error model. Even with a free $\sqrt\delta$ term in the reduced width, $W_1\simeq71.10$--$71.17$, well separated from $75.03$ obtained by omitting the sixth-order double logarithm.

Replacing $\delta$ by $e_r$ in the width fit, we divide the coefficients of $e_r\ln e_r$ and $e_r$ by the fitted intercept. In the grid order of \floatlink{Table~}{gridlist} the central fits give $(C_E,D_E)=(3.17532,2.5029)$, $(3.17544,2.5043)$ and $(3.17538,2.5036)$. All nine fits span $3.1751$--$3.1758$ and $2.5005$--$2.5092$, respectively.

\subsection{Spatial tail and the leading breakup width}\label{spatial}
The coefficient $A$ in Eq.~\eqnumref{energy} also fixes the large-distance tail of the trimer wave function at threshold. In Jacobi coordinates $\mathbf x=s(\mathbf r_2-\mathbf r_1)$, $\mathbf y=\mathbf r_3-(\mathbf r_1+\mathbf r_2)/2$, we have $\rho^2=x^2+y^2=\tfrac12\sum_{i<j}r_{ij}^2$. Set $\mathbf Z=(\mathbf x,\mathbf y)/(sL)$ and $\Psi_Z(\mathbf Z)=(sL)^3\Psi(\mathbf x,\mathbf y)$, so that $\int|\Psi_Z|^2\dd^6Z/\pi^3=1$. With Fourier prefactor $(2\pi)^{-3}$ in six dimensions, the threshold wave function is
\begin{equation}
 \widetilde\Psi(\mathbf K)=\mathcal A\frac{\sum_{i=1}^3 F(q_i)}{K^2},
\end{equation}
where $q_i$ are the three dimensionless spectator momenta. At small $K$ the numerator tends to $3\mathcal A F_0$. The inverse transform of $1/K^2$ in six dimensions is $2/|\mathbf Z|^4$. Dividing by $(sL)^3$ to restore physical units gives a tail $\R/\rho^4$ with $\R/L=6s\mathcal A F_0$ up to the overall sign of the state.

The contact fixes $\mathcal A$. In the pair coordinate the inverse transform of the propagator has singular part $\sqrt{\pi/2}/|\mathbf x/(sL)|$. In the spectator coordinate Parseval's identity gives $\int\dd^3q\,F^2=4\pi I$. For a pair separation below $d$, we have $|\mathbf x/(sL)|<d/L$. The singular part contributes
\begin{equation*}
 \Pr(r_{12}<d)=\frac{\mathcal A^2}{\pi^3}\frac{\pi}{2}(4\pi I)
   \int_0^{d/L}4\pi\,\dd r+o(d/L)
 =8\mathcal A^2 I\,d/L+o(d/L).
\end{equation*}
Summing the three unordered pairs and using the identical-boson pair relation and adiabatic identity \cite{wc} gives
\begin{equation}
 24\mathcal A^2 I=\frac{L\mathcal C_2}{8\pi}=S
\end{equation}
as the bound trimer approaches threshold. Eliminating $\mathcal A$ and using Eq.~\eqnumref{rapidnorm} now gives
\begin{equation}
 (\R/L)^2=\frac{9S F_0^2}{8I}
 =-\frac{3S c_{4L}}{2s_0}=\frac{6A}{S^2}.
\end{equation}
Thus $\R/L\simeq3.2602$. In the region $L\ll\rho\ll1/\kappa$, the surface area of the unit five-sphere cancels the factor $\pi^3$ in the measure. The $\rho^{-4}$ tail then contributes $\R^2\dd\rho/\rho$ to the second moment. Since $\kappa L=\sqrt b\sim\sqrt{S\epsilon}$, integration over this interval gives the leading term
\begin{equation*}
 \frac{\langle\rho^2\rangle}{L^2}
 \sim\frac{\R^2}{2L^2}\ln(1/\epsilon).
\end{equation*}
Thus the $\rho^{-4}$ tail gives a finite norm even as the mean-square hyperradius diverges logarithmically \cite{halo}.

\section{Complex singularities and convergence of the threshold series}\label{convergence}
The ratios in Eq.~\eqnumref{ratios} require only a finite-order expansion. To test the grouped series itself, choose a real angle $x>0$, fix $\ell=\ln x$ and introduce a complex angle $q$. Define
\begin{equation}
 \mathcal D(z,\ell)=\sum_{n\ge1}z^nP_{n-1}(\ell),\quad z=q^2,\qquad
 R(x)^{-1}=\limsup_{n\to\infty}|P_{n-1}(\ln x)|^{1/(2n)} .
 \label{lifted}
\end{equation}
At $z=x^2$ the partial sums reproduce Eq.~\eqnumref{trunc} with $\Delta_0$ subtracted. They converge absolutely for $x<R(x)$ and diverge for $x>R(x)$. Equality requires a separate test. Each $x$ specifies a different sequence of coefficients. Identifying the sum with the physical phase also requires matching to the STM solution.

For example, $z\log(1-z\ell)=-\sum_{n\ge2}z^n\ell^{n-1}/(n-1)$ for $|z\ell|<1$. At fixed nonzero $\ell$ its branch point is $z=1/\ell$, whereas the physical substitution $\ell=\log q$ gives $q^2\log q=1$ on the chosen sheet. \floatlink{Figure~}{planes} illustrates the corresponding distinction for the Efimov phase.

\begin{figure}[htbp]
\hypertarget{float.planes}{}
 \centering
 \includegraphics[width=.94\linewidth]{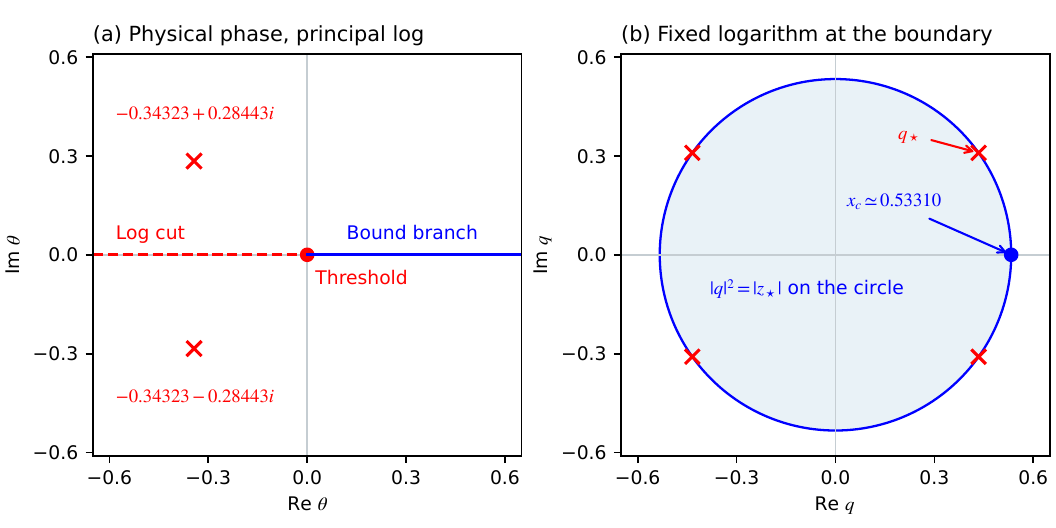}
 \caption{Two continuations of the threshold expansion. (a) The physical logarithm follows $\theta$ on the sheet $-\pi<\arg\theta<\pi$. Crosses mark branch points of $\Delta$ at $|\theta_p|\simeq0.44577$ rad. The cut starts at threshold. (b) With $\ell=\ln x_c$ held real and fixed, a pole and a zero of $\exp(\ii\mathcal D)$ in $z$ give four points in $q$ because $z=q^2$. The disk estimates the Taylor domain in $q$ for this single value of $\ell$. Here $x_c$ denotes $\theta_c$ of the article.}
 \label{planes}
\end{figure}

\subsection{Continuation at fixed logarithm}
For finitely many modes and analytic exterior matching, the local variables are $\lambda^2$ and $\lambda^2T$ (Sec.~\ref{continuation}). Since $\lambda=\tan q$ and $\log(q/\tan q)$ is analytic in $z$ near zero, we can equivalently use $z$ and $z\ell$. In $T=\log(2\eta q/\tan q)-\log q$ we replace only the final $\log q$ by $\ell$. This adds $\log q-\ell$ to the interval multiplying $M$ in Eq.~\eqnumref{M} while preserving the integer powers of $\lambda$ in Eq.~\eqnumref{Y}.

Let $\mathcal U$ propagate Eq.~\eqnumref{modes} from rapidity 0 to $2\pi\ii$. Periodicity of $P$ and $e^{2\pi\ii D}=\id$ imply
\begin{equation}
 \mathcal M=(2\pi\ii)^{-1}\operatorname{Log}\mathcal U=P_c M P_c^{-1},\quad
 P_c=P(\lambda/2,\lambda/2),\qquad
 V_\ell=\exp[(\log q-\ell)\mathcal M]\begin{pmatrix}\id\\-\id\end{pmatrix}.
\end{equation}
We continue the matrix logarithm from the identity. Since $P_c$ preserves the odd subspace, the extra evolution $e^{(\log q-\ell)M}$ in the transformed basis acts at the origin as $P_c e^{(\log q-\ell)M}P_c^{-1}$. This gives $V_\ell$ and restores odd reflection for $\ell=\log q$. Let $B_\pm$ map negative to positive amplitudes at the origin for exterior solutions containing decaying modes and one oscillatory wave. Up to regular nonzero factors, $e^{\ii\mathcal D}$ is the ratio $d_-/d_+$ with
\begin{equation}
 d_\pm(q,\ell)=\det[(\id,-B_\pm)V_\ell].
\end{equation}

\subsection{The moving singularity}
On the physical sheet, set $\theta=-q$ and $\ell=\log q-\ii\pi$ for $q$ in the first quadrant. The pole of $e^{\ii\Delta}$ at $\theta_p$ and the conjugate zero give branch points at $|\theta_p|\simeq0.445769832045$ rad [\floatlink{Fig.~}{planes}[(a)], Sec.~\ref{physicalzero}].

For each finite kernel we denote its analogues of $\mathcal D$, $P_{n-1}$ and $R(x)$ by the same symbols in the following tests. For real $\ell=\ln x$, we track a first-quadrant zero $q_p(x)$ of $d_+$. A simple zero with $d_-\ne0$ and regular nonzero prefactors gives only the upper bound $R(x)\le|q_p(x)|$ unless closer singularities can be excluded. We solve $d_+(q,\ln|q|)=0$ to locate the crossing $|q_p(x_c)|=x_c$. With 42 and 44 mode pairs we find
\begin{equation}
 q_\star\simeq0.43427367+0.30920257\,\ii,\qquad x_c=|q_\star|\simeq0.53310398\ \mathrm{rad}.
 \label{xc}
\end{equation}
Holding $\ell=\ln x_c$ fixed gives $|\partial_qd_+|\simeq55.95$ and $|d_-|\simeq2.69$. Changing only $\ell$ to $\log q_\star$ gives determinant moduli $1.18$ and $1.73$. Thus the physical continuation is regular at $q_\star$ [\floatlink{Fig.~}{planes}[(b)]].

\subsection{Large orders and numerical checks}
Let $z_\star=q_p^2=|z_\star|e^{\ii\psi}$. Suppose the pole of $e^{\ii\mathcal D}$ at $z_\star$ and the zero at $\bar z_\star$ are the only nearest obstructions. If the remaining factor is analytic and nonvanishing through $|z|=r_0>|z_\star|$, then
\begin{equation}
 \mathcal D_{\rm sing}=-\ii\log\frac{1-z/\bar z_\star}{1-z/z_\star},\qquad
 P_{n-1}(\ell)=-\frac{2\sin(n\psi)}{n|z_\star|^n}+O(r_0^{-n}).
 \label{large}
\end{equation}
At the crossing $\psi\simeq1.2375$ rad. Under this hypothesis the Dirichlet test gives convergence of $\sum_n -2\sin(n\psi)/n$, while $|\sin(n\psi)|\ge\sin^2(n\psi)$ and the divergence of $\sum_{n\ge1}\sin^2(n\psi)/n$ exclude absolute convergence. On either side the factor $(x/|q_p(x)|)^{2n}$ controls the amplitude of the oscillations.

\begin{figure}[htbp]
\hypertarget{float.convfig}{}
 \centering
 \includegraphics[width=.94\linewidth]{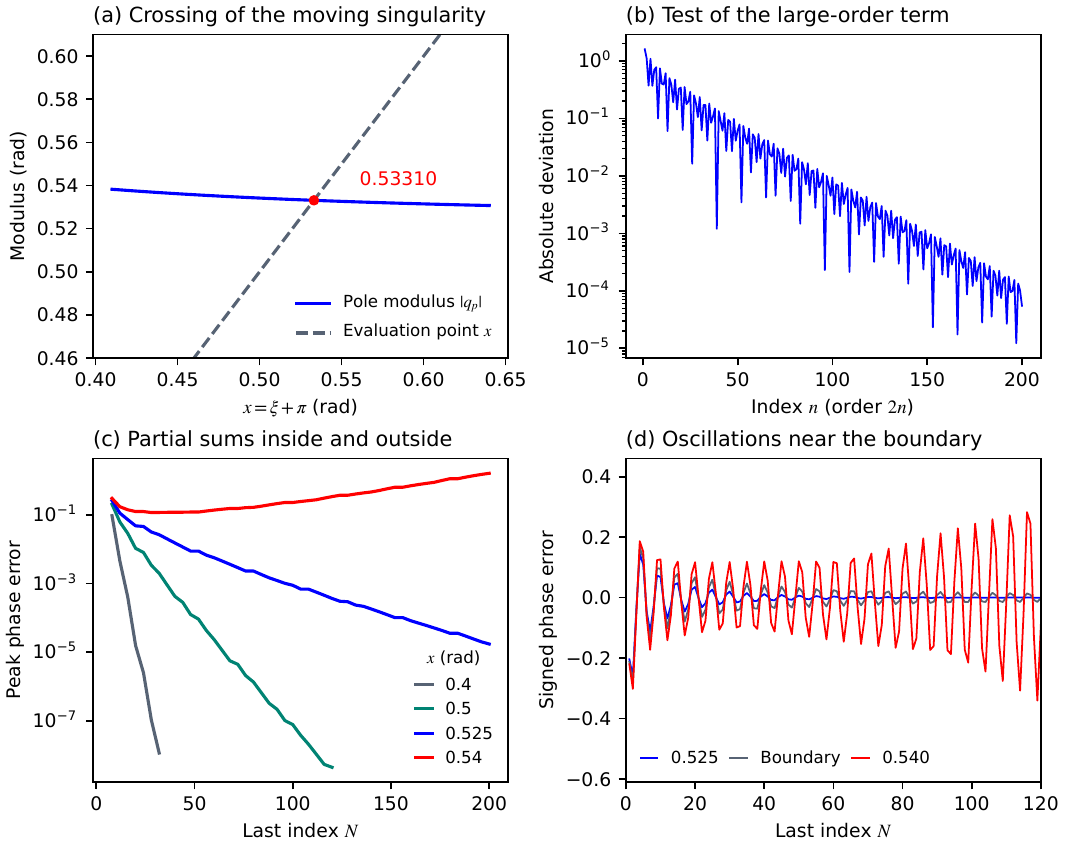}
 \caption{Finite-mode tests of the candidate boundary. (a) The moving pole near the crossing (14 pairs). (b) Absolute difference between $n x_c^{2n}P_{n-1}(\ln x_c)$ and $-2\sin(n\psi)$ for 18 pairs at their own crossing. (c) Maximum absolute partial-sum error over the last eight indices, shown above a numerical floor. (d) Signed errors at two fixed angles and at the estimated boundary for the same kernel. Order $N$ in $z$ includes angular powers through $2N$.}
 \label{convfig}
\end{figure}

\floatlink{Figure~}{convfig} tests Eq.~\eqnumref{large} through $n=200$. For 18 pairs, $x_c\simeq0.53310415$ rad. Partial sums approach direct propagation at $0.50$ rad but eventually oscillate with growing amplitude at $0.54$ rad [\floatlink{Table~}{partialcheck}]. The physical spectrum is smooth at $x_c$, where $|a|/L\simeq1.210$. Extending this estimate to the full kernel requires control of the mode limit and exclusion of closer singularities.

\begin{table}[htbp]
\hypertarget{float.partialcheck}{}
\caption{Phase change for 18 mode pairs on either side of the estimated crossing. The angular orders $2N=12$ and $320$ correspond to $N=6$ and $160$ in \floatlink{Fig.~}{convfig}. Both sums and direct propagation use the same kernel.}
\label{partialcheck}
\centering
\begin{ruledtabular}
\begin{tabular}{crrr}
$x$ (rad) & $N=6$ & $N=160$ & Direct\\
\hline
$0.50$ & $-0.10754$ & $-0.0817871$ & $-0.0817871$\\
$0.54$ & $-0.14725$ & $-0.75004$ & $-0.082794$\\
\end{tabular}
\end{ruledtabular}
\end{table}

\subsection{Numerical continuation of the rapidity modes}\label{continuation}
\emph{Local convergence.} For a finite kernel, $w$ has an absolutely convergent series near $U=V=0$ and nonzero divisors have modulus at least one. Using $\nu_0$ as a total-degree variable, the small solution of
\begin{equation}
 p(\nu_0)=n(\nu_0)=C\,\frac{2\nu_0}{1-2\nu_0}[1+p(\nu_0)]+p(\nu_0)n(\nu_0)
\end{equation}
majorizes $P-\id$ and $N$ for sufficiently large $C$. The implicit function theorem gives convergence near zero. At matching, $P$ is analytic in $\lambda^2$ and $TM=(\lambda^2 T)(M_1+\lambda^2M_2+\cdots)$. The exponential and graph inversion are analytic in these two variables since the positive block is invertible at zero. With analytic exterior matching this proves local convergence for small $x>0$, since $x^2|\ln x|\to0$.

For rapidity $y=T+v$, $v\ge0$, the weight depends on $\eta e^v+\lambda^2 e^{-v}/(4\eta)$. A boundary condition $a_-=Ba_+$ on the mode amplitudes adds the kernel
\begin{equation}
 \sum_{i,j>0} e^{-iv} B_{ij} k_j e^{-jv'} w(T+v')
\end{equation}
to the half-line convolution, with positive odd indices $i,j$. After fixing the incident amplitude one needs an inverse allowing one outgoing wave and a decaying remainder. The local bound of Sec.~\ref{scope} supplies neither a uniform exterior inverse nor a limiting-absorption estimate for the full kernel.

\emph{Matching determinants.} For $N$ weighted pairs [\floatlink{Table~}{refinement}] select decaying modes and one wave $e^{\pm\ii s_N y}$ at $y=32-\ln|\lambda|$, with $s_N$ the finite-kernel frequency. Propagate $a_+=B_\pm a_-$ back to zero. With positive diagonal $D_+$ and corresponding residues $r_+$,
\begin{equation}
 B_\pm'=D_+B_\pm+B_\pm D_+ +w(r_++B_\pm r_+)\mathbf1^T(\id+B_\pm).
\end{equation}
The complementary amplitudes $a_+-B_\pm a_-$ propagate under $A_\pm=D_++w(r_++B_\pm r_+)\mathbf1^T$. Applied to a basis of boundary data, these complementary amplitudes form matrices whose determinants acquire factors $\exp(\int_0^y\operatorname{tr} A_\pm(y')\,\dd y')$ by Liouville's formula. At large $y$ the complementary waves have opposite phases. Taking the ratio and removing this free propagation gives, up to an angle-independent normalization,
\begin{equation}
 \begin{split}
  \exp(\ii\mathcal D)\ \propto\ &\frac{d_-}{d_+}
  (\lambda/2)^{-2\ii s_N}(1+\lambda^2)^{\ii s_N}\\
  &\times\exp\int_0^\infty
  [\operatorname{tr}(A_--A_+)-2\ii s_N]\,\dd y .
 \end{split}
 \label{amp}
\end{equation}
The trace subtraction removes the asymptotic phases and the powers convert rapidity to momentum and then to polar radius. We follow all branches from positive real $q$, checking that zeros are unshared and graph singularities do not cancel the pole. At the physical pole the derivative of $d_+$ along the physical continuation has modulus $11.43$ and the other determinant has modulus $1.71$ for 26 pairs.

\begin{table}[htbp]
\hypertarget{float.refinement}{}
 \caption{Stability of the first-quadrant crossing $q_\star=q_p(x_c)$ at fixed $\ell=\ln x_c$. We weight each exact coefficient $k_{2j+1}$ by $\Pr[X\le N-1-j]$ for a binomial variable $X$ with $N-1$ trials and probability $p$. This averages partial sums of the kernel and tends to one at fixed $j$. Values of $N$ grouped in a single row agree to the digits shown.}
 \label{refinement}
 \centering
\begin{ruledtabular}
 \begin{tabular}{@{}ccccc@{}}
 $N$ & $p$ & $\operatorname{Re}q_\star$ & $\operatorname{Im}q_\star$ & $x_c$\\\hline
 9&0.45&0.43449874&0.30922704&0.53330152\\
 14&0.45&0.43427834&0.30920288&0.53310796\\
 20&0.45&0.43427371&0.30920258&0.53310402\\
 26&0.45&0.43427367&0.30920257&0.53310398\\
 $24,30,36,42$&0.38&0.43427367&0.30920257&0.53310398\\
 44&0.42&0.43427367&0.30920257&0.53310398
 \end{tabular}
 \end{ruledtabular}
\end{table}

\emph{Matrix logarithm.} An eigenvalue $-1$ of $\mathcal U$ gives an antiperiodic solution. Expanding $g/(1+\lambda\cosh y)$ in $e^{(j+1/2)y}$ and eliminating the modes gives
\begin{equation}
 h_j=\frac{\lambda}{2}[\widehat K(j+1/2)-1](h_{j-1}+h_{j+1}).
\end{equation}
Here $\widehat K$ is meromorphically continued. Truncating to $-J\le j<J$ with $J=24,48,96$ gives $q_F\simeq0.446785336+0.309810573\ii$ in agreement with $\det(\mathcal U+\id)=0$. Its modulus $0.543691$ exceeds the crossing estimate. An eigenvalue on the logarithm cut alone does not establish a phase singularity, since the relevant subspace may continue regularly or factors in Eq.~\eqnumref{amp} may cancel.

\emph{Contour checks.} At fixed $\ell$ sample $z=r^2e^{\ii\varphi}$ using $q=re^{\ii\varphi/2}$ on half the circle and conjugation on the other half. Inside the disk of analyticity the unwrapped phase has Fourier coefficients $r^{2n}P_{n-1}(\ell)$ for $n>0$ and zero for $n<0$. At $r=0.524$ (18 pairs, 768 samples), the first six polynomials at that kernel's crossing agree with the angular coefficients to relative errors below $10^{-5}$. The first 100 negative modes have moduli below $10^{-12}$ across 17 logarithmically spaced $x$ values in $[0.01,0.39]$ and 31 linearly spaced values in $[0.40,0.55]$.

At $r=0.539$ (14 pairs, 512 samples) we integrate $e^{\ii\mathcal D}$ itself. For one simple interior pole, the residue theorem gives its negative Fourier coefficients as
\begin{equation}
 a_{-j}=a_{-1}(z_\star/r^2)^{j-1},\qquad j\ge1 .
\end{equation}
At the crossing their ratio gives $q_p=0.43427846+0.30920302\ii$, close to \floatlink{Table~}{refinement}. Across 140 angles from $0.41$ to $3\pi/4$, deviations from this law through $j=20$ stay below $1.4\times10^{-6}$. All sampled $x\ge0.54$ give $|q_p|<0.533$. Weak or nearly canceling poles can escape these finite-resolution tests.

Taking $x=0.1$ as the real-phase reference and comparing with STM at $0.2,0.4,0.5,0.53,0.55$ gives maximum absolute errors of $9.9\times10^{-6},1.3\times10^{-7},8.4\times10^{-10}$ rad for 9, 14 and 20 pairs.

\section{From local logarithms to the full radial law}\label{global}
To evaluate $\Delta$ over the entire bound branch we use the reflection amplitude relative to unitarity. The Fredholm determinants $D_\pm$ below refer to the physical continuation. The determinants $d_\pm$ in Sec.~\ref{convergence} refer to the finite-mode problem.

\subsection{Reflection relative to unitarity}
Write $\zeta=1/(\kappa a)=-\cot\theta$, which ranges from $-\infty$ to 1. In units of $\kappa/s$ set $p=\sinh y$ and $g=p(\cosh y-\zeta)F(p)$, with odd extension. The kernel of Eq.~\eqnumref{conv} now gives
\begin{equation}
 g=K*[(1+V_\zeta)g],\qquad
 V_\zeta(y)=\frac{\zeta}{\cosh y-\zeta},
\end{equation}
with $u_0(y)=\sin(s_0y)$ the standing wave at $\zeta=0$. On the half-line put $K_{\rm o}(x,y)=K(x-y)-K(x+y)$ and $G_\pm=(1-K_{\rm o}\mp\ii0)^{-1}K_{\rm o}$. For Fourier momentum $p$ conjugate to rapidity, let $k(p)=\widehat K(\ii p)$ and $c_{\rm u}=-1/k'(s_0)>0$. The outgoing Green kernel is
\begin{equation}
 R_+(y)=\int_{\mathbb R}\frac{\dd p}{2\pi}\,
 e^{\ii py}\frac{k(p)}{1-k(p)-\ii0},\qquad
 G_+(x,y)=R_+(x-y)-R_+(x+y).
\end{equation}
The residues at $\pm s_0$ give $R_+(y)\sim\ii c_{\rm u}e^{\ii s_0|y|}$ at infinity. With $G_-=\overline{G_+}$, the jump $G_+-G_-=4\ii c_{\rm u}u_0\otimes u_0$ has rank one. Fixing the incident amplitude by $g=u_0+G_+V_\zeta g$ yields
\begin{equation}
 S_{\rm rad}=1+4\ii c_{\rm u}\int_0^\infty u_0 V_\zeta g\,\dd y
 =\frac{D_-(\zeta)}{D_+(\zeta)},\qquad D_\pm(\zeta)=\det(1-G_\pm V_\zeta).
\end{equation}
Section~\ref{globalapp} justifies the ratio by Fredholm minors. A localized source can generate a nondecaying wave, so we use the Fredholm series without assuming trace class on unweighted $L^2(0,\infty)$.

At large physical momentum $P$, $y\sim\ln(2sP/\kappa)$. Fixing the same short-distance phase as at unitarity gives $S_{\rm rad}=\exp[2\ii s_0\ln(\kappa/\kappa_n)]$. Since $H_n/\kappa=\sqrt{1+\zeta^2}$, Eq.~\eqnumref{definition} gives
\begin{equation}
 \boxed{e^{\ii\Delta}=(1+\zeta^2)^{\ii s_0}\frac{D_-(\zeta)}{D_+(\zeta)}.}
 \label{detlaw}
\end{equation}
For real $\zeta<1$, follow $\Delta=s_0\ln(1+\zeta^2)-2\arg D_+$ continuously from $D_+(0)=1$, taking the three-atom limit of the combined phase. The first variation gives $\Delta'(-\pi/2)=\pi c_{\rm u}[1-1/\cosh(\pi s_0)]\simeq 2.12585007$, in agreement with the momentum-distribution result of Castin and Werner \cite{cw}.

\subsection{A conformal expansion across the bound interval}\label{physicalzero}
The physical singularity in \floatlink{Fig.~}{planes}[(a)] is a zero of $D_+$. We find $|D_+'(\zeta_p)|\simeq0.0763764$ and $|D_-(\zeta_p)|\simeq6.56728$, consistent with a simple pole of $e^{\ii\Delta}$. For an independent refinement set $f=(1+V_\zeta)g$ and solve $(1-K*)f=\zeta f/\cosh y$ with odd parity. On a uniform rapidity grid impose $e^{\ii s_0y}$ beyond node $N$ and solve for the interior samples and $\zeta$. With $N=4000$, spacing $0.045$ and $\theta_p=-\arctan(1/\zeta_p)$ near zero we obtain
\begin{equation}
 \zeta_p\simeq1.613874176449-1.527913977872\,\ii,\qquad
 \theta_p\simeq-0.343232488763-0.284433123631\,\ii .
 \label{refinedpole}
\end{equation}
The grid with $N=3213$ and spacing $0.047$ gives the same digits. This tests grid stability alone. For the interpolant below use $\zeta_p^{\rm quad}$, the zero from the same quadrature used for the Chebyshev coefficients. Its mapped value is given in \floatlink{Table~}{coeffs}.

Map the $\zeta$ plane cut along $[1,\infty)$ to the disk by
\begin{equation}
 w=\frac{\sigma-\sqrt{1-\zeta}}{\sigma+\sqrt{1-\zeta}},\qquad
 \sigma=1.28,\qquad w_p=w(\zeta_p^{\rm quad}).
 \label{disk}
\end{equation}
The positive root maps the bound branch to $[-1,1]$. This choice of $\sigma\simeq|\sqrt{1-\zeta_p}|$ puts $w_p$ near the imaginary axis. The atom-dimer cusp becomes linear in $1-w$. At the other end $\theta\sim(1+w)^2/(4\sigma^2)$, so the first logarithm enters at order $(1+w)^8\ln(1+w)$.

With $p=(1+w)^2$ and $q=\sigma^2(1-w)^2$, subtract the kinematic and pole contributions before expanding in Chebyshev polynomials,
\begin{align}
 A(w)&=s_0\ln\frac{p^2+(p-q)^2}{16\sigma^4}-2\arg(1-w/w_p),\label{background}\\
 Q_N(\theta)&=A(w)+\sum_{j=0}^N a_j T_j(w),\qquad
 a_j=\frac{2-\delta_{j0}}{\pi}\int_0^\pi J(\cos u)\cos(ju)\,\dd u .
 \label{short}
\end{align}
Here $J(w)=\Delta(\xi(w))-A(w)$, and we follow the argument continuously from $w=0$. Fej\'er weights $1-j/(N+1)$ would ensure uniform convergence for continuous $J$. The ordinary sums are more accurate at the tested degrees.

\begin{figure}[htbp]
\hypertarget{float.globalfig}{}
 \centering
 \includegraphics[width=.94\linewidth]{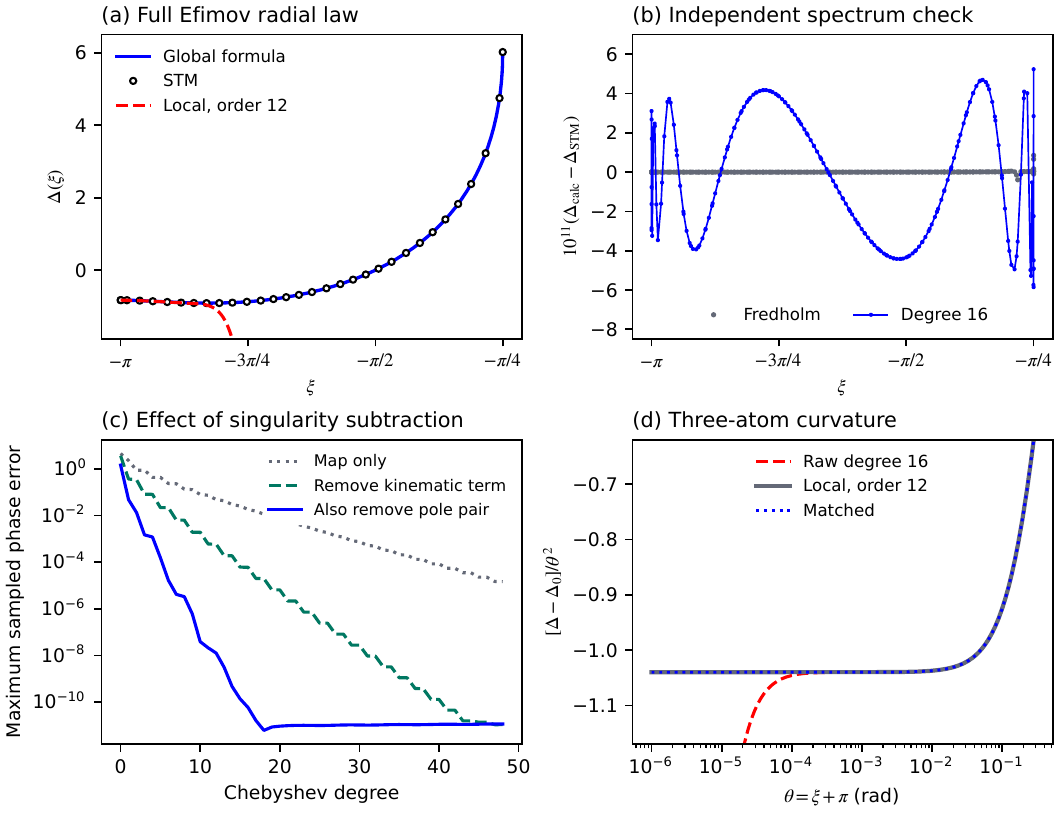}
 \caption{Evaluating $\Delta$ on the bound branch. (a) Matched approximation and independent STM results. The dashed curve extrapolates the local twelfth-order formula. (b) Phase errors relative to the direct angular spectrum. (c) Maximum sampled error with the map alone, with the first term of Eq.~\eqnumref{background} removed, and with the conjugate pair removed as well. (d) Dividing the phase change by $\theta^2$ exposes the error in the endpoint curvature of $Q_{16}$. Matching restores the local expansion. Each curve uses its own endpoint value.}
 \label{globalfig}
\end{figure}

\subsection{Matching on the real axis}
Since $1+w=O(\sqrt\theta)$, a small residual slope at $w=-1$ can introduce a spurious $\sqrt\theta$ term even in an accurate global fit. To preserve the local expansion through twelfth order, set
\begin{equation}
 X=(1-2\theta/\pi)^2,\qquad Y=(\theta/0.065)^{14},\qquad
 \Delta_{\rm m}=\frac{X\Delta_{12}(\theta)+Y[Q_{16}(\theta)-Q_{16}(\pi/2)]}{X+Y}.
 \label{matched}
\end{equation}
We use $\Delta_0\simeq-0.826199478269$. The zero of $X$ fixes the unitary value, while $Y$ suppresses the global error near threshold [\floatlink{Fig.~}{globalfig}[(d)]]. The scale $0.065$ is numerical. For complex continuation use Eq.~\eqnumref{detlaw}, since the weights introduce additional poles.

For stable evaluation of Eq.~\eqnumref{disk} near either endpoint, multiply through by $\sqrt{\sin\theta}$ to obtain
\begin{equation*}
 w=(a_w-b_w)/(a_w+b_w),\qquad
 a_w=\sigma\sqrt{\sin\theta},\qquad
 b_w=\sqrt{\sqrt2\sin(-\pi/4-\xi)} .
\end{equation*}
At $\theta=0$ each $\theta^{2n}\ln^k\theta$ has limit zero. For a small phase change apply the weights to the two differences from $\Delta_0$.

On the 191-angle grid of Sec.~\ref{numangles} the maximum discrepancy from the branch-9 STM phase is $8.5\times10^{-12}$ rad for determinant quadrature [\floatlink{Fig.~}{globalfig}]. At degree 16 it falls from $0.0182$ rad for the map alone to $6.04\times10^{-5}$ rad after kinematic subtraction and $5.9\times10^{-11}$ rad after pole subtraction. Matching gives $9.6\times10^{-11}$ rad. Using the rounded values in Table~\externalfloatnum{I} of the article and \floatlink{Table~}{coeffs} changes the matched phase by less than $3\times10^{-13}$ rad on this grid.

We also test $-\pi/4-\xi=(1,4,5,5.4,6,10)\times10^{-5}$ rad. At $5.4\times10^{-5}$ rad the matched phase exceeds the STM value by $1.03\times10^{-10}$ rad (13 or 18 nodes per panel) and the determinant value by $1.02\times10^{-10}$ rad (15 or 18 nodes). These samples give no uniform error bound.

\subsection{Fredholm series and numerical coefficients}\label{globalapp}
\emph{Definition and convergence.} Off the cut $[1,\infty)$ we define
\begin{equation}
 D_\pm=1+\sum_{n\ge1}\frac{(-1)^n}{n!} \int_{(0,\infty)^n}\det[G_\pm(x_i,x_j)]_{i,j=1}^n \prod_{i=1}^n V_\zeta(x_i)\dd x_i .
 \label{fredseries}
\end{equation}
Odd reflection and bounded derivatives of $R_\pm$ after separating the Fourier poles give $|G_\pm(x,y)|\le C h(x)h(y)$, $h(x)=\min(x,1)$. Factoring $h$ from each row and column, Hadamard's inequality bounds term $n$ by
\begin{equation}
 \frac{n^{n/2}}{n!}\left(C\int_0^\infty h^2|V_\zeta|\dd x\right)^n .
\end{equation}
The series converges absolutely and locally uniformly. The bound also holds as $\zeta\uparrow1$ because $h^2$ cancels the endpoint singularity. Equivalently, solve for $g/h$ with bounded kernel $G_\pm(x,y)/[h(x)h(y)]$ and finite measure $h^2 V_\zeta\,\dd y$. The same estimate controls the Fredholm minors. By the rank-one jump, at most one column changes in expanding $D_-$ about $D_+$. Summing the minors gives
\begin{equation}
 D_--D_+
  =4\ii c_{\rm u}D_+\int_0^\infty u_0 V_\zeta g\,\dd y .
\end{equation}
This proves Eq.~\eqnumref{detlaw} at regular points and by continuation through removable common zeros.

\emph{Atom-dimer cusp.} With $d=\sqrt{1-\zeta}$, the exact difference is
\begin{equation*}
 V_\zeta-V_1=\frac{-d^2\cosh x}{(\cosh x-1)(\cosh x-1+d^2)} .
\end{equation*}
Thus $x^2(V_\zeta-V_1)$ has leading profile $-4d^2/(x^2+2d^2)$ near zero and mass $-\sqrt2\pi d+o(d)$ on the half-line. If the outgoing inverse is regular at the endpoint, put
\begin{equation}
 B=\lim_{x,y\to0}\frac{[(1-G_+V_1)^{-1}G_+](x,y)}{xy}.
\end{equation}
The first variation of $\ln D_+$ is $\sqrt2\pi B d+o(d)$, and higher variations are subleading because the weighted measure changes by $O(d)$ in total variation. With $d\sim\sqrt{2(-\pi/4-\xi)}$ this yields
\begin{equation}
 \lim_{\xi\uparrow-\pi/4}
 \frac{\Delta(-\pi/4)-\Delta(\xi)}{\sqrt{-\pi/4-\xi}}
 =4\pi\operatorname{Im}B\simeq9.5531861 .
\end{equation}

\emph{Expansion about unitarity.} In Eq.~\eqnumref{disk} choose $\sigma=1$ and call the resulting variable $v$. Then $\zeta=4v/(1+v)^2$ and
\begin{equation}
 V_\zeta(x)=\sum_{j\ge1}v^j
 \frac{4}{\cosh x}\,U_{j-1}\left(\frac{2}{\cosh x}-1\right),
\end{equation}
where $U_j$ is the Chebyshev polynomial of the second kind. Substitution in the Fredholm series expresses the coefficient of $v^m$ as a finite sum of integrals with $n\le m$. The series for the determinant converges for $|v|<1$, covering every interior point. Take endpoint limits after forming the phase. Zeros inside the disk can limit the expansion of the logarithm itself.

\emph{Quadrature.} We evaluate Eq.~\eqnumref{short} by a cosine transform at 192 midpoint angles. For nonnegative rapidity differences the Fourier contour is shifted by $0.76\ii$ with the outgoing residue added. We use cubic splines at spacing $0.0015$ for the real kernel and Nystr\"om quadrature \cite{bornemann} with 12 Gauss--Legendre nodes per unit panel up to at least $40+\ln(1+|\zeta|)$. Geometric subdivision near zero resolves the dimer scale $\sqrt{1-\zeta}$. At the three-atom endpoint we use $\theta=10^{-7}$.

\begin{table}[htbp]
\hypertarget{float.coeffs}{}
 \caption{Chebyshev coefficients in Eq.~\eqnumref{short} for $\sigma=1.28$. Use $w_p=-0.0016043310543-0.5310868019855\ii$ in Eq.~\eqnumref{background} and count the constant term once. Both the coefficients and the pole coordinates are rounded to the nearest $10^{-13}$.}
 \label{coeffs}
 \centering
\begin{ruledtabular}
 \begin{tabular}{r@{\quad}r r@{\quad}r r@{\quad}r}
 $j$ & $a_j$ & $j$ & $a_j$ & $j$ & $a_j$\\\hline
 0 & $2.7175185027472$ & 6 & $1.414427032\times10^{-4}$ & 12 & $8.4591\times10^{-9}$\\
 1 & $1.4212813950351$ & 7 & $-1.39121420\times10^{-5}$ & 13 & $9.4825\times10^{-9}$\\
 2 & $0.0353895044917$ & 8 & $8.269831\times10^{-7}$ & 14 & $2.6401\times10^{-9}$\\
 3 & $-0.0126923300338$ & 9 & $2.6919282\times10^{-6}$ & 15 & $3.262\times10^{-10}$\\
 4 & $2.797265992\times10^{-4}$ & 10 & $5.686121\times10^{-7}$ & 16 & $7.94\times10^{-11}$\\
 5 & $1.0620385575\times10^{-3}$ & 11 & $1.75738\times10^{-8}$ &  & \\
 \end{tabular}
 \end{ruledtabular}
\end{table}

Increasing the cosine grid to 257 points at fixed kernel changes the first 17 coefficients by less than $8\times10^{-14}$. A coarser calculation (10 nodes per panel, shift $0.57\ii$, spacing $0.0025$, base rapidity limit 38) changes the phase by up to $6.5\times10^{-10}$ rad on the sampled grid.

\subsection{Integrable kernel and diagonal evolution}\label{integrable}
The sine transform puts the kernel in the integrable form of Refs.~\cite{iiks,tw}. We use this structure to express $S_{\rm rad}$ through one diagonal value of a dressed Cauchy kernel.

\emph{The sine representation.} Apply the unitary sine transform on positive rapidity. Write $k(p)$ for the Fourier multiplier of $K$, $r_\pm=k/(1-k\mp\ii0)$, and $W=1+r_+$. For outgoing waves the contour passes below $p=s_0$, equivalently a principal value plus the point mass $\ii\pi c_{\rm u}$ at $s_0$. We use the same prescription for the inverse at regular points and reverse the detour for incoming waves.

Let $H_\zeta$ represent multiplication by $V_\zeta$ in this basis. Inserting the sine representation of $G_\pm$ into the Fredholm series and integrating over rapidity gives $D_\pm=\det(1-H_\zeta r_\pm)$. Here the determinant denotes the transformed series. One may first keep the Fourier contour off the two real poles, where the multiplier decays exponentially, and then take the indicated boundary value. For $-1<\zeta<1$ set $t=\arccos(-\zeta)$. The cosine transform gives
\begin{align}
 H_\zeta(p,q)&=\frac{\zeta}{\sin t}[h(p-q)-h(p+q)],\\
 h(v)&=\sinh(tv)/\sinh(\pi v).
\end{align}
Continue from $-1<\zeta<1$, using the limit at $\zeta=-1$. Set $X(p)=\cosh(2\pi p)$, $A(p)=\sinh(tp)\cosh(\pi p)$, and $B(p)=\cosh(tp)\sinh(\pi p)$. Then
\begin{equation}
 [X(p)-X(q)]H_\zeta(p,q) =\frac{4\zeta}{\sin t}[A(p)B(q)-B(p)A(q)] .
\end{equation}
This rank-two displacement identity holds on regular contours in the interior. The Jacobian and multiplier can be absorbed into column factors.

\emph{Reduction to a diagonal value.} Let $B_0$ represent multiplication by $1/\cosh y$. Put $x=x(p)=1/\cosh(\pi p)$ and $f(p)=\sqrt{x(1-x)}$. Using $V_\zeta=\zeta/(\cosh y-\zeta)$ gives
\begin{align}
 B_0(p,q)&=\frac{f(p)f(q)}{x(p)+x(q)},\\
 (1-H_\zeta r_+)^{-1}H_\zeta&=\zeta(1-\zeta B_0 W)^{-1}B_0
 \equiv\zeta B_\zeta.
\end{align}
The jump of the multiplier has rank one. Consequently the reflection amplitude depends only on $B_\zeta(s_0,s_0)$,
\begin{equation}
 S_{\rm rad}=1+2\pi\ii c_{\rm u}\zeta B_\zeta(s_0,s_0).
\end{equation}
Expanding at $\zeta=0$ yields
\begin{equation}
 \Delta''(-\pi/2)=2s_0+
 4\pi c_{\rm u}\operatorname{PV}\int_0^\infty
 \frac{B_0(s_0,p)^2}{1-k(p)}\dd p \simeq 3.63856418251 .
\end{equation}

To express this diagonal in scalar form, factor out $f(p)f(q)$ and write the remaining kernel as $b_\zeta(x(p),x(q))$. Let $\dd\nu$ be the outgoing measure obtained from $f^2W\dd p$. On an arc $\mathcal C$ from 0 to 1 passing above $x_*=x(s_0)$ its density is
\begin{equation}
 \rho(x)=\frac1\pi\sqrt{\frac{1-x}{1+x}}\,
 \frac1{1-k(\operatorname{arcosh}(1/x)/\pi)} .
\end{equation}
The single function $U(z)=b_\zeta(z,x_*)$ satisfies
\begin{equation}
 U(z)=\frac1{z+x_*}+\zeta\int_{\mathcal C}
 \frac{\rho(x)U(x)}{z+x}\dd x .
\end{equation}
On the reflected arc oriented toward zero, the continuation satisfies $U_+(-x)-U_-(-x)=-2\pi\ii\zeta\rho(x)U(x)$. After removal of the explicit pole term, the remainder is a decaying Cauchy transform with no endpoint sources. The desired diagonal value is $f(s_0)^2U(x_*)$.

\emph{Evolution near unitarity.} The two diagonal functions $d_\pm(x)=b_{\pm\zeta}(x,x)$ obey a closed system. Both use the outgoing prescription. Write $m=d_++d_-$ and let $Q_\pm$ solve the scalar equation with source 1 and coupling $\pm\zeta$. Dressing the anticommutator $xB_0+B_0x=f\otimes f$ on opposite sides gives
\begin{equation}
 xb_\zeta(x,y)+yb_{-\zeta}(x,y)=Q_-(x)Q_+(y).
\end{equation}
Put $y=x$ to obtain $xm=Q_-Q_+$. Writing $r(x)=xQ_-(x)/Q_+(x)$ and solving the two equations related by exchange of $x$ and $y$ gives
\begin{equation*}
 b_\zeta(x,y)=Q_+(x)Q_+(y)
 \frac{r(x)-r(y)}{x^2-y^2}.
\end{equation*}
The diagonal limit then implies $\partial_x\ln r=2d_+/(xm)$. Inserting this identity into $\partial_\zeta b_\zeta=b_\zeta^2$, with composition in measure $\nu$, gives
\begin{align}
 J_\pm(x,y)&=\int_y^x\frac{d_\pm(t)}{t m(t)}\dd t,\\
 \partial_\zeta d_\pm(x)&=\pm\int_{\mathcal C}
 \frac{4x^2y^2m(x)m(y)}{(x^2-y^2)^2}
 \sinh^2 J_\pm(x,y)\dd\nu(y).
\end{align}
At $\zeta=0$ both diagonals equal $1/(2x)$. The kernel in the integrand tends to $d_\pm(x)^2$ as $y\to x$. The evolution requires regular solutions for both signs of the coupling and nonsingular coordinate ratios. For $\zeta\le-1$ the reflected coupling meets the dimer cut. The single-coupling Cauchy equation avoids this restriction.

On 18 test points with $0.05\le|\zeta|\le0.8$, integration of the two diagonals reproduces the determinant phase within $2\times10^{-11}$ rad for a momentum cutoff of 22 and order 20 on each quadrature panel. The system closes on the diagonals but retains a spectral integral, so this reduction alone gives no ordinary differential equation for $\Delta$.

\subsubsection{A scalar continued fraction}
An alternative representation replaces the evolution in a continuous spectral variable by an infinite sequence of real coefficients. In rapidity space let $V(y)=1/\cosh y$ and define
\begin{align}
 A&=V+\sqrt V\,\operatorname{Re}G_+\sqrt V,\\
 \psi(y)&=\sqrt{2V(y)/\pi}\sin(s_0y),\qquad \gamma_{\rm u}=\pi c_{\rm u}.
\end{align}
The second term in $A$ is Hilbert--Schmidt, so $A$ is bounded and self-adjoint with essential spectrum $[0,1]$. The corresponding outgoing operator is $A+\ii\gamma_{\rm u}|\psi\rangle\langle\psi|$. Here $\tau=1/\zeta=-\tan\xi$ denotes a spectral variable. For $m(\tau)$ defined below, the rank-one resolvent identity yields
\begin{equation*}
 \zeta B_\zeta(s_0,s_0)=
 \langle\psi,(\tau-A-\ii\gamma_{\rm u}|\psi\rangle\langle\psi|)^{-1}\psi\rangle
 =\frac{m(\tau)}{1-\ii\gamma_{\rm u}m(\tau)} .
\end{equation*}
Substitution into $S_{\rm rad}$ gives
\begin{align}
 m(\tau)&=\langle\psi,(\tau-A)^{-1}\psi\rangle
 =\int\frac{\dd\sigma(v)}{\tau-v},\\
 S_{\rm rad}&=\frac{1+\ii\gamma_{\rm u} m}{1-\ii\gamma_{\rm u} m},\qquad
 \tan\frac{\Phi}{2}=\gamma_{\rm u} m,\\
 \Phi&=\Delta-s_0\ln(1+\zeta^2).
\end{align}
Here $\dd\sigma$ is the positive, compactly supported spectral measure of $A$ for $\psi$. The phase is followed continuously from unitarity. At an isolated real pole of $m$, $S_{\rm rad}\to-1$ and the phase passes smoothly through an odd multiple of $\pi$.

Starting from $e_0=\psi/\|\psi\|$, we tridiagonalize $A$ by the real Lanczos recursion. With diagonal entries $a_n$ and positive off-diagonal entries $b_n$, successive Schur complements give
\begin{equation}
 m=\|\psi\|^2 m_0,\qquad
 m_n=\frac1{\tau-a_n-b_n^2m_{n+1}} .
\end{equation}
The moments of the finite-section measures converge, and their supports lie in a common compact interval. The continued fraction therefore converges off the real axis as its depth increases. For a real boundary value, we first take the depth to infinity at nonzero imaginary part and then approach the real axis wherever the limit exists.

For real $\tau$ outside the support of $\sigma$, positivity gives $m'(\tau)=-\int\dd\sigma(v)/(\tau-v)^2<0$. Hence $\dd\Phi/\dd\tau=2\gamma_{\rm u}m'/(1+\gamma_{\rm u}^2m^2)<0$. This derivative has a finite negative limit at each visible pole of positive weight. Since $\dd\tau/\dd\xi=-\sec^2\xi$, we obtain $\Delta'(\xi)>2s_0\zeta$ on the open bound branch, with the unitary point taken by continuity from the large-$|\tau|$ expansion.

As $\tau\to0$ from below, $\Phi=\Delta_0+2s_0\ln|\tau|+o(1)$. This forces infinitely many real poles of $m$. Labeling the crossings by $\Phi(\tau_j)=-(2j+1)\pi$ gives
\begin{equation}
 \tau_j\sim-\exp\left[-\frac{\Delta_0+(2j+1)\pi}{2s_0}\right].
\end{equation}
The ratio $|\tau_j/\tau_{j+1}|$ approaches the Efimov scaling factor. These infinitely many poles of the tangent of the phase preclude termination of the continued fraction. They are distinct from the breakup pole obtained in the article by continuation across the three-atom cut in energy.

\subsubsection{A differential constraint on the radial function}
At a regular exterior point define $I_j=\int(\tau-v)^{-j}\dd\sigma(v)$. The Schwarzian derivative $\{f,x\}=f'''/f'-3(f''/f')^2/2$ satisfies
\begin{equation}
 \{m,\tau\}=6(I_4/I_2-I_3^2/I_2^2)>0
\end{equation}
by strict Cauchy--Schwarz, since the measure has more than one support point. The Schwarzian derivatives of $\tan(x/2)$ and $-\tan x$ are $1/2$ and $2$. Applying the chain rule to $\tan(\Phi/2)=\gamma_{\rm u}m(-\tan\xi)$ thus gives
\begin{equation}
 \{\Phi,\xi\}+\tfrac12(\partial_\xi\Phi)^2>2 .
\end{equation}
This bound tests the angular derivatives of a phase fit independently of its pointwise accuracy.

\subsubsection{Constraints from the leading logarithms}
Suppose the expansion in Eq.~\eqnumref{trunc} holds to every order for the full kernel, with the remainders of Sec.~\ref{scope}. After multiplication by a power of $\theta$, any nonzero linear differential operator of finite order with meromorphic endpoint coefficients has the form $\sum_{j\ge0}\theta^j p_j(\theta\partial_\theta)$ with $p_0$ a nonzero polynomial. Acting on $\Delta$, only $p_0$ contributes to $\theta^{2n}\ell^{n-1}$, giving $p_0(2n)C_n$. This cannot vanish for all $n\ge2$ by Eq.~\eqnumref{leading}. For weak comparison one may set $\theta=\varepsilon t$ and transfer derivatives to smooth test functions supported in $1<t<2$.

Under the same hypothesis, Eq.~\eqnumref{leading} gives the lowest angular order at fixed formal variable $y=\theta^2\ell$,
\begin{equation}
 \Delta-\Delta_0=\theta^2 H(y)+O_{\rm formal}(\theta^4),\qquad
 H(y)=c_2+(C_2/u)G(uy).
\end{equation}
A polynomial identity in $\ell$ and $\Delta-\Delta_0$ with meromorphic coefficients $a_{ij}(\theta)$ would give a polynomial identity in $y,H$ by retaining terms of minimum weight $\operatorname{ord}_0 a_{ij}-2i+2j$. Their monomials $y^i H^j$ are distinct, whereas $H$ has infinitely many poles and cannot be algebraic. These arguments leave open the possibility of a nonlinear differential equation.

\clearpage
\let\standardBibitem\bibitem
\renewcommand{\bibitem}[2][]{%
  \ifcsname articleRef:#2\endcsname
    \csname articleRef:#2\endcsname
  \else
    \standardBibitem[#1]{#2}%
  \fi}
\bibliography{references}